\documentclass[12pt]{article}

\usepackage[dvips]{graphicx}
\usepackage{indentfirst}
\usepackage{epsfig}
\usepackage{amsmath,amsfonts,amssymb,amsthm}
\usepackage{mathrsfs,mathtools}
\usepackage{verbatim}
\usepackage{psfrag}
\usepackage{bm}
\usepackage{bbm}
\usepackage[utf8]{inputenc}
\usepackage[square,comma,sort&compress,numbers]{natbib}
\usepackage[dvipsnames]{xcolor}
\usepackage{slashed}
\usepackage{upgreek}
\usepackage[normalem]{ulem}
\usepackage{enumitem}
\usepackage{float}
\usepackage[T1]{fontenc}
\usepackage{soul}
\usepackage{pgfplots}
\usepackage{extarrows}
\pgfplotsset{compat=1.17}
\usetikzlibrary{external,decorations.pathmorphing}
\usepackage{cases}
\usepackage{listings}
\usepackage{dsfont}
\usepackage{fontawesome5}

\lstdefinestyle{mystyle}{
    basicstyle=\ttfamily\footnotesize,
    breakatwhitespace=false,
    breaklines=true,
    captionpos=b,
    keepspaces=true,
    numbers=left,
    numbersep=5pt,
    showspaces=false,
    showstringspaces=false,
    showtabs=false,
    tabsize=2
}
\usepackage{lmodern}
\usepackage{tikz}

\usepackage[T1]{fontenc}

\tikzset{
  external/only named=true,
  thick/.style={line width=.5pt},
  approximation/.style={line width=1.2pt},
  numerics/.style={black, dotted, line width=.8pt},
  amplitude/.style={dashed},
  estimate/.style={dashed, line width=.8pt},
  normal plot/.style={line width=.8pt},
}

\tikzset{snake it/.style={decorate, decoration=snake}}

\usepackage[colorlinks=true,urlcolor=blue,anchorcolor=blue,citecolor=blue,filecolor=blue
,linkcolor=blue,menucolor=blue,linktocpage=true,pdfproducer=medialab,pdfa=true
]{hyperref}

\usepackage{epsf,epsfig}
\usepackage{graphics}
\usepackage{subcaption}

\newcommand{\nn}{\nonumber}

\def\vec{\mathbf}

\newcommand{\beq}{\begin{equation}}
\newcommand{\eeq}{\end{equation}}
\newcommand{\bea}{\begin{equation}\begin{aligned}}
\newcommand{\eea}{\end{aligned}\end{equation}}

\usepackage[errorstop]{feynmp}
\newcommand{\rom}[1]{\uppercase\expandafter{\romannumeral #1\relax}}
\long\def\symbolfootnote[#1]#2{\begingroup%
	\def\thefootnote{\fnsymbol{footnote}}\footnote[#1]{#2}\endgroup}
\begin{document}
\begin{titlepage}
 \hfill{FERMILAB-PUB-26-0909-T}

\begin{center}

\Large\bf\boldmath
Determination of Bubble Wall Velocity \\ from Entropy Production
\unboldmath
\end{center}

\vspace{-0.2cm}

    \begin{center}
        {
            Marcela Carena,$^{1,2,3,4}$\symbolfootnote[1]{mcarena@perimeterinstitute.ca}
            Aurora Ireland,$^5$\symbolfootnote[2]{anireland@stanford.edu}
            Benoit Laurent,$^1$\symbolfootnote[3]{blaurent@perimeterinstitute.ca} \\
            Tong Ou,$^{2,6}$\symbolfootnote[4]{tongou@phys.ethz.ch}
            Isaac R. Wang,$^4$\symbolfootnote[5]{isaacw@fnal.gov}
        }\\
        \vspace{0.6cm}
        \textit{$\,^1$ Perimeter Institute for Theoretical Physics, 31 Caroline St. N.,\\ Waterloo, Ontario N2L 2Y5, Canada}\\
        \textit{$\,^2$ Physics Department and Enrico Fermi Institute, University of Chicago, \\Chicago, IL 60637, USA}\\
        \textit{$\,^3$ Kavli Institute for Cosmological Physics, University of Chicago,\\ Chicago, IL 60637, USA}\\
        \textit{$\,^4$ Theory Division, Fermi National Accelerator Laboratory,\\
            Batavia, IL 60510, USA}\\
        \textit{$\,^5$ Leinweber Institute for Theoretical Physics, Stanford University,\\ Stanford, CA 94305, USA}\\
        \textit{$\,^6$ Institut für Theoretische Physik, ETH Zürich, Wolfgang-Pauli-Str. 27, 8093 Zürich, Switzerland}
    \end{center}

\begin{abstract}

The terminal bubble wall velocity is a key input for predicting the cosmological signatures of first-order phase transitions, but its first-principles determination requires solving the scalar field equation of motion coupled to the Boltzmann equations of the plasma. We generalize the local thermal equilibrium (LTE) approach, in which entropy conservation closes the hydrodynamic system, by requiring instead that the entropy-flux discontinuity across the wall match the entropy produced microscopically by departures from equilibrium. This entropy production vanishes in LTE and is expected to be maximal in the ballistic limit. We compute it in the near-LTE regime with a Chapman-Enskog expansion and interpolate between the two limits using a single relaxation time per species, computed once for a given model. Applied to the $\mathbb{Z}_2$-symmetric singlet scalar extension of the Standard Model, our method reproduces the wall velocities obtained with the package \texttt{WallGo} with a median difference of $2\%$, compared with $21\%$ in the LTE approximation. It agrees with \texttt{WallGo} on the existence of a deflagration or hybrid solution for 98.5\% of the parameter points, against 62.5\% in LTE. 

\end{abstract}
\end{titlepage}
\newpage

\hrule
\tableofcontents
\vskip .85cm
\hrule

\newpage
\section{Introduction}
\label{sec:Intro}

Cosmological first-order phase transitions (FOPTs) are predicted by a wide range of extensions of the Standard Model (SM) (see, e.g.,~\cite{Caprini:2019egz} and references therein). Within the SM itself, both the electroweak phase transition~\cite{Kajantie:1995kf,Kajantie:1996mn,Kajantie:1996qd,Gurtler:1997hr,Csikor:1998eu,Aoki:1999fi} and the QCD phase transition~\cite{Aoki:2006we,Bhattacharya:2014ara} are crossovers, so any observational signature of a FOPT in the early Universe would point to physics beyond the SM. Such a transition proceeds through the nucleation, expansion, and collision of bubbles of the stable phase, a process that can source a stochastic background of gravitational waves (GWs)~\cite{Witten:1984rs,Hogan:1986dsh,Kosowsky:1991ua,Kosowsky:1992vn,Kamionkowski:1993fg,Hindmarsh:2013xza} within the reach of the Laser Interferometer Space Antenna (LISA)~\cite{LISA:2017pwj} and of other proposed space-based detectors~\cite{Corbin:2005ny,Kawamura:2011zz,Gong:2014mca,TianQin:2015yph,Sesana:2019vho}. The tensor perturbations from FOPTs may also source observable $B$-mode polarization in the cosmic microwave background (CMB)~\cite{Greene:2024xgq}. Beyond GWs, FOPTs may also have played a role in generating the baryon asymmetry of the Universe~\cite{Kuzmin:1985mm,Shaposhnikov:1987tw,Morrissey:2012db,Garbrecht:2018mrp,Shu:2006mm,Long:2017rdo,Baldes:2018nel,Glioti:2018roy,Hall:2019ank,Hall:2019rld,Fujikura:2021abj,Matsedonskyi:2022btb,Harigaya:2022wzt,Bhandari:2025ufp,Azatov:2021irb,Chun:2023ezg,Anderson:1991zb,Pietroni:1992in,Espinosa:1993bs,McDonald:1993ey,Choi:1993cv,Joyce:1994bi,Cline:1995dg,Basler:2016obg,Basler:2017uxn,Jeong:2018jqe,Jeong:2018ucz,Grzadkowski:2018nbc,Basler:2019iuu,Carena:2019xrr,Chao:2019smr,Xie:2020wzn,Xie:2020bkl,Fernandez-Martinez:2020szk,Basler:2021kgq,Biermann:2022meg,Anisha:2022hgv,Anisha:2023vvu,Fernandez-Martinez:2022stj,Harigaya:2023bmp}, in producing particle dark matter~\cite{Baker:2019ndr,Chway:2019kft,Chao:2020adk,Azatov:2021ifm} and primordial black holes~\cite{Kodama:1982sf,Hawking:1982ga,Garriga:2015fdk,Deng:2017uwc,Gross:2021qgx,Baker:2021nyl,Kawana:2021tde,Liu:2021svg,Jung:2021mku,Huang:2022him,Lewicki:2023ioy, Gouttenoire:2023naa}, and in seeding intergalactic magnetic fields~\cite{Vachaspati:1991nm,Olea-Romacho:2023rhh}.

An important quantity needed to predict these signals is the terminal bubble wall velocity, $v_w$. Its effect is particularly important for determining the GW spectrum, whose amplitude scales roughly as $v_w^5$ for subsonic walls~\cite{Cline:2025bwe}. The spectral shape of the signal is likewise strongly affected by the type of hydrodynamic profile obtained~\cite{Hindmarsh:2016lnk,Hindmarsh:2019phv,Jinno:2020eqg,Jinno:2022mie,Caprini:2024gyk}.
In electroweak baryogenesis, the baryon asymmetry depends sensitively on the wall velocity, which sets both the strength of the CP-violating source and the time available for particles to diffuse ahead of the wall~\cite{DeVries:2018aul,Cline:2020jre,Cline:2021dkf,Dorsch:2021ubz}. Walls with very large Lorentz factors, $\gamma_w \gg 1$, open different opportunities for both baryogenesis~\cite{Azatov:2021irb,Baldes:2021vyz,Cataldi:2024pgt} and dark matter production~\cite{Azatov:2021ifm,Giudice:2024tcp}. A wall can only reach this regime if it is not first stopped at a finite terminal velocity, most commonly as a deflagration or hybrid, so determining whether such a steady state exists is a prerequisite for these scenarios~\cite{Ai:2024shx,Banerjee:2024qiu,Laurent:2026jvx}.

A first-principles determination of $v_w$ requires solving the equation of motion (EoM) for the vacuum expectation value (VEV) of a scalar field, which acts as an order parameter for the phase transition. Interactions with the surrounding plasma, which create friction that slows down the wall, can be described by coupling the EoM to the Boltzmann equations of the particles that interact with the bubble wall~\cite{Moore:1995si,Moore:1995ua,Dorsch:2018pat,Laurent:2020gpg, DeCurtis:2022hlx,Laurent:2022jrs,Ekstedt:2024fyq,Dorsch:2024jjl}. Because this system is technically demanding to solve, simplified treatments are widely used, such as incorporating the backreaction of the plasma through an effective friction term in the scalar EoM~\cite{Ignatius:1993qn,Heckler:1994uu,Kurki-Suonio:1996gkq,Espinosa:2010hh,Huber:2011aa,Huber:2013kj,Ekstedt:2025awx,Krajewski:2026kcm}, or assuming that the plasma remains in local thermal equilibrium (LTE) across the wall~\cite{Balaji:2020yrx,Ai:2021kak,Ai:2023see,Ai:2024shx,Carena:2025flp}.
Both approaches assume that the plasma stays close to equilibrium, i.e. that it
equilibrates over distances much shorter than the wall width.
The first treats the departure as a small, local response to the moving wall, described by a phenomenological coefficient, while the second neglects this departure altogether.
However, their range of validity is not yet fully established.

The LTE approximation is especially economical. In LTE, the scalar EoM projected along the fluid flow is equivalent to conservation of the entropy current~\cite{Ai:2021kak}.\footnote{Ref.~\cite{Eriksson:2025owh} finds a nonzero entropy production, from scalar field fluctuations, in the limit of vanishing friction coefficient, in apparent tension with the LTE framework. The two are not in conflict, because they assume different scale hierarchies. Ref.~\cite{Eriksson:2025owh} takes the relaxation length of the plasma to be much longer than the wall width, so that $T$ and $v$ are constant across the wall; this is the hierarchy of the ballistic regime considered below. The LTE limit of Refs.~\cite{Ai:2021kak,Ai:2023see,Carena:2025flp,Ai:2024btx}, which we follow, assumes the opposite: the relaxation length is much shorter than the wall width, with $T(z)$ and $v(z)$ varying across it.} Matching the entropy flux across the wall then supplies the condition that fixes $v_w$, which follows from the equation of state alone, without solving for the field profile~\cite{Ai:2023see,Carena:2025flp}. The price is that all dissipative effects, i.e. the out-of-equilibrium part of the friction, or equivalently, the entropy production it generates, are discarded.

Ref.~\cite{Ai:2024btx} recently proposed to interpret the LTE limit not as an approximation to the true wall velocity, but as an upper bound on it. Using the positivity of entropy production, the authors showed that the dissipative effects neglected in the LTE treatment always generate friction that slows the wall down. In the same spirit, a lower bound on $v_w$ can be obtained from the opposite regime, dubbed the \textit{ballistic} limit, in which interactions in the plasma are rare and thermalization occurs over length scales much larger than the wall width. In this limit, departures from equilibrium are not damped by collisions and can grow to their largest possible size, so that the friction exerted on the wall is expected to be  maximal. Taken together, the two limits are expected to bracket the true wall velocity from above and below without requiring any knowledge of the complicated kinetic description of the plasma. This enables a more model-independent analysis of the wall velocity.

In this work, we develop a new method for computing the wall velocity, based on a generalization of the LTE approach that allows for nonzero entropy production. As in LTE, energy-momentum conservation across the wall, together with the boundary conditions of the fluid profile, fixes the state of the plasma on both sides of the wall for any trial wall velocity. The terminal wall velocity itself is then determined by one further condition: we express the entropy produced across the wall region in terms of the departure of the plasma from equilibrium, and require it to match the entropy-flux discontinuity across the wall. This condition is equivalent to the scalar EoM.
Under this framework, the full Boltzmann equations do not need to be solved.
The entropy production is zero in LTE and is expected to be largest in the ballistic limit, where it follows from the ballistic pressure of Ref.~\cite{Ai:2024btx} and the asymptotic state of the plasma alone.
Near LTE (NLTE) and for weak transitions, the entropy production can be described by a single relaxation time for each species, which can be evaluated by solving the Boltzmann equation to first order in a Chapman-Enskog expansion, where collisions are assumed to be frequent.
We then combine the results in both limits, for each species, in a simple interpolating formula (a Padé approximant) that follows the near-LTE expression when collisions are fast and levels off at the ballistic value when they are slow. In contrast to effective-friction approaches~\cite{Ignatius:1993qn,Heckler:1994uu,Kurki-Suonio:1996gkq,Espinosa:2010hh,Huber:2011aa,Huber:2013kj,Ekstedt:2025awx,Krajewski:2026kcm}, our closure does not assume a local response of the plasma: the near-LTE limit, where the entropy production is equivalent to a local friction term with coefficient set by $\tau$, is only one end of the interpolation, and the ballistic limit constrains the other.

The reason for formulating the closure in terms of the entropy production, and not the pressure on the wall, is the interpolation. Each limit taken alone is simple: in LTE entropy is conserved, and in the ballistic limit the total pressure on the wall can be computed directly and balanced against the vacuum energy difference. To interpolate between them, however, one needs a single quantity that measures the departure from equilibrium in both. The natural candidate, the out-of-equilibrium pressure, has to be balanced against the vacuum energy difference and the equilibrium pressure on the wall, and the latter depends on the temperature and velocity profiles inside the wall, which are difficult to determine. The entropy formulation avoids this problem since its equilibrium value is trivially zero.

The method retains the simplicity and model independence of the LTE and ballistic limits. Its only new inputs are the relaxation time $\tau$ of each species, which characterizes the rate of the collisions that thermalize the plasma and needs to be computed only once for a given model, and an estimate of the wall width. We provide the calculation methods for both of these inputs.

We test this method on the $\mathbb{Z}_2$-symmetric singlet scalar extension of the SM and compare its predictions with those of the \texttt{WallGo} package~\cite{Ekstedt:2024fyq,vandeVis:2025plm}, which solves the full Boltzmann equation for the out-of-equilibrium particles. For two benchmark points, the wall velocities obtained with our method agree with those of \texttt{WallGo} at the percent level, and good agreement is maintained over a scan of the parameter space.
Our method achieves this accuracy at a computational cost comparable to that of the LTE and ballistic approaches.

The article is organized as follows. In Sec.~\ref{sec:vwLTE}, we review the calculation of the wall velocity in the LTE limit. In Sec.~\ref{sec:entropyProd}, we derive the entropy production, compute it in the NLTE and ballistic limits, construct an interpolating function between the two, and generalize the LTE algorithm accordingly.
In Sec.~\ref{sec:results}, we apply our method to the singlet scalar extension of the SM and compare the results with those of \texttt{WallGo}. Finally, we present our conclusions in Sec.~\ref{sec:Conc}. Technical details of the calculation are presented in Appendices \ref{app:Veff} to \ref{app:det:branch}.

\section{Review: Wall Velocity in LTE}
\label{sec:vwLTE}

In this section, we review the determination of the bubble wall velocity in the regime where plasma interactions are sufficiently strong to maintain local thermal equilibrium throughout the wall. The wall velocity is traditionally determined by combining matching conditions obtained from energy-momentum conservation with the equation of motion for the scalar field. Under LTE, however, entropy conservation provides an equivalent closure relation that can be used in place of the scalar EoM, yielding a more efficient algorithm for determining the wall velocity. This observation motivates the framework developed in Sec.~\ref{sec:entropyProd}, where we generalize this procedure to out-of-equilibrium scenarios by formulating a matching condition based on entropy production.

\subsection{Energy-Momentum Conservation}

The dynamics of first-order phase transitions are governed by the exchange of energy and momentum between the scalar field $\phi$ and the surrounding plasma. This local exchange of energy-momentum means that the components are not separately conserved. However, their combined energy-momentum tensor $T^{\mu \nu} \equiv T^{\mu \nu}_\phi + T^{\mu \nu}_{\rm pl}$ is,
\bea\label{eq:EM:conservation}
    \partial_\mu T^{\mu \nu} = 0 \,.
\eea
In full generality, the scalar and plasma contributions read
\begin{subequations}\label{eq:EM:components}
\bea
    T_\phi^{\mu\nu} &= \partial^\mu\phi\,\partial^\nu\phi - \eta^{\mu\nu}\!\left(\tfrac{1}{2}\partial_\alpha\phi\,\partial^\alpha\phi - V_0(\phi)\right) \,,
\eea
\bea
    T_{\rm pl}^{\mu\nu} &= \sum_i \int \!\frac{d^3k}{(2\pi)^3 E_i}\, k^\mu k^\nu f_i(z,\vec{k}) \,,
\eea
\end{subequations}
where $\eta^{\mu\nu}$ is the Minkowski metric,\footnote{We adopt the signature $(+,-,-,-)$.} the scalar potential $V_0(\phi) = V_{\rm tree}(\phi) + V_{\rm CW}(\phi)$ includes the tree-level term and Coleman-Weinberg correction, and the sum runs over all plasma species with distribution functions $f_i(z,\vec{k})$.

In LTE, the plasma energy-momentum tensor can be written in perfect fluid form,
\bea\label{eq:Teq:LTE}
    T_{\rm pl}^{\mu \nu} \big|_{\rm LTE} = T_{\rm eq}^{\mu \nu} = w u^\mu u^\nu - \eta^{\mu \nu} p_T \,,
\eea
where $w$ is the enthalpy, $p_T$ is the thermal pressure, and $u^\mu$ is the fluid four-velocity, which in the wall frame reads $u^\mu = \gamma(1,0,0,-v)$. These and other thermodynamic quantities associated with the plasma can be computed from the finite-temperature contribution to the potential, $V_T(\phi,T)$. In particular, one has for the local pressure, energy, enthalpy, and entropy densities of the plasma
\bea
	p_T = - V_T \,, \quad e_T = V_T - T \frac{\partial V_T}{\partial T} \,, \quad w = - T \frac{\partial V_T}{\partial T} \,, \quad s = - \frac{\partial V_T}{\partial T} \,.
\eea
Meanwhile, the scalar field contributes to the total pressure and energy densities
\bea
	p_\phi = - V_0 \,, \quad e_\phi = V_0 \,,
\eea
with the scalar contribution to the enthalpy and entropy vanishing due to the temperature-independence of $V_0$. The total local pressure and energy densities are given by the sum of the scalar and plasma terms,
\bea
	p = p_\phi + p_T \,, \quad e = e_\phi + e_T \,,
\eea
while $w = w_T$ and $s = s_T$ come entirely from the plasma contribution. Recalling the definition of the finite-temperature effective potential $V_{\rm eff}(\phi,T) \equiv V_0(\phi) + V_T(\phi,T)$, we see that we could have equivalently defined the thermodynamic quantities for the scalar-plasma system from this object as
\bea
    p = - V_{\rm eff} \,, \quad e = V_{\rm eff} - T \frac{\partial V_{\rm eff}}{\partial T} \,, \quad w = - T \frac{\partial V_{\rm eff}}{\partial T} \,, \quad s = -  \frac{\partial V_{\rm eff}}{\partial T} \,.
\eea
See Appendix~\ref{app:Veff} for details on computing $V_{\rm eff}$ in a given model.

These local thermodynamic quantities will generically differ between the symmetric phase in front of the wall and the broken phase behind it, and so we differentiate them with $+$ and $-$ subscripts, respectively. It is convenient to characterize the thermodynamic differences between these two phases in terms of a small number of dimensionless parameters. We thus introduce the phase transition strength parameter\footnote{There are several different definitions of the phase transition strength used in the literature. We adopt the definition advocated for in~\cite{Giese:2020rtr}, which uses the pseudo-trace $\bar{\theta}$.}
\bea\label{eq:strength:param:def}
    \alpha_{\bar{\theta}} = \frac{ ( e_+ - e_- ) - ( p_+ - p_- )/(c_s^-)^2}{3 w_+} \,,
\eea
where $c_s^2 = dp/de$ is the squared sound speed and $c_s^-$ refers to its value in the broken phase. We also introduce the ratio of enthalpies
\bea\label{eq:psi:def}
    \psi = \frac{w_-}{w_+} \,,
\eea
which quantifies the change in relativistic degrees of freedom between the two phases. These expressions simplify upon fixing an equation of state (EOS), such as the bag or template model~\cite{Ai:2023see,Giese:2020rtr}. We work throughout with the completely general EOS determined by $V_{\rm eff}$.

\subsection{Hydrodynamic Matching Conditions}
\label{sec:hydromc}

The hydrodynamics of first-order phase transitions are governed by energy–momentum conservation. We focus on the late stage of bubble expansion, when the wall has reached its terminal velocity $v_w$ and the bubble radius is much larger than the wall thickness, allowing the wall to be treated as a planar discontinuity. In the wall frame, where the configuration is stationary, energy-momentum conservation~\eqref{eq:EM:conservation} leads to two independent equations
\bea
    \partial_z T^{z0} = 0 \,, \quad \partial_z T^{zz} = 0 \,,
\eea
where we have taken the wall to expand in the $z$-direction. Equating these fluxes immediately in front of and behind the wall yields~\cite{Espinosa:2010hh}
\begin{subequations}\label{eq:EMConservation}
\bea\label{eq:EMConservation1}
    w_+ \gamma_+^2 v_+ = w_- \gamma_-^2 v_- \,,
\eea
\bea\label{eq:EMConservation2}
    w_+ \gamma_+^2 v_+^2 + p_+ = w_- \gamma_-^2 v_-^2 + p_- \,,
\eea
\end{subequations}
where $+/-$ denote quantities in the symmetric/broken phase. Here, $v>0$ is the plasma velocity measured in the wall frame, $\gamma = 1/\sqrt{1-v^2}$ is the corresponding Lorentz factor, $p$ is the total pressure, and $w$ is the enthalpy density. We use three frames: the wall frame, in which the wall is at rest and $v_\pm$ are defined; the asymptotic plasma frame, in which the unperturbed plasma far from the bubble is at rest and $v_w $ is defined; and the local plasma rest frame, in which the fluid at a given point is at rest. The last varies from point to point wherever the fluid is moving, and is the frame in which the equilibrium distribution takes its standard isotropic form.

These conservation conditions must be supplemented by two boundary conditions, which depend explicitly on $v_w$ and on the hydrodynamic mode of the bubble expansion (see Sec.~\ref{sec:BC}, or Ref.~\cite{Espinosa:2010hh} for a more detailed discussion). Consequently, these relations provide four equations for the five quantities $\{v_w, v_+, v_-, T_+, T_- \}$ and are therefore insufficient to fully determine the system.

Typically, the remaining condition is supplied by the scalar field equation of motion, which determines the force on the wall and hence its terminal velocity~\cite{Moore:1995si,Konstandin:2014zta,Laurent:2020gpg,Laurent:2022jrs}. In practice, determining the wall velocity using this approach requires solving a coupled system for the scalar-field profile and the hydrodynamic response of the plasma, which can be numerically involved. In LTE, however, the EoM can be replaced by an equivalent closure relation obtained from entropy conservation~\cite{Ai:2021kak,Ai:2023see}
\bea\label{eq:entropyConservation}
    s_+ \gamma_+ v_+ = s_- \gamma_- v_- \,,
\eea
or equivalently, $\gamma_+ T_+ = \gamma_- T_-$.
Using Eq.~(\ref{eq:entropyConservation}) as a third matching condition allows for a much more efficient algorithm for calculating the terminal velocity in LTE~\cite{Carena:2025flp}. It also motivates our more general closure relation, based on entropy production, for situations beyond LTE, which we develop in Sec.~\ref{sec:entropyProd}.

\subsection{Boundary Conditions}\label{sec:BC}

\noindent The complete hydrodynamic solution is specified by five unknown quantities: $\{ v_w, v_+, v_-, T_+, T_- \}$.
The two energy-momentum conservation conditions~\eqref{eq:EMConservation1} and~\eqref{eq:EMConservation2} plus the entropy condition~\eqref{eq:entropyConservation} impose three matching conditions. Two boundary conditions are thus required to close this system.

\begin{figure}[t]
    \centering
    \includegraphics[width=0.8\linewidth]{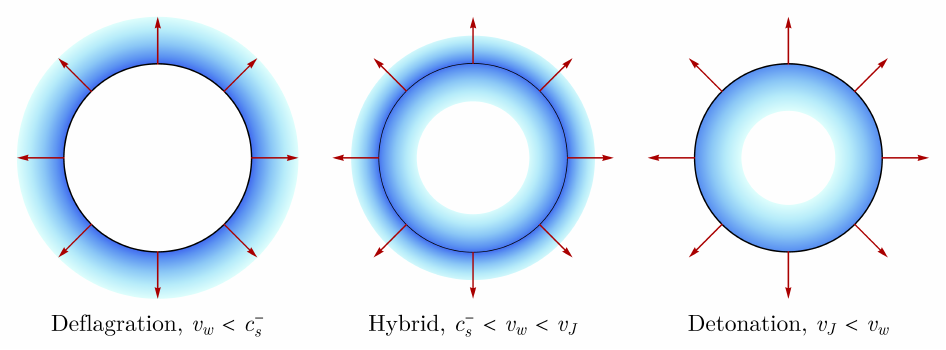}
    \caption{Schematic of the three possible hydrodynamic profiles for the fluid surrounding the expanding bubble}
    \label{fig:hydro:profiles}
\end{figure}

The appropriate boundary conditions depend on the global hydrodynamic profile of the fluid surrounding the expanding bubble. There are three possible branches\footnote{Other types of solutions exist for inverse phase transitions which satisfy $\alpha_{\bar\theta}<0$. We will only consider here the usual case $\alpha_{\bar\theta}>0$; we refer the reader to Ref.~\cite{Barni:2024lkj} for more details about these solutions.}---deflagration, hybrid, and detonation~\cite{Espinosa:2010hh}---whose profiles are differentiated based on whether the disturbance in the plasma propagates ahead of the wall (deflagration), behind the wall (detonation), or both (hybrid). See Fig.~\ref{fig:hydro:profiles} for a schematic.

Perhaps the simplest case is the detonation branch, which occurs for sufficiently fast walls. The plasma in front of the wall remains unperturbed while a rarefaction wave trails the wall. The boundary conditions for this profile are thus\footnote{Relations such as $v_+ = v_w$  hold because the fluid on that side of the wall is at rest in the asymptotic plasma frame.
}
\bea\label{eq:detonation:BC}
    \text{Detonation:} \quad v_+ = v_w \,, \quad T_+ = T_n \,.
\eea

In the opposite limit is the deflagration branch, which occurs for subsonic walls $v_w < c_s^-$, where $c_s^\pm $ denotes the sound speed evaluated in the $\pm$ phase at temperature $T_\pm$. Here, the wall is preceded by a shock wave which heats and accelerates the plasma, while the fluid behind is at rest. This leads us to identify
\bea\label{eq:deflagration:BC}
    \text{Deflagration:} \quad v_- = v_w \,, \quad T_{\text{sh},+} = T_n \,,
\eea
where $T_{\text{sh},+}$ is the temperature of the plasma in front of the shock. Note that because the region between the shock and the wall has nontrivial fluid and temperature profiles, $T_+$ and $v_+$ are not fixed directly by the state of the unperturbed plasma, but rather must be obtained by integrating the hydrodynamic profiles from the wall to the shock front, in front of which the plasma is unperturbed. We use the numerical shooting method described in Sec.~2.4.2 of Ref.~\cite{Carena:2025flp} to determine the values of $v_+$ and $T_+$ at the wall.

Between these regimes is the hybrid profile, characterized by both shock and rarefaction waves. Because the leading edge of the rarefaction wave is sonic, we identify $v_-$ with the sound speed in the broken phase, $c_s^-$. As in the deflagration case, the temperature of the plasma in front of the shock $T_{\text{sh},+}$ should be identified with the nucleation temperature $T_n$. Thus,
\bea\label{eq:hybrid:BC}
    \text{Hybrid:} \quad v_- = c_s^-(T_-) \,, \quad T_{\text{sh},+} = T_n \,.
\eea
Again, the numerical shooting algorithm should be used to relate these boundary conditions to quantities at the wall.

The boundary between the hybrid and detonation branches is set by the Jouguet velocity $v_J$, defined as the wall velocity for which, with the detonation boundary conditions~\eqref{eq:detonation:BC}, the fluid immediately behind the wall is sonic,
\bea
    v_-(v_w = v_J) = c_s^-(T_-) \,.
\eea
Thus, walls with $v_w > v_J$ have a detonation profile, walls with $c_s^- < v_w < v_J$ a hybrid profile, and walls with $v_w < c_s^-$ a deflagration. We summarize the boundary conditions for these three branches in Table~\ref{tab:BC}.

\begin{table}[h]
    \centering
    \hspace*{-0.2cm}
    \begin{tabular}{|c||c|c|c|}
    \hline
        & \textbf{Deflagration} & \textbf{Hybrid} & \textbf{Detonation}  \\
    \hline
    $v_w$  range & $v_w < c_s^-$ & $c_s^- < v_w < v_J$ & $v_J < v_w$ \\
    \hline
    Wall BC & $v_- = v_w$  & $v_- = c_s^-$ & $v_+ = v_w$, $T_+ = T_n$ \\
    \hline
    Shock BC & $T_{\rm sh,+} = T_n$ & $T_{\rm sh,+} = T_n$ & --- \\
    \hline
    Numerical strategy & Shooting & Shooting & Direct \\
    \hline
    \end{tabular}
    \caption{Summary of the hydrodynamic profiles and their boundary conditions}
    \label{tab:BC}
\end{table}

\subsection{An Algorithm for Wall Velocity in LTE}\label{sec:LTE:algorithm}

For a trial value of $v_w$, the two matching conditions~\eqref{eq:EMConservation} together with the appropriate hydrodynamic boundary conditions determine the fluid state at the wall, i.e. $v_\pm$ and $T_\pm$. In LTE, the remaining entropy conservation condition~\eqref{eq:entropyConservation} can then be used as a closure relation to determine the self-consistent value of the terminal wall velocity $v_w$.

In practice, we use the following algorithm~\cite{Carena:2025flp}:
\begin{enumerate}
    \item \textit{Determining $v_J$}: Start from a large value $v_w \rightarrow 1$, corresponding to a detonation profile, and solve for $v_-$. Repeat, decreasing $v_w$, until the fluid immediately behind the wall becomes sonic, $v_- = c_s^-$. Identify the corresponding $v_w$ as the Jouguet velocity $v_J$.
    \item \textit{Determining profile}: Evaluate the residual $R_{\rm LTE} \equiv 1-(s_- \gamma_- v_-)/(s_+ \gamma_+ v_+)$ at $v_w = v_J$, where this quantity is maximal, since the heating of the plasma by the shock in front of the wall, and with it the backreaction on the wall, is largest there~\cite{Carena:2025flp}. If $R_{\rm LTE}|_{v_w = v_J} < 0$, no deflagration or hybrid solution exists: in the LTE approximation the wall keeps accelerating and runs away, $v_w\to 1$. Otherwise, the solution is either a deflagration or hybrid, and we proceed to step 3.
    \item \textit{Determining $v_w$}: Keep decreasing $v_w$, solving for the fluid profile at the wall using deflagration or hybrid boundary conditions as appropriate, until $R_{\rm LTE}$ changes sign. The LTE terminal velocity $v_w$ is obtained by finding the root $R_{\rm LTE}(v_w) = 0$.
\end{enumerate}

\section{Microscopic Entropy Production in FOPTs}
\label{sec:entropyProd}

Let us now go beyond the LTE approximation and consider scenarios in which the passage of the wall drives the plasma out of local thermal equilibrium, leading to a net entropy production $\Delta S > 0$. If this entropy production can be calculated independently of the hydrodynamic matching conditions, it would provide the additional closure relation needed to determine the terminal wall velocity in these more general out-of-equilibrium scenarios, in analogy to the role played by entropy conservation in LTE.

We begin in Sec.~\ref{sec:microscopic:framework} by deriving a general expression for the entropy production in terms of the out-of-equilibrium contributions to the distribution functions for the plasma species, $\delta f_i$. We denote this microscopic entropy production by $\Delta S_{\rm micro}$. Since its evaluation requires solving for the out-of-equilibrium distribution functions, it must in general be done numerically. Analytic expressions can be obtained in certain regimes, however. In Sec.~\ref{sec:nearLTE}, we derive an expression valid in the near-LTE regime, $\Delta S_{\rm micro}^{\rm NLTE}$, while in Sec.~\ref{sec:ballistic}, we derive one valid in the ballistic regime, $\Delta S_{\rm micro}^{\rm ball}$. In Sec.~\ref{sec:interpolation}, we construct an approximation for the full entropy production by interpolating between these limits, yielding $\Delta S_{\rm micro}^{\rm int}$. Finally, in Sec.~\ref{sec:vw:beyond:LTE} we describe how the terminal-wall-velocity-finding algorithm of Sec.~\ref{sec:LTE:algorithm} can be generalized to accommodate the entropy production closure relation. This leads to an efficient and practical prescription for determining the wall velocity even in out-of-equilibrium scenarios.

\subsection{General Framework}\label{sec:microscopic:framework}

We begin by deriving the general expression for the microscopic entropy production $\Delta S_{\rm micro}$ due to the plasma's deviation from equilibrium as the wall passes through. We work in the rest frame of the bubble wall, which we take to be planar and moving in the $+z$-direction in the asymptotic plasma frame. Our starting point is the conservation of the total energy-momentum tensor, whose scalar and plasma contributions were given in Eq.~(\ref{eq:EM:components}). The distribution functions appearing in the plasma term $T_{\rm pl}^{\mu \nu}$ can each be decomposed into an equilibrium part plus a deviation,
\bea\label{eq:feq}
    f_i = f_{i}^{\rm eq} + \delta f_i \,, \quad \text{with} \quad f_{i}^{\rm eq} = \frac{1}{e^{ \mathcal{E}_i } \pm 1} \,,
\eea
where we have introduced the dimensionless energy,
\bea\label{eq:mathcal:E:def}
    \mathcal{E}_i = \frac{\gamma(E_i + v k_z)}{T} \,.
\eea
Here $E_i$ and $k_z$ are the energy and $z$-momentum of the particle in the wall frame, and $v(z)$ and $T(z)$ are the local fluid velocity and temperature. In terms of the fluid four-velocity $u^\mu$ introduced below Eq.~(\ref{eq:Teq:LTE}),  $\mathcal{E}_i = u_\mu k^\mu / T$ is the energy of the particle in the local plasma rest frame of Sec.~\ref{sec:hydromc}, in units of the local temperature.

The plasma energy-momentum tensor can thus be expressed as $T_{\rm pl}^{\mu\nu} = T_{\rm eq}^{\mu\nu} + T_{\rm out}^{\mu\nu}$. The equilibrium contribution can be written in perfect fluid form, as shown in Eq.~(\ref{eq:Teq:LTE}). Meanwhile, the out-of-equilibrium contribution is
\bea\label{eq:Tout:def}
    T_{\rm out}^{\mu \nu} = \sum_i \int \!\frac{d^3k}{(2\pi)^3 E_i}\, k^\mu k^\nu \,\delta f_i(z,\mathbf{k}) \,.
\eea

Note that inside the wall, the decomposition in Eq.~(\ref{eq:feq}) is not unique. The hydrodynamic boundary conditions fix the asymptotic temperature and fluid velocities on the two sides of the wall, $T_\pm$ and $v_\pm$, but do not determine their profiles inside the wall, $T(z)$ and $v(z)$. Since the plasma is out of equilibrium here, there is in fact no unique definition for these quantities in the wall. Since $T(z)$ and $v(z)$ enter the definition of $f_i^{\rm eq}$ through $\mathcal{E}_i$, different choices lead to different equilibrium distributions. The deviations $\delta f_i$ change accordingly such that the full distribution $f_i = f_i^{\rm eq} + \delta f_i$ is unchanged. We will exploit this freedom of choosing different profiles which share the same asymptotic values when we consider the ballistic limit in Sec.~\ref{sec:ballistic}.

Imposing total energy-momentum conservation~\eqref{eq:EM:conservation} leads to
\bea\label{eq:intermediate:EM:cons}
    \partial^\nu\phi & \left[\partial^2\phi + \partial_\phi V_{\rm eff}
    + \frac{1}{2} \sum_i \partial_\phi m_i^2 \int \!\frac{d^3k}{(2\pi)^3 E_i}\, \delta f_i \right] \\
    & - s\partial^\nu T + \partial_\mu(w u^\mu u^\nu) + \partial_\mu T_{\rm out}^{\mu\nu} - \frac{1}{2} \sum_i \,\partial^\nu m_i^2 \int \!\frac{d^3k}{(2\pi)^3 E_i}\, \delta f_i = 0 \,,
\eea
where $m_i^2$ is the squared mass of species $i$. The bracketed term in the first line vanishes by the scalar-field EoM. Projecting the remaining second line onto the fluid four-velocity $u_\nu$ gives
\bea\label{eq:energy:conservation:projection}
    T\,\partial_\mu S^\mu + u_\nu \partial_\mu T_{\rm out}^{\mu\nu} - \frac{1}{2} \sum_i u^\mu \partial_\mu m_i^2 \int \!\frac{d^3k}{(2\pi)^3 E_i}\, \delta f_i = 0 \,,
\eea
where we have defined the entropy current $S^\mu \equiv u^\mu s$. In the LTE limit where $\delta f_i = 0$, the last two terms vanish, and one recovers the entropy conservation law $\partial_\mu S^\mu = 0$. One thus sees that entropy conservation is equivalent to the scalar EoM under LTE, as originally exploited in~\cite{Ai:2021kak}. More generally, however, the moving wall drives the plasma out of equilibrium such that $\delta f_i \neq 0$, leading to entropy production.

For a given hydrodynamic configuration, we define the entropy-flux discontinuity across the wall as
\bea\label{eq:DeltaS:hydro}
    \Delta S_{\rm hydro} & \equiv \int \! dz\, \partial_\mu S^\mu \\
    & = s_- \gamma_- v_- - s_+ \gamma_+ v_+ \,.
\eea
This quantity is determined entirely by the asymptotic hydrodynamic states and characterizes the net change in entropy flux across the wall.
It is useful to introduce a second definition of the entropy-flux discontinuity, written in terms of the out-of-equilibrium deviations $\delta f_i$, which coincides with $\Delta S_{\rm hydro}$ only when the scalar EoM is satisfied. Dividing Eq.~(\ref{eq:energy:conservation:projection}) by $T$, integrating over $z$, and using the definition of $T_{\rm out}^{\mu\nu}$ in Eq.~(\ref{eq:Tout:def}), we obtain the microscopic entropy production
\bea\label{eq:DeltaS}
    \Delta S_{\rm micro} \equiv -\sum_i \int \! dz\, \frac{u_\mu}{T} \left[ \partial_\nu \int \!\frac{d^3k}{(2\pi)^3 E_i}\, k^\mu k^\nu \,\delta f_i - \frac{1}{2}\,\partial^\mu m_i^2 \int \!\frac{d^3k}{(2\pi)^3 E_i}\, \delta f_i \right] \,.
\eea
This expression shows that the entropy production is determined by deviations of the plasma from equilibrium, $\delta f_i \neq 0$. The first term in brackets describes the spatial variation of the energy-momentum carried by these deviations, while the second term accounts for the coupling of $\delta f_i$ to the spatially varying particle masses.

In motivating the definition of $\Delta S_{\rm micro}$ above, the scalar EoM was used to eliminate the top line of Eq.~(\ref{eq:intermediate:EM:cons}). Consequently, $\Delta S_{\rm hydro} = \Delta S_{\rm micro}$ holds for a self-consistent solution of the coupled scalar-field and plasma dynamics (i.e. a solution for which the scalar EoM is satisfied). This need not be true for an arbitrary trial wall velocity. We therefore evaluate both $\Delta S_{\rm micro}$ and $\Delta S_{\rm hydro}$ for each trial configuration and impose $\Delta S_{\rm hydro} = \Delta S_{\rm micro}$ as a self-consistency relation for determining the terminal wall velocity corresponding to the physical solution, as will be described in Sec.~\ref{sec:vw:beyond:LTE}.

Let us now proceed to simplify Eq.~(\ref{eq:DeltaS}). Using the identity $d^3k/(2E_i) = d^4 k \delta(k^2 - m_i^2)\Theta(k_0)$ and integrating by parts in momentum space, Eq.~(\ref{eq:DeltaS}) becomes
\bea
    \Delta S_{\rm micro} = -\sum_i \int dz\,\frac{u_\mu}{T}\int \frac{d^4k}{(2\pi)^3}\,
    k^\mu \left(k^\nu \partial_\nu + \frac{1}{2}\partial_\nu m_i^2\,\partial_{k_\nu}\right)
    \!\left[2\delta f_i\,\delta(k^2 - m_i^2)\Theta(k_0)\right] \,.
\eea
The operator in the parentheses can be identified with the Liouville operator for a particle with a space-dependent mass,
\bea\label{eq:Liouville:op:def}
    \mathcal{L}_i = k^\nu \partial_\nu + \frac{1}{2}\partial_\nu m_i^2 \,\partial_{k_\nu} \,.
\eea
For the stationary planar wall considered here, it reduces to $\mathcal{L}_i=k_z\partial_z-\frac{1}{2}\partial_z m_i^2\,\partial_{k_z}$. Since the Liouville operator annihilates the mass-shell delta function,
$\mathcal{L}_i[\delta(k^2 - m_i^2)] = 0$, after integrating by parts the expression simplifies to
\begin{subequations}\label{eq:entropyProd}
\begin{align}
    \Delta S_{\rm micro} &= -\sum_i \int \! dz \int \!\frac{d^3k}{(2\pi)^3E_i}\,
    \mathcal{L}_i[\delta f_i]\,\mathcal{E}_i \\
    &=\sum_i \int \! dz \int \!\frac{d^3k}{(2\pi)^3E_i}\,
    \delta f_i\,\mathcal{L}_i[\mathcal{E}_i]  \,,
\end{align}
\end{subequations}
with $\mathcal{E}_i$ defined in Eq.~\eqref{eq:mathcal:E:def}. To interpret this result, we note that the Liouville operator is the derivative along a particle's trajectory through the wall, accounting for both free streaming ($k^\nu \partial_\nu$) and local variations of the mass ($\frac{1}{2}\partial_\nu m_i^2 \partial_{k_\nu}$). Equivalently, $\Delta S_{\rm micro}$ measures how much the microscopic dynamics of particles deviate from adiabatic evolution along their trajectories in phase space. When $\delta f_i$ is stationary under the Liouville flow, no entropy is produced, while any departure signals the presence of irreversible processes driven by the variation of the scalar field, and of the fluid temperature and velocity, across the wall.

Eq.~(\ref{eq:entropyProd}) provides the general starting point for evaluating $\Delta S_{\rm micro}$. When the non-equilibrium contribution to the distribution $\delta f_i$ can be characterized explicitly, this expression can be evaluated directly. In the next two subsections, we examine two such cases. Before moving on to do so, we show how entropy production is related to the frictional force exerted on the bubble wall. In general, the factor $\mathcal{L}[\mathcal{E}_i]$ will contain terms proportional to $\partial_z m_i^2$, $\partial_z T$ and $\partial_z v$, i.e.
\bea\label{eq:Liouville:E:full}
    \mathcal{L}[\mathcal{E}_i] = \frac{k_z(E_i + v k_z)}{T} \partial_z \gamma + \frac{k_z^2 \gamma}{T} \partial_z v - \frac{k_z \gamma (E_i + v k_z)}{T^2} \partial_z T - \frac{\gamma v}{2 T} \partial_z m_i^2  \,.
\eea
For weak phase transitions ($\alpha_{\bar\theta}\ll 1/3$), $T(z)$ and $v(z)$ become nearly constant, and one can neglect the $\partial_z T$ and $\partial_z v$ terms. In this limit, Eq.~(\ref{eq:entropyProd}) reduces to
\bea\label{eq:entropyVSpressure}
    \Delta S_{\rm micro} \simeq - \frac{\gamma v}{2T} \sum_i\int dz\, \partial_z m_i^2\!\int\frac{d^3k}{(2\pi)^3 E_i}\delta f_i = \frac{\gamma v}{T}\mathcal{P}_{\rm out} \,,
\eea
where we define the out-of-equilibrium pressure on the wall
\bea\label{eq:P:out:def}
    \mathcal{P}_{\rm out} \equiv - \frac{1}{2} \sum_i\int dz\, \partial_z m_i^2\!\int\frac{d^3k}{(2\pi)^3 E_i}\delta f_i \,.
\eea
This shows that for weak phase transitions, entropy production is directly proportional to the out-of-equilibrium frictional pressure, $\mathcal{P}_{\rm out}$~\cite{Moore:1995si}. Additionally, since the second law of thermodynamics guarantees $\Delta S \geq 0$, $\mathcal{P}_{\rm out}$ must be a non-negative quantity. Therefore, out-of-equilibrium effects always decrease the wall velocity. This confirms that the LTE limit gives an upper bound on the wall velocity, as was shown in Ref.~\cite{Ai:2024btx}.

We stress that the condition $\Delta S_{\rm hydro}=\Delta S_{\rm micro}$ is formally equivalent to the pressure balance condition $\mathcal{P}_{\rm eq}+\mathcal{P}_{\rm out}+\Delta V_0=0$ used in conventional approaches, where $\mathcal{P}_{\rm eq}$ is the pressure exerted by the equilibrium part of the distributions and $\Delta V_0\equiv V_{0,-}-V_{0,+}$. The former is, however, much easier to estimate and implement, since $\Delta S_{\rm micro}$ vanishes identically in the LTE limit. In contrast, $\mathcal{P}_{\rm eq}$ is always nonzero and depends on the profiles $T(z)$ and $v(z)$ inside the wall, which are solutions of nonlinear hydrodynamic equations and cannot be approximated in a straightforward manner. Working with the entropy rather than the pressure avoids the need to evaluate these profiles, so that only the asymptotic values $T_\pm$ and $v_\pm$ are required: in the near-LTE limit they only enter through terms suppressed for weak transitions, while in the ballistic limit they can be eliminated altogether by a suitable choice of reference profiles (see Sec.~\ref{sec:ballistic}).

\subsection{Near-LTE Limit}
\label{sec:nearLTE}

Making use of Eq.~(\ref{eq:entropyProd}) requires one to solve the Boltzmann equation for the full distribution functions of all particles in the plasma, which is typically very numerically demanding. In certain limits, however, simpler analytic expressions can be derived. One such limit is the near-LTE regime, which we now consider.

In the strict LTE limit, $\delta f_i$ is vanishing, and so there is no entropy production: $\Delta S_{\rm micro}^{\rm LTE} = 0$. It is possible to derive corrections to this limit in the near-LTE regime, where the deviation from equilibrium is small but nonzero, by expanding in the deviation from equilibrium. In particular, one can use the Chapman-Enskog expansion of the Boltzmann equation, which we write as\footnote{We omit the species indices $i$ to avoid cluttering the notation here. Since our focus is the relaxation time approximation, which is diagonal in species space, it is trivial to restore them. A more complete discussion of the near-LTE limit, including species indices, can be found in Appendix~\ref{app:collision}.}
\bea\label{eq:BoltzmannEq}
    \mathcal{L}[f]+\frac{1}{\epsilon}\mathcal{C}[f] = 0 \,,
\eea
with $\mathcal{C}$ the collision operator and $\epsilon \ll 1$ a small expansion parameter. Since the two terms of Eq.~(\ref{eq:BoltzmannEq}) must cancel, a small $\epsilon$ forces $\mathcal{C}[f]$ to be of order $\epsilon$: the distribution must be close to an equilibrium one, for which $\mathcal{C}[f_{\rm eq}]=0$. Physically, this corresponds to a regime where the mean time between collisions is much smaller than the timescales associated with macroscopic variations of the plasma. Since collisions tend to drive the system towards equilibrium, small $\epsilon$ corresponds to the near-LTE limit. In general, one can expand the distribution function as
\bea\label{eq:chapmanExpansion}
    f = f_{\rm eq}+\sum_{n=1}^N \epsilon^n\delta f^{(n)} \,,
\eea
with $N$ the order of the truncation. Using $\mathcal{C}[f_{\rm eq}]=0$, the Boltzmann equation~(\ref{eq:BoltzmannEq}) can then be solved order by order for the functions $\delta f^{(n)}$. Here we focus on the leading-order contribution and so take $N=1$. Substituting Eq.~(\ref{eq:chapmanExpansion}) into Eq.~(\ref{eq:BoltzmannEq}) and linearizing $\mathcal{C}$ around equilibrium leads to the equation
\bea
    \mathcal{L}[f_{{\rm eq}}]+\mathcal{C}[\delta f^{(1)}] = \mathcal{O}(\epsilon) \,,
\eea
which to $\mathcal{O}(\epsilon^0)$ has the formal solution
\bea\label{eq:chapmanSolution}
    \delta f^{(1)}=-\mathcal{C}^{-1}\big[\mathcal{L}[f_{{\rm eq}}]\big] = - \mathcal{C}^{-1}\big[f_{{\rm eq}}'\,\,\mathcal{L}[\mathcal{E}]\big] \,,
\eea
where $f_{\rm eq}'= -e^{\mathcal{E}}/(e^{\mathcal{E}}\pm1)^2$.

Unfortunately, $\mathcal{C}$ is a complicated integral operator, and it is generally not possible to obtain its inverse analytically. Computing Eq.~(\ref{eq:chapmanSolution}) can therefore only be done numerically. To make further analytic progress, one must approximate $\mathcal{C}$ by a much simpler operator. One frequently used ansatz is the relaxation-time approximation (RTA)~\cite{ANDERSON1974466},
\bea\label{eq:relaxationTime}
    \mathcal{C^{\rm RT}}[\delta f] = \frac{\mathcal{E} T^2}{\tau} \delta f\,,
\eea
where the dimensionless parameter $\tau$ characterizes the lifetime of homogeneous perturbations in the plasma, $\tau/T$. The relaxation-time approximation replaces the full collision operator by a local operator characterized by a single relaxation timescale. While this does not reproduce the full spectrum of collision modes, it provides a simple way to parameterize the overall strength of collisional damping. This is sufficient here since, for weak transitions, the collision operator enters the NLTE limit only through a single momentum integral, $\int\!\frac{d^3k}{(2\pi)^3 E}\mathcal{C}^{-1}[f_{\rm eq}^\prime]$, and $\tau$ can be chosen to reproduce it exactly (see Eq.~(\ref{eq:tauDiagonal}) and Appendix~\ref{app:collision}). In this limit the RTA is therefore a choice of parameterization rather than an approximation.

Substituting Eq.~(\ref{eq:relaxationTime}) into Eqs.~(\ref{eq:chapmanSolution}) and (\ref{eq:entropyProd}), we obtain
\bea\label{eq:DeltaS:nearLTE}
    \Delta S_{\rm micro}^{\rm NLTE} = -\tau\int dz \int \frac{d^3k}{(2\pi)^3E}\,
    \frac{f_{{\rm eq}}'}{\mathcal{E} T^2}(\mathcal{L}[\mathcal{E}])^2 \,.
\eea
Note that this quantity is positive-definite since $f_{{\rm eq}}'<0$ and $\tau>0$, confirming that deviations from equilibrium can only increase the entropy. If we further assume that in the near-LTE limit the phase transition is weak, such that the terms proportional to $\partial_z T$ and $\partial_z v$ can be neglected, one has
\bea\label{eq:liouvilleE}
    \mathcal{L}[\mathcal{E}] = - \frac{\gamma v}{2 T} \partial_z m^2 \,.
\eea
Finally, because $T$ and $v$ vary only weakly across the wall for such a transition, we approximate the local combination $\gamma v/T$ by a representative average $\langle \gamma v/T \rangle$, where $\langle X\rangle\equiv (X_+ + X_-)/2$,\footnote{In principle, any definition of average can be proper for Eq.~(\ref{eq:DeltaSLTE}). We choose this specific definition to be consistent with the definition of average used in later texts.} when inserting this into Eq.~(\ref{eq:DeltaS:nearLTE}). The entropy production thus becomes

\bea\label{eq:DeltaSLTE}
    \boxed{\Delta S_{\rm micro}^{\rm NLTE} = -\frac{\tau}{4}\left\langle\frac{\gamma v}{T}\right\rangle^2\int\! dz\, (\partial_z m^2)^2 \int \! \frac{d^3k}{(2\pi)^3}\frac{f_{{\rm eq}}'}{TE^2} } \,,
\eea
where we have expressed the momentum integral in the local plasma rest frame, where $\mathcal{E} = E/T$.\footnote{Since the integral is Lorentz invariant, it can equivalently be evaluated in the local plasma rest frame at each point in the wall.} This expression depends on the scalar field profile $\phi(z)$ through the mass derivative $\partial_z m^2$. For simplicity, we approximate $\phi(z)$ by a tanh profile and evaluate its width $L$ by minimizing the scalar field action (see Appendix \ref{app:wallWidth}). At leading order in $\tau$, it is sufficient to use the LTE wall profile $\phi_{\rm LTE}(z)$, as out-of-equilibrium corrections only create $\mathcal{O}(\tau^2)$ contributions to Eq.~(\ref{eq:DeltaSLTE}), which we neglect. A high-$T$ expansion of Eq.~(\ref{eq:DeltaSLTE}) is also derived in Appendix \ref{app:highT}.

In order to use Eq.~(\ref{eq:DeltaS:nearLTE}) or Eq.~(\ref{eq:DeltaSLTE}), it is necessary to first determine the effective relaxation time $\tau$ for all the relevant species. Intuitively, one might think that we should determine $\tau$ by demanding that the RTA solution $\delta f^{\rm RT}$ match the full solution $\delta f$ of Eq.~(\ref{eq:chapmanSolution}). Such a condition is too restrictive, however; there is no single choice of $\tau$ that can reproduce the full solution $\delta f$ pointwise in phase space. Instead, we will determine $\tau$ by demanding that the out-of-equilibrium pressure on the wall~\eqref{eq:P:out:def} computed in the RTA reproduce that computed from the solution~\eqref{eq:chapmanSolution} with the full collision operator. (See the derivation in Appendix~\ref{sec:relaxation:time} for further detail on this procedure.) Since the pressure is the quantity relevant for the wall dynamics, this provides a physically meaningful condition. Doing so leads to the expression
\bea\label{eq:tauDiagonal}
    \tau =\frac{\int\frac{d^3k}{(2\pi)^3E}\mathcal{C}^{-1}[f_{\rm eq}']}{\int\frac{d^3k}{(2\pi)^3 E^2 T}f_{\rm eq}'} \,.
\eea
Note that this formula is valid when $\mathcal{C}$ is diagonal in species space. The more general case of collision mixing between species, as well as a complete derivation, is covered in Appendix~\ref{app:collision}.

At first glance, Eq.~(\ref{eq:tauDiagonal}) does not seem to provide that much of a simplification; one still has to compute and invert the full collision operator as well as perform the momentum integral in order to obtain $\tau$. The simplification comes in the fact that this only has to be performed once for a given model. The resulting $\tau$ can then be used in the much simpler Eq.~(\ref{eq:DeltaSLTE}) without having to repeatedly solve the full Boltzmann equation.

In practice, we determine $\tau$ using the package {\tt WallGo}~\cite{Ekstedt:2024fyq}, which computes the collision operator in a spectral basis, allowing the inverse to be obtained numerically. See Appendix~\ref{app:collision} for technical details. As an example, consider the case of a SM-like plasma during the electroweak phase transition, where the friction is dominated by the top quark and the electroweak gauge bosons. The results are shown in Table \ref{tab:relaxationTime}. Note that the difference between the relaxation times for the left- and right-handed tops comes from the fact that they are damped differently by the weak interactions.\footnote{It was originally thought that the top collision term is dominated by the strong interactions, which yields a log enhancement of the rates~\cite{Moore:1995si}. However, Ref.~\cite{vandeVis:2025plm} showed that some weak processes can lead to a power-law enhancement of the top collision term, making them competitive with the strong interactions.}

\begin{table}
    \centering
    \begin{tabular}{|c||c|c|c|}
    \hline
        Interactions & $\tau_{t_L}$ & $\tau_{t_R}$ & $\tau_{W/Z}$ \\
         \hline\hline
       QCD  & 59.3 & 59.3 & -- \\
       \hline
       QCD+Weak  & 19.6 & 59.2 & 128\\
       \hline
    \end{tabular}
    \caption{Dimensionless relaxation time for the left- and right-handed top quarks and the electroweak gauge bosons when only QCD interactions are included, or when both QCD and weak interactions are included. We assume only Standard Model fields.}
    \label{tab:relaxationTime}
\end{table}

\subsection{Ballistic Limit}
\label{sec:ballistic}

In the opposite limit to LTE, one can imagine a regime in which collisions are sufficiently infrequent that particles traverse the bubble wall with negligible interaction. Denoting the wall thickness by $L$ and the characteristic relaxation length by $\tau/T$, this corresponds to the limit $\tau/T \gg L$. There are two physically distinct regimes satisfying this condition, depending on the relation between the relaxation length and bubble radius $R$. We refer to the regime
\bea\label{eq:ballistic:limit}
    R \gg \tau/T \gg L \,,
\eea
as the \textit{ballistic limit}. In this regime, particles traverse the wall essentially collisionlessly, but the plasma still equilibrates far from the wall, at distances that are large compared with $\tau/T$ but small compared with the bubble radius, so that the fluid states $T_\pm$, $v_\pm$ on the two sides of the wall remain well defined. We distinguish this from the strictly collisionless limit $\tau/T \gg R \gg L$, for which collisions are sufficiently negligible that the plasma never equilibrates on the scale of the bubble. We will focus exclusively on the former regime~\eqref{eq:ballistic:limit}, which is both physically motivated (the relaxation length is set by the temperature, whereas the bubble radius is set by the Hubble length) and preserves the same asymptotic boundary conditions as the LTE case, allowing us to construct an interpolation between the two limits in Sec.~\ref{sec:interpolation}.

Our starting point for deriving the entropy production in the ballistic regime is the general expression for $\Delta S_{\rm micro}$ in Eq.~(\ref{eq:entropyProd}). Keeping the terms proportional to $\partial_z T$ and $\partial_z v$ in Eq.~(\ref{eq:Liouville:E:full}), it reads
\bea
    \Delta S_{\rm micro} = \int\! dz \left[ -\frac{\gamma v}{2T}\partial_z m^2 \int \! \frac{d^3k}{(2\pi)^3 E}\delta f + \partial_\mu\left(\frac{u_\nu}{T}\right) \int\!\frac{d^3k}{(2\pi)^3 E} k^\mu k^\nu \delta f \right] \,.
\eea
Writing $\delta f = f - f_{\rm eq}$ and using the equilibrium relations\footnote{As in Sec.~\ref{sec:nearLTE}, we omit the species index $i$, so that $w$ and $p_T$ here denote the enthalpy density and thermal pressure of a single species.}
\begin{subequations}
\begin{align}
\int \! \frac{d^3 k}{(2\pi)^3 E} k^\mu k^\nu f_{\rm eq} &= T^{\mu \nu}_{\rm eq} = w u^\mu u^\nu - \eta^{\mu \nu} p_T,\\
\int \! \frac{d^3 k}{(2\pi)^3 E} f_{\rm eq} &= -2\frac{\partial p_T}{\partial m^2},
\end{align}
\end{subequations}
this expression simplifies to
\bea\label{eq:Smicro:ball:inprogress}
    \Delta S_{\rm micro} = \Delta\left[\frac{\gamma v}{T}p_T\right]+\int\!dz\left[-\frac{\gamma v}{2T}\partial_z m^2\!\int\!\frac{d^3k}{(2\pi)^3E}\, f+\partial_\mu\left(\frac{u_\nu}{T}\right) \int\!\frac{d^3k}{(2\pi)^3E} k^\mu k^\nu f \right] \,,
\eea
where $\Delta X\equiv X_- -X_+$.

To proceed further, we now exploit the freedom to choose arbitrary profiles $T(z)$ and $v(z)$, provided these satisfy the asymptotic values $T_\pm$ and $v_\pm$ at $z \rightarrow \pm \infty$. As discussed in Sec.~\ref{sec:microscopic:framework}, different choices of profile will change the decomposition $f = f_{\rm eq} + \delta f$ while leaving the total distribution function $f$ unchanged. A convenient choice is step function profiles of the form
\bea
    T(z) &= T_- -\Delta T\, \Theta(z\pm\Lambda) \,, \\
    v(z) &= v_-  -\Delta v\, \Theta(z\pm\Lambda) \,,
\eea
where $\Theta$ is the Heaviside function and $\Lambda$ is a large length scale satisfying $\Lambda \gg \tau/T,L$. The advantage of such profiles is that the discontinuity is located far away from the wall at $z = \mp \Lambda$. As a result, the hydrodynamic variables are simply constants at the wall, while derivatives of the reference profiles are localized in regions where the physical distribution has reached its asymptotic equilibrium form. The former allows us to write $\tfrac{\gamma v}{T}\partial_z m^2=\tfrac{\gamma_\pm v_\pm}{T_\pm}\partial_z m^2$ while the latter implies $\partial_z(\tfrac{u^\nu}{T}) f = - \Delta[\tfrac{u^\nu}{T}] f_{\rm eq}(T_\mp,v_\mp) \delta(z\pm\Lambda)$. Evaluating Eq.~(\ref{eq:Smicro:ball:inprogress}) for the profile with the step at $- \Lambda$ and the profile with the step at $+ \Lambda$ and taking their average, we obtain
\bea
    \Delta S_{\rm micro} = \Delta\left[\frac{\gamma v}{T}p_T\right] - \Delta \left[ \frac{u_\nu}{T} \right] \left\langle T^{z \nu}_{\rm eq} \right\rangle - \frac{1}{2} \left\langle \frac{\gamma v}{T} \right\rangle \int dz \, \partial_z m^2 \int\!\frac{d^3k}{(2\pi)^3E} \,f \,.
\eea
where, as before, the average is defined as $\langle X\rangle\equiv (X_+ +X_-)/2$. We recognize the last term as being proportional to the total pressure on the wall,
\bea\label{eq:pressure:def}
    \mathcal{P}_{\rm tot} = - \frac{1}{2} \int dz \partial_z m^2 \int \! \frac{d^3 k}{(2\pi)^3 E} \, f(z,\mathbf{k}) \,,
\eea
where $\mathcal{P}_{\rm tot} = \mathcal{P}_{\rm eq} + \mathcal{P}_{\rm out}$ is the total pressure on the wall, including equilibrium and out-of-equilibrium contributions. Writing $T_{\rm eq}^{z\nu}$ in perfect fluid form~\eqref{eq:Teq:LTE} and simplifying the result with the identity $\Delta[ab]=\langle a\rangle\Delta b+\langle b\rangle\Delta a$, we finally arrive at the following expression for the microscopic entropy production
\bea\label{eq:DeltaS:gen}
    \Delta S_{\rm micro} = \left\langle \frac{\gamma v}{T} \right\rangle \left( \mathcal{P}_{\rm tot}+ \Delta p_T \right) + \Delta \left[ \frac{\gamma}{T} \right] \left\langle w \gamma^2 v \right\rangle - \Delta \left[ \frac{\gamma v}{T} \right] \left\langle w \gamma^2 v^2 \right\rangle \,.
\eea

Before moving on, let us demonstrate that imposing $\Delta S_{\rm micro} = \Delta S_{\rm hydro}$ on Eq.~(\ref{eq:DeltaS:gen}) is equivalent to the standard condition $\mathcal{P}_{\rm tot}= - \Delta V_0$. Again making use of the identity $\Delta[ab]=\langle a\rangle\Delta b+\langle b\rangle\Delta a$, Eq.~(\ref{eq:DeltaS:gen}) can be rewritten as
\bea
    \Delta S_{\rm micro} = \left\langle \frac{\gamma v}{T} \right\rangle \left( \mathcal{P}_{\rm tot}+ \Delta V_0 \right) + \Delta \left[ \frac{w \gamma v}{T} \right] - \left\langle \frac{\gamma}{T} \right\rangle \Delta[w \gamma^2 v] + \left\langle \frac{\gamma v}{T} \right\rangle \Delta \left[ w \gamma^2 v^2 + p \right] \,,
\eea
where $p = p_\phi + p_T$ is the total pressure, including both scalar field $p_\phi = - V_0$ and thermal plasma $p_T = - V_T$ contributions. Note that, when summed over all species, the last two terms both vanish by the energy-momentum conservation conditions of Eq.~(\ref{eq:EMConservation}). Additionally using $s = w/T$, one recognizes the second term as the hydrodynamic entropy flux discontinuity of Eq.~(\ref{eq:DeltaS:hydro}), $\Delta[w \gamma v/T] = \Delta[ s \gamma v] = \Delta S_{\rm hydro}$. Thus we have
\bea
    \Delta S_{\rm micro} = \left\langle \frac{\gamma v}{T} \right\rangle \left( \mathcal{P}_{\rm tot}+ \Delta V_0 \right) + \Delta S_{\rm hydro} \,.
\eea
We see that $\Delta S_{\rm micro} = \Delta S_{\rm hydro}$, as required for a self-consistent solution of the coupled scalar-field and plasma dynamics, only when the pressure matching condition $\mathcal{P}_{\rm tot}+ \Delta V_0 = 0$ is satisfied. This condition reflects the balance between the driving pressure from the vacuum energy difference and the total pressure from the plasma, which indeed should hold true for a steady-state terminal wall velocity.

In order to use Eq.~(\ref{eq:DeltaS:gen}), one needs to know the total pressure $\mathcal{P}_{\rm tot}$ associated with a trial fluid profile. Since Eq.~(\ref{eq:pressure:def}) involves the full distribution function, including the out-of-equilibrium contribution, it would naively seem that one still needs to solve the Boltzmann equation. Fortunately, however, there is a straightforward way to estimate $\mathcal{P}_{\rm tot}$ in the ballistic regime. Since particles do not collide while crossing the wall, their energy and transverse momentum are conserved in the wall frame, and the pressure is simply the flux of incoming particles times the momentum each of them transfers to the wall. Following the method of Ref.~\cite{Ai:2024btx}, one obtains
\bea\label{eq:ballisticPressure}
    \mathcal{P}_{\rm tot}^{\rm ball}\simeq \int \! \frac{d^3k}{(2\pi)^3}\,k_z \Delta k_z\frac{f_{\rm eq}(z\to \pm\infty)}{E(z\to\pm\infty)} \,,
\eea
where $\Delta k_z$ is the momentum exchanged between the particle and the wall, and $f_{\rm eq}$ and $E$ are to be evaluated at the boundary from which the corresponding particles come---that is, $+\infty$ for particles coming from the symmetric phase with $k_z<0$, and $-\infty$ for particles coming from the broken phase with $k_z>0$. Our expression for the microscopic entropy production in the ballistic regime thus becomes Eq.~(\ref{eq:DeltaS:gen}) with $\mathcal{P}_{\rm tot} \simeq \mathcal{P}_{\rm tot}^{\rm ball}$ given above, i.e.
\bea\label{eq:entropyBallistic}
    \boxed{\Delta S_{\rm micro}^{\rm ball} = \left\langle \frac{\gamma v}{T} \right\rangle \left( \mathcal{P}_{\rm tot}^{\rm ball} + \Delta p_T \right) + \Delta \left[ \frac{\gamma}{T} \right] \left\langle w \gamma^2 v \right\rangle - \Delta \left[ \frac{\gamma v}{T} \right] \left\langle w \gamma^2 v^2 \right\rangle } \,.
\eea
For particles that gain mass during the phase transition ($m_+ < m_-$), we denote their contribution to the total pressure by $\mathcal{P}^<$. This can be further decomposed into three contributions $\mathcal{P}^{<} = \mathcal{P}^<_{t+} + \mathcal{P}^<_{r} + \mathcal{P}^<_{t-}$ corresponding to three types of trajectories: particles incoming from the symmetric phase that are transmitted into the broken phase ($t_+$), particles incoming from the symmetric phase that are reflected back into the symmetric phase ($r$), and particles incoming from the broken phase that are transmitted into the symmetric one ($t_-$). Explicitly these contributions read~\cite{Ai:2024btx}
\begin{subequations}\label{eq:ballisticPressure2}
\begin{align}
    \mathcal{P}_{t_+}^{<}(m_+,m_-,v_+,T_+) &= \int\!\frac{d^3k}{(2\pi)^3}\,k_z\left(k_z+\sqrt{k_z^2-\Delta m^2}\right) \frac{f_{{\rm eq}}^+}{E_+} \,\Theta\left(-k_z-\sqrt{\Delta m^2}\right) \,,\\
    \mathcal{P}_{r}^{<}(m_+,m_-,v_+,T_+) &= \int\!\frac{d^3k}{(2\pi)^3}\,k_z\left(2k_z\right) \frac{f_{{\rm eq}}^+}{E_+} \,\Theta\left(k_z+\sqrt{\Delta m^2}\right) \,\Theta(-k_z) \,,\\
    \mathcal{P}_{t_-}^{<}(m_+,m_-,v_-,T_-) &= \int\!\frac{d^3k}{(2\pi)^3}\,k_z\left(\sqrt{k_z^2+\Delta m^2}-k_z\right) \frac{f_{{\rm eq}}^-}{E_-} \,\Theta\left(k_z\right) \,,
\end{align}
\end{subequations}
with $\Delta m^2=m_-^2-m_+^2$, $f_{\rm eq}^\pm = f_{\rm eq}(z\to \pm\infty)$, and $E_\pm = E(z \to \pm \infty)$. The arguments are the masses in front of and behind the wall, and the fluid velocity and temperature on the side from which the particles arrive. Note that each of these contributions is always positive. Analogous expressions hold for particles that lose mass during the phase transition ($m_+ > m_-$), except that the contribution to the pressure is now negative and the roles of the bubble interior and exterior are exchanged. Denoting the contribution to the total pressure for such particles by $\mathcal{P}^>$, one has
\begin{subequations}
\begin{align}
    \mathcal{P}_{t_+}^{>}(m_+,m_-,v_+,T_+) &= -\mathcal{P}_{t_-}^{<}(m_-,m_+,-v_+,T_+) \,,\\
    \mathcal{P}_{r}^{>}(m_+,m_-,v_-,T_-) &= -\mathcal{P}_{r}^{<}(m_-,m_+,-v_-,T_-) \,,\\
    \mathcal{P}_{t_-}^{>}(m_+,m_-,v_-,T_-) &= -\mathcal{P}_{t_+}^{<}(m_-,m_+,-v_-,T_-) \,.
\end{align}
\end{subequations}
Restoring for the moment the species indices, the total pressure on the wall is given by the sum
\bea
    \mathcal{P}_{\rm tot}^{\rm ball} = \sum_i \mathcal{P}^<_{(i)} + \sum_j \mathcal{P}^>_{(j)} \,,
\eea
with $i$ running over the species that gain mass and $j$ running over those that lose mass in the transition.

Before moving on, let us say a few words about the validity of the ballistic pressure estimate above. Eq.~(\ref{eq:ballisticPressure}) assumes that the flux of particles hitting the wall originates from a thermal bath located at a distance $L_{T} \sim \mathcal{O}(\tau/T)$ from the wall, and that these particles arrive at the wall unperturbed (i.e. without undergoing collisions), which is why the equilibrium distribution function $f_{\rm eq}$ appears in these formulas. This assumption is of course not strictly correct. The collision rate scales as $\Gamma\sim\mathcal{O}(T/\tau)$, so the average number of collisions a particle undergoes before hitting the wall remains of order one even in the ballistic limit,
\begin{align}
    \lim_{\tau\to\infty}\Gamma(\tau) L_{T}(\tau) \sim \mathcal{O}(1) \,.
\end{align}
The incoming flux can therefore in principle be significantly perturbed before reaching the wall, and the distribution entering Eq.~(\ref{eq:ballisticPressure}) could be non-thermal. Collisions among thermal particles do not change their distribution, so this can only happen through collisions with particles that have already interacted with the wall.

Physically, such a scenario arises when reflected off-equilibrium particles scatter off the incoming thermal ones. Because this effect requires interactions between particles of different momenta, it cannot be captured by the relaxation time approximation, which is diagonal in momentum space. This effect has not yet been studied numerically, so the size of the resulting error on the pressure remains unknown. Its magnitude must nevertheless be proportional to the fraction of reflected particles, since it originates from interactions between the reflected and incoming fluxes. It is therefore suppressed in regimes where reflections are subdominant. For example, in the ultra-relativistic limit $\gamma_w \gg 1$, only a fraction of the particles of the order $1/\gamma_w^4$ is reflected, while in the limit of small mass variation, reflections are suppressed by $\sqrt{\Delta m^2}/T$. Away from these limits, the deviation from Eq.~(\ref{eq:ballisticPressure}) is determined by the form of the collision operator. In particular, since the off-equilibrium particles belong to the heavy species, only the fraction $\Gamma_{\rm heavy}/\Gamma_{\rm tot}$ of an incoming particle's collisions, those with heavy species, can perturb it. For a Standard Model-like plasma at the electroweak scale, this should amount to a subdominant correction of order 10--20\%, and we therefore neglect it in the remainder of this paper.\footnote{The top quark interacts with a similar magnitude to all the quarks and gluons, so $\frac{\Gamma_{{\rm heavy}}^t}{\Gamma_{\rm tot}^t}\sim\frac{g_{\rm top}^\star}{g_{\rm quarks}^\star+g_{\rm gluons}^\star}\sim10-20\%$. Similarly, the $W/Z$ bosons interact with similar strength with all the left-handed fermions, the Higgs and the $W/Z$ bosons, so $\frac{\Gamma_{{\rm heavy}}^W}{\Gamma_{\rm tot}^W}\sim\frac{g_{\rm LH\ top}^\star+g_{W}^\star}{g_{\rm LH}^\star+g_{W}^\star+g_{h}^\star}\sim20\%$.}

\subsection{Interpolation}\label{sec:interpolation}

In the previous two subsections, we derived approximations for the entropy production in two opposite regimes. When collisions are efficient (small $\tau$), the plasma is expected to remain close to equilibrium, and the near-LTE expression for the entropy production $\Delta S_{\rm micro}^{\rm NLTE}$ in Eq.~(\ref{eq:DeltaSLTE}) applies. Conversely, when the mean free path becomes very long (large $\tau$), deviations from equilibrium are damped only far from the wall, and the ballistic expression for the entropy production $\Delta S_{\rm micro}^{\rm ball}$ in Eq.~(\ref{eq:entropyBallistic}) applies. One can approximate the microscopic entropy production in intermediate regimes by interpolating between these two limits. Since different plasma species can be in different regimes, we perform this interpolation individually for each species, restoring the index $i$ for this section.

Such an interpolation is well motivated since the entropy production is expected to be a monotonically increasing function of $\tau_i$ \cite{Ai:2024btx}, increasing from $0$ at $\tau_i=0$ to $\Delta S_{\rm micro}^{\text{ball},i}$ as $\tau_i\to\infty$. Accordingly, we require the interpolating function $\Delta S_{\rm micro}^{\text{int},i}(\tau_i)$ to satisfy\footnote{In principle, these conditions are valid only for the total entropy of the plasma. But to keep the interpolation simple, we apply this to each species individually, and we find that this holds in practice for all trial $v_w$.}
\begin{align}
    \frac{d}{d\tau_i} \Delta S_{\rm micro}^{\text{int},i} > 0 \,, \quad \text{and} \quad 0< \Delta S_{\rm micro}^{\text{int},i} < \Delta S_{\rm micro}^{\text{ball},i} \,.
\end{align}
The ratio $\Delta S_{\rm micro}^{\text{NLTE},i}/\Delta S_{\rm micro}^{\text{ball},i}$ provides a natural indicator of the relevant regime. When this becomes very large, the assumptions underlying the Chapman-Enskog expansion used to derive $\Delta S_{\rm micro}^{\text{NLTE},i}$ are strongly violated, signaling large deviations from equilibrium, and so the ballistic description should be more accurate. Conversely, when $\Delta S_{\rm micro}^{\text{NLTE},i}/\Delta S_{\rm micro}^{\text{ball},i}$ becomes small, deviations from equilibrium are small and the Chapman-Enskog expansion should be reliable. We therefore require the interpolated entropy production $\Delta S_{\rm micro}^{\text{int},i}(\tau_i)$ to satisfy
\begin{align}
    \Delta S^{\text{int},i}_{\rm micro}(\tau_i)=\left\lbrace
    \begin{matrix}
    \Delta S_{\rm micro}^{\text{NLTE},i}(\tau_i) + \mathcal{O}(\tau_i^2) \,, & \Delta S_{\rm micro}^{\text{NLTE},i}/\Delta S_{\rm micro}^{\text{ball},i} \ll 1 \,, \\
    \Delta S_{\rm micro}^{\text{ball},i} +\mathcal{O}(1/\tau_i) \,, & \Delta S_{\rm micro}^{\text{NLTE},i}/\Delta S_{\rm micro}^{\text{ball},i} \gg 1 \,.
    \end{matrix}
    \right.
\end{align}
A simple choice satisfying all of these conditions is the Pad{\'e} approximant
\begin{align}\label{eq:interpolation}
    \boxed{\Delta S^{\text{int},i}_{\rm micro}(\tau_i) = \frac{\Delta S_{\rm micro}^{\text{NLTE},i} \Delta S_{\rm micro}^{\text{ball},i}}{\Delta S_{\rm micro}^{\text{NLTE},i}+\Delta S_{\rm micro}^{\text{ball},i}} }\,.
\end{align}
The total interpolated entropy production is then obtained by summing over species
\begin{align}\label{eq:summed:interpolation}
    \Delta S_{\rm micro}^{\rm int}(\tau) = \sum_i \Delta S_{\rm micro}^{\text{int},i}(\tau_i) \,.
\end{align}
Species whose mass does not change across the wall have $\Delta S_{\rm micro}^{\text{NLTE},i}=0$ and do not contribute to Eq.~(\ref{eq:summed:interpolation}). In practice the sum is dominated by the species with the largest change in mass (see Sec.~\ref{sec:results}). Eqs.~\eqref{eq:interpolation} and ~\eqref{eq:summed:interpolation} are our final expressions for the microscopic entropy production which will enter into our algorithm for determining the terminal wall velocity in Sec.~\ref{sec:vw:beyond:LTE}.

Before moving on, we comment that the interpolation in Eq.~(\ref{eq:interpolation}) is naturally suggested by the general solution of the linearized Boltzmann equation~\eqref{eq:BoltzmannEq}, which can formally be written as
\begin{align}\label{eq:formalSolution}
    \delta f = \mathcal{C}^{-1}(\mathcal{L}^{-1}+\mathcal{C}^{-1})^{-1}\mathcal{L}^{-1}\cdot \mathcal{S} \,,
\end{align}
with $\mathcal{S} = -\mathcal{L}[f_{\rm eq}]$ the source of the Boltzmann equation. Here operator products are written without brackets: this is simply $\delta f=(\mathcal{L}+\mathcal{C})^{-1}\mathcal{S}$, the solution of $\mathcal{L}[\delta f]+\mathcal{C}[\delta f]=\mathcal{S}$; Eq.~(\ref{eq:chapmanSolution}) is its limit when $\mathcal{L}[\delta f]$ is neglected. In this notation, the two limiting solutions are $\delta f_{\rm NLTE}=\mathcal{C}^{-1}\mathcal{S}$ and $\delta f_{\rm ball}=\mathcal{L}^{-1}\mathcal{S}$, and the corresponding entropy productions, being linear in $\delta f$ by Eq.~(\ref{eq:entropyProd}), scale as
\begin{subequations}\label{eq:limitingSolutions}
\begin{align}
    \Delta S_{\rm micro}^{\rm NLTE} & \sim \delta f_{\rm NLTE} \sim \mathcal{C}^{-1} \mathcal{S} \,,\\
    \Delta S_{\rm micro}^{\rm ball} & \sim \delta f_{\rm ball} \sim \mathcal{L}^{-1} \mathcal{S} \,.
\end{align}
\end{subequations}
The form of Eq.~(\ref{eq:interpolation}) can then be obtained from Eqs.~(\ref{eq:formalSolution}) and (\ref{eq:limitingSolutions}) by treating $\mathcal{L}^{-1}$ and $\mathcal{C}^{-1}$ as ordinary numbers, for which Eq.~(\ref{eq:formalSolution}) becomes $1/\delta f = 1/\delta f_{\rm NLTE} + 1/\delta f_{\rm ball}$, the same form as Eq.~(\ref{eq:interpolation}).

\subsection{Wall Velocity Algorithm Beyond LTE}\label{sec:vw:beyond:LTE}

Given the explicit expression for the microscopic entropy production $\Delta S_{\rm micro}^{\rm int}$ in Eq.~(\ref{eq:summed:interpolation}), with the near-LTE contribution $\Delta S_{\rm micro}^{\rm NLTE}$ in Eq.~(\ref{eq:DeltaSLTE}) and the ballistic contribution $\Delta S_{\rm micro}^{\rm ball}$ in Eq.~(\ref{eq:entropyBallistic}), we can now use this as an input in the algorithm for determining the terminal wall velocity. Compared with the LTE algorithm detailed in Sec.~\ref{sec:LTE:algorithm}, our out-of-equilibrium modification is structurally similar, though with the LTE entropy-conservation closure relation $\Delta S_{\rm hydro} = 0$ replaced with an entropy-production closure relation $\Delta S_{\rm hydro} = \Delta S_{\rm micro}$.

Let us be more concrete. Recall the definition of the hydrodynamic entropy flux discontinuity $\Delta S_{\rm hydro}$ in Eq.~(\ref{eq:DeltaS:hydro}) and the microscopic representation of this quantity $\Delta S_{\rm micro}$, originally defined in Eq.~(\ref{eq:DeltaS}). The equality of these two quantities is a consistency condition for the physical solution, and so will only hold for the true terminal velocity. For an arbitrary trial wall velocity, the hydrodynamic entropy-flux discontinuity and the microscopic entropy production need not agree. The entropy closure relation out of equilibrium thus becomes
\bea\label{eq:entropy:equality}
    \Delta S_{\rm hydro}(v_w^{\rm phys})
    = \Delta S_{\rm micro}(v_w^{\rm phys}) \,,
\eea
where $v_w^{\rm phys}$ is the true terminal velocity, the value corresponding to a physical configuration that satisfies the EoM. Note that the LTE limit corresponds to $\Delta S_{\rm micro} = 0$, for which the algorithm reduces to that in Sec.~\ref{sec:LTE:algorithm}. To construct a more general algorithm here, we define the dimensionless out-of-equilibrium residual
\bea\label{eq:Rout:def}
    R_{\rm out}(v_w) &\equiv \frac{1}{s_+ \gamma_+ v_+} \bigg( \Delta S_{\rm micro}(v_w) - \Delta S_{\rm hydro}(v_w) \bigg)\\
    & =\frac{1}{s_+\gamma_+ v_+}\int\! dz\,\frac{u^\mu\partial_\mu\phi}{T}\,\big[{\rm EoM}\big] \,,
\eea
where the second line comes from applying Eq.~(\ref{eq:intermediate:EM:cons}). The correct terminal wall velocity is then determined by the condition $R_{\rm out}(v_w^{\rm phys}) = 0$.

Because the behavior of $R_{\rm out}$ differs from its LTE limit $R_{\rm LTE}$, obtained for $\Delta S_{\rm micro}=0$ (compare the LTE curve with the others in Fig.~\ref{fig:residual-vw}), the role of the Jouguet velocity $v_J$ in the terminal-velocity-finding algorithm is modified. In particular, in LTE $R_{\rm LTE}$ is maximized at $v_J$, allowing the sign of $R_{\rm LTE}(v_J)$ to determine whether a deflagration or hybrid solution exists. Beyond LTE, $R_{\rm out}$ still has a local maximum at $v_J$, but this need not be the global maximum, since the out-of-equilibrium contribution makes the residual rise again along the detonation branch (see Sec.~\ref{sec:residual}). Thus, one must evaluate the residual across the full range of hydrodynamic solutions. If there exist multiple roots, we select the one with the smallest value of $v_w$, since this would be the first terminal solution encountered as the wall accelerates from rest.\footnote{Note that this first stationary solution may not necessarily be the root dynamically selected when one takes into account the real-time evolution of the bubble wall, as suggested by numerical simulations. See Refs.~\cite{Krajewski:2024zxg,Laurent:2026jvx} for recent work on this issue.}

The algorithm is therefore modified as follows:
\begin{enumerate}
    \item \textit{Determining $v_J$}: Exactly as before, follow the detonation branch until $v_- = c_s^-$. The corresponding $v_w$ is the Jouguet velocity $v_J$.
    \item \textit{Solving for the fluid state:} For each trial $v_w$, solve for the fluid state at the wall as in Sec.~\ref{sec:LTE:algorithm}, using detonation boundary conditions for $v_w > v_J$, hybrid for $c_s^- < v_w < v_J$, and deflagration for $v_w < c_s^-$. Unlike in LTE, the detonation branch must be included.
    \item \textit{Determining $v_w$}: Evaluate the residual $R_{\rm out}$ defined in Eq.~(\ref{eq:Rout:def}) along the full set of solutions, and identify all roots $R_{\rm out}(v_w^{\rm phys}) = 0$. The terminal velocity corresponds to the root with the smallest value of $v_w$. If no root is found, the wall does not reach a terminal velocity within our framework and is classified as ultra-relativistic.
\end{enumerate}

The code used to compute the entropy production, the relaxation time $\tau$, and the wall velocity shown in this paper is publicly available at
\href{https://github.com/quarkquartet/entropy-production}{\faGithub\  quarkquartet/entropy-production}.
For a fast computation of the wall velocity using the template model and entropy production, readers can directly use \href{https://github.com/benlaurent/HydrodynamicsFOPT}{\faGithub\  benlaurent/HydrodynamicsFOPT}.

\section{Numerical Implementation and Results}
\label{sec:results}

In this section, we demonstrate how the algorithm described above can be implemented to determine the wall velocity in a concrete particle physics model.
As in Sec.~\ref{sec:vwLTE}, all thermodynamic quantities are computed from the full effective potential, without resorting to the bag or template model, so that the comparison with \texttt{WallGo} is not affected by the choice of equation of state.
For illustration purposes, we consider as our benchmark model the traditional $\mathbb{Z}_2$-symmetric singlet scalar extension of the Standard Model~\cite{McDonald:1993ey,Choi:1993cv}. We scan the parameter space and compare the resulting predictions with those from the package {\tt WallGo}~\cite{Ekstedt:2024fyq,vandeVis:2025plm}, which computes $\mathcal{P}_{\rm out}$ by solving the full Boltzmann equation~(\ref{eq:BoltzmannEq}) using a pseudospectral expansion. This comparison provides a quantitative assessment of the accuracy of the method proposed here.

\subsection{Benchmark Model}\label{sec:benchmark}

The tree-level scalar potential of the $\mathbb{Z}_2$-symmetric singlet scalar extension reads
\bea
    V_{\rm tree} = \frac{1}{2} \mu_h^2 h^2 + \frac{1}{4} \lambda_h h^4 + \frac{1}{2}\mu_s^2 s^2 + \frac{1}{4} \lambda_s s^4 + \frac{1}{4} \lambda_{hs} s^2 h^2 \,,
\eea
where $s$ is the $\mathbb{Z}_2$-odd singlet scalar. We are interested in the region of parameter space in which $s$ has a vanishing VEV at $T=0$, but develops a nonzero VEV at high temperature. In particular, we consider a first-order phase transition from the singlet-broken phase to the electroweak-broken phase
\bea
    (\langle h \rangle, \langle s \rangle) = (0, \mathsf{w}(T)) \to (\mathsf{v}(T), 0) \,.
\eea
In the notation of Sec.~\ref{sec:vwLTE}, the singlet-broken phase is the phase in front of the wall ($+$) and the electroweak-broken phase the one behind it ($-$). At tree level, the conditions for the desired zero-temperature vacuum structure are
\bea
    \mu_s^2 < 0 \,, \quad m_s^2 \equiv \frac{1}{2} \lambda_{hs} \mathsf{v}^2 + \mu_s^2 > 0 \,, \quad \lambda_h \mathsf{v}^4 > \frac{\mu_s^4}{\lambda_s} \,,
\eea
where $m_s$ is the singlet mass in the electroweak vacuum. The first condition allows a singlet VEV when $\langle h\rangle=0$, the second ensures that the singlet has no VEV in the electroweak vacuum, where the portal coupling gives it a positive mass squared, and the third that the electroweak vacuum is the deeper of the two. Since the singlet VEV vanishes at $T=0$, the usual Standard Model tree-level relation for the Higgs potential parameters applies,
\bea
    \mu_h^2 = - \lambda_h \mathsf{v}^2 \,.
\eea

The finite-temperature effective potential $V_{\rm eff}(h,s,T)$ can be calculated according to the procedure described in Appendix~\ref{app:Veff}. To facilitate reproducibility, we summarize below the input parameters adopted in our numerical computations. We use the 2024 Particle Data Group (PDG) values for the electroweak parameters with 2025 update, renormalized at the $m_Z$ scale~\cite{ParticleDataGroup:2024cfk}:
\begin{align}
    G_F & = 1.1663788 \times 10^{-5}~\mathrm{GeV}^{-2}\,, \quad \mathsf{v} = (\sqrt{2}G_F)^{-1/2}\,, \nonumber \\
    m_h & = 125.20~\mathrm{GeV} \,, \quad m_W = 80.3692~\mathrm{GeV}\,, \quad m_Z = 91.1880~\mathrm{GeV}\,, \quad m_t = 172.56~\mathrm{GeV}\,,\nonumber \\
    g_1 &= \frac{2\sqrt{m_Z^2 - m_W^2}}{\mathsf{v}}\,, \quad g_2 = \frac{2m_W}{\mathsf{v}}\,, \quad y_t = \frac{\sqrt{2}m_t}{\mathsf{v}}\,.
\end{align}

Finally, in all numerical computations we follow the framework outlined in Sec.~\ref{sec:entropyProd} to compute $\Delta S_{\rm micro}$, and include the contributions from the top quark ($t_L$ and $t_R$), $W$ boson, and $Z$ boson, which provide the dominant contributions to the friction. The scalar degrees of freedom, whose masses also change across the wall, are not included, as is the case in \texttt{WallGo}. We adopt the relaxation times $\tau_i$ summarized in Table~\ref{tab:relaxationTime} (QCD+Weak row). This approximation is expected to be reliable since the dominant interactions governing relaxation are the Standard Model gauge interactions, which remain unaffected by the addition of the gauge-singlet scalar to leading order.

\subsection{Benchmark Results}\label{sec:residual}

\begin{table}[t]
    \centering
    \resizebox{\textwidth}{!}{%
    \begin{tabular}{| l | c c c c c c c c | c c c c|}
        \hline
        & $\lambda_{hs}$ & $\langle h \rangle_c~[\mathrm{GeV}]$ & $T_c~[\mathrm{GeV}]$ & $\langle h \rangle_n~[\mathrm{GeV}]$ & $T_n~[\mathrm{GeV}]$ & $\alpha_n$ & $v_J$ & $L~\rm [GeV^{-1}]$ & $v_w^{\rm LTE}$ & $v_w^{\mathrm{int}}$ & $v_w^{\rm ball}$  &$v_w^{\rm WallGo}$ \\
        \hline
        BP1 & $0.80$ & $161.71$ & $127.05$ & $175.26$ & $121.73$ & $0.0046$ & $0.624$ & $0.044$ & $0.591$   & $0.415$ & $0.286$ & $0.421$\\
        BP2 & $0.90$ & $192.97$ & $112.22$ & $213.17$ & $98.40$  & $0.0130$ & $0.656$ & $0.032$ & runaway  & $0.543$ &$0.491$ &$0.544$ \\
        \hline
    \end{tabular}}
    \caption{Benchmark points for the $\mathbb{Z}_2$ singlet model. We fix $m_s=100~\mathrm{GeV}$, $\lambda_s=1.0$ and set other parameters as indicated. Here, $\langle h\rangle_{c(n)} = \mathsf{v}(T_{c(n)})$ is the broken-phase Higgs VEV evaluated at the critical (nucleation) temperature $T_c$ ($T_n$), $\alpha_n \equiv \alpha_{\bar{\theta}}(T_n)$ is the phase transition strength parameter~\eqref{eq:strength:param:def} evaluated at the nucleation temperature, $v_J$ is the Jouguet velocity, and $L$ is the wall width (see Appendix~\ref{app:wallWidth} for computational details). The last four columns give the terminal wall velocity obtained in the LTE approximation ($v_w^{\rm LTE}$), with the algorithm of Sec.~\ref{sec:vw:beyond:LTE} using as entropy production either the interpolated expression of Eq.~\eqref{eq:summed:interpolation} ($v_w^{\rm int}$) or the ballistic one of Eq.~\eqref{eq:entropyBallistic} alone ($v_w^{\rm ball}$), and with the \texttt{WallGo} package ($v_w^{\rm WallGo}$). ``Runaway'' means that no solution exists, so that in the LTE approximation the wall keeps accelerating (see Sec.~\ref{sec:LTE:algorithm}).}
    \label{tab:benchmarks}
\end{table}

\begin{figure}[t]
    \centering
    \includegraphics[width=\linewidth]{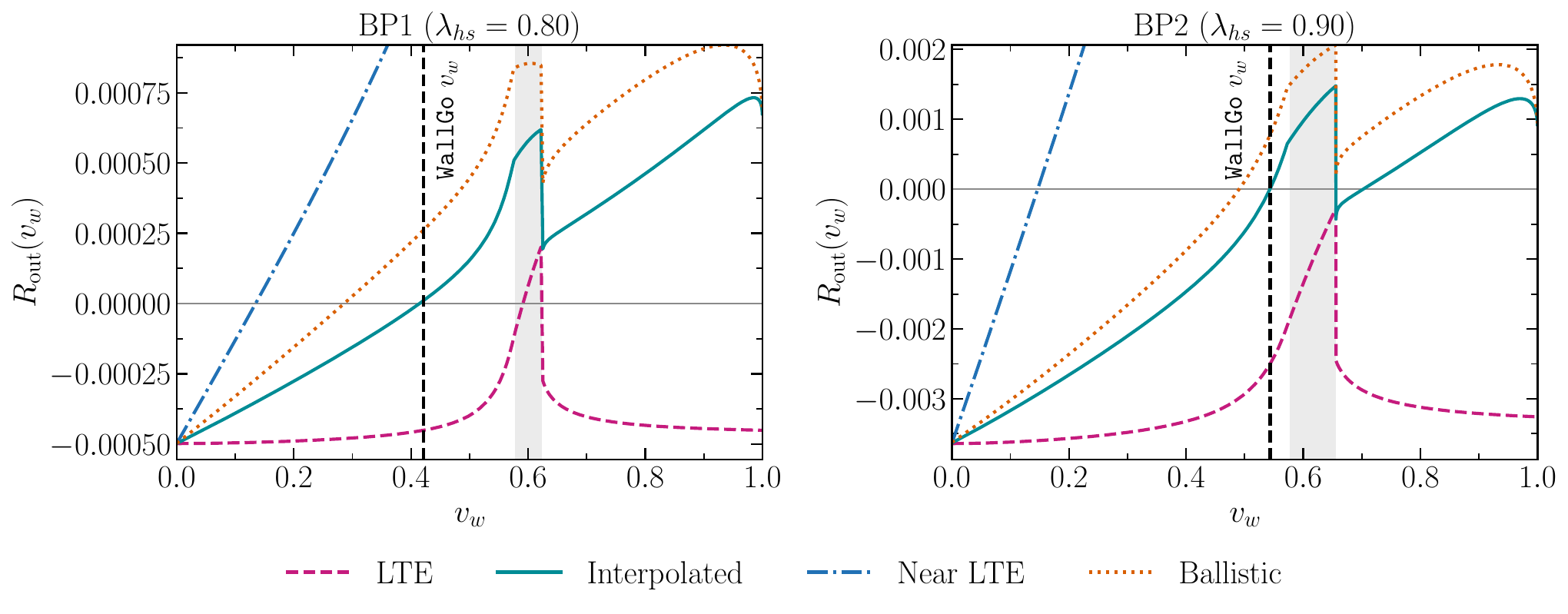}
    \caption{Residual $R_{\rm out}$ of Eq.~\eqref{eq:Rout:def} as a function of $v_w$ for the benchmarks given in Table~\ref{tab:benchmarks}. We compute $R_{\rm out}$ using $\Delta S_{\rm micro}$ computed in the LTE approximation (magenta dashed), the near-LTE limit (blue dot-dashed), the ballistic limit (orange dotted), and using the fully interpolated expression~\eqref{eq:interpolation} (teal solid), which is our main result. The physical value for the terminal wall velocity is identified as the smallest root of $R_{\rm out}$. For comparison, we also show the value obtained using the package \texttt{WallGo} (black dashed vertical). For both benchmarks, this shows excellent agreement with our interpolated value (see Table~\ref{tab:benchmarks} for precise values). The gray shaded region indicates hybrid profiles; the regions to the left and right of this band correspond to deflagrations and detonations, respectively.}
    \label{fig:residual-vw}
\end{figure}

In Fig.~\ref{fig:residual-vw} we plot the out-of-equilibrium residual $R_{\rm out}(v_w)$ of Eq.~(\ref{eq:Rout:def}) as a function of the trial wall velocity $v_w$ for the two benchmark points (BP1, BP2) given in Table~\ref{tab:benchmarks}. We first describe the curve obtained with the interpolated entropy production (teal solid), which is our main result. At small $v_w$, the residual is negative, indicating that the driving pressure exceeds the total pressure and the wall accelerates. As $v_w$ increases, the residual grows, eventually reaching a local maximum at the Jouguet velocity $v_J$. It then drops sharply upon entering the detonation branch, before increasing again as $v_w$ continues to increase. This increase in the residual along the detonation branch is not seen in the LTE approximation, as it comes solely from the out-of-equilibrium contributions~\cite{Laurent:2022jrs}. Finally, in the limit $v_w \rightarrow 1$ we see that the residual starts to decrease slightly. This same behavior is observed in the ballistic pressure~\eqref{eq:ballisticPressure} and reflects the fact that the contributions to this quantity coming from reflected $\mathcal{P}_r$ and transmitted-from-behind $\mathcal{P}_{t-}$ trajectories become suppressed in the ultra-relativistic limit~\cite{Ai:2024btx}. Note, however, that our method does not include the friction from the emission of soft gauge bosons by particles crossing the wall, first studied in Ref.~\cite{Bodeker:2017cim}. This contribution grows with the Lorentz factor of the wall and eventually dominates the pressure, so our results should not be trusted for strongly ultra-relativistic walls.

Following the prescription described in Sec.~\ref{sec:vw:beyond:LTE}, we identify the physical terminal wall velocity with the smallest root of $R_{\rm out}$, since this is the first stationary solution encountered as the wall accelerates from rest.\footnote{Again, there may exist scenarios in which the first stationary solution may not actually be the dynamically selected solution. Clarifying the real-time dynamics of the bubble wall requires dedicated numerical simulations~\cite{Krajewski:2024zxg,Laurent:2026jvx}, which are beyond the scope of this work. In Appendix~\ref{app:det:branch}, we show scan results under the assumption that a root on the detonation branch is selected instead.} For both benchmark points, the resulting wall velocities show excellent agreement with those obtained using \texttt{WallGo} (see the last three columns of Table~\ref{tab:benchmarks}).
For BP1, we find $v_w^{\rm int} = 0.415$ compared with $v_w^{\rm WallGo} = 0.421$, while for BP2 we find $v_w^{\rm int} = 0.543$ compared with $v_w^{\rm WallGo} = 0.544$. We comment that both benchmarks are deflagrations.

In addition to the residual obtained using the full interpolated $\Delta S_{\rm micro}^{\rm int}$ of Eq.~(\ref{eq:interpolation}), Fig.~\ref{fig:residual-vw} also shows the residuals obtained using $\Delta S_{\rm micro}$ in the LTE ($\Delta S_{\rm micro}^{\rm LTE}=0$), near-LTE~\eqref{eq:DeltaSLTE}, and ballistic~\eqref{eq:entropyBallistic} limits. The wall velocity determined in the LTE approximation can differ substantially from the full result; for example, it would have misclassified BP2 as a runaway. Further, neither the near-LTE nor the ballistic approximation is accurate over the entire range of trial wall velocities. The near-LTE curve behaves differently from the others: it rises much more steeply and leaves the range of the plot at small $v_w$. This is because the relaxation lengths $\tau_i/T_n$ of Table~\ref{tab:relaxationTime} exceed the wall width ($L\,T_n\simeq 5.4$ and $3.1$ for BP1 and BP2), so that the plasma is closer to the ballistic regime than to LTE: the near-LTE expression, used outside its range of validity, greatly overestimates the entropy production, and the interpolated curve stays closer to the ballistic one. Nevertheless, interpolation between these two limits gives a residual curve that correctly identifies the terminal wall velocity. Note that the interpolated residual lies below both of the limiting (near-LTE and ballistic) residuals; this is a direct consequence of the Pad{\'e} approximant interpolation prescription~\eqref{eq:interpolation}. Since both limiting entropy productions are positive, this choice implies $0 < \Delta S_{\rm micro}^{\rm int} < \text{min}(\Delta S_{\rm micro}^{\rm NLTE}, \Delta S_{\rm micro}^{\rm ball})$ and by extension $R_{\rm out}^{\rm int} <\text{min}(R_{\rm out}^{\rm NLTE}, R_{\rm out}^{\rm ball})$.

\subsection{Parameter Scan \& Comparison with \texttt{WallGo}}\label{sec:parameter:scan}

\begin{figure}[t]
    \centering
    \includegraphics[width=0.78\linewidth]{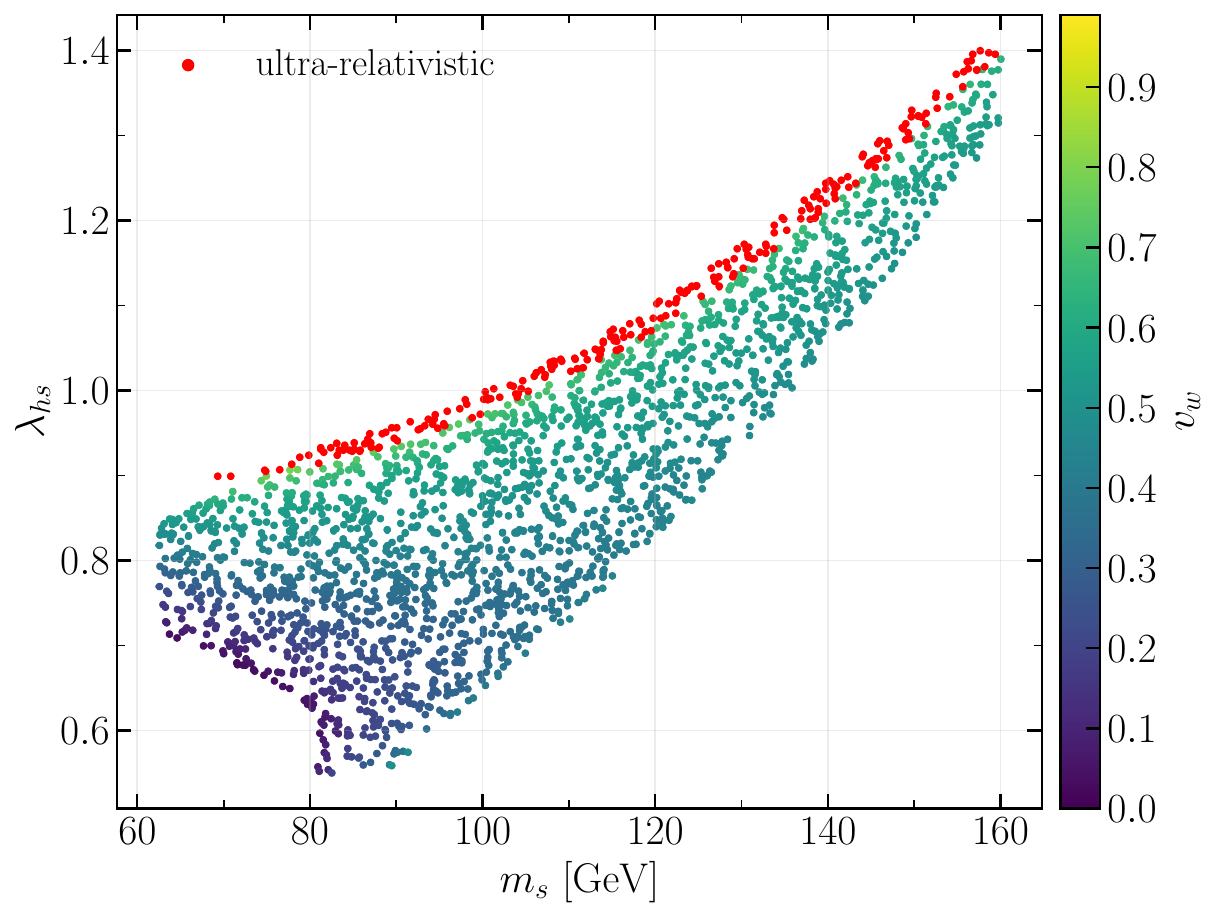}
    \caption{Parameter scan of the terminal wall velocity in the $(m_s,\lambda_{hs})$ plane, obtained using our interpolated entropy production method. We fix $\lambda_s = 1.0$ and restrict to parameter points admitting a two-step phase transition $(\langle h \rangle,\langle s \rangle) = (0,\mathsf{w}) \rightarrow (\mathsf{v},0)$. Points are colored according to the terminal wall velocity. Red points indicate that no terminal wall velocity was found, and reflect an ultra-relativistic bubble wall. Recall that our algorithm selects the first root $R_{\rm out} = 0$; additional roots on the detonation branch are discussed in Appendix~\ref{app:det:branch}.}
    \label{fig:scan-light}
\end{figure}

\begin{figure}[t]
    \centering
    \includegraphics[width=0.47\linewidth]{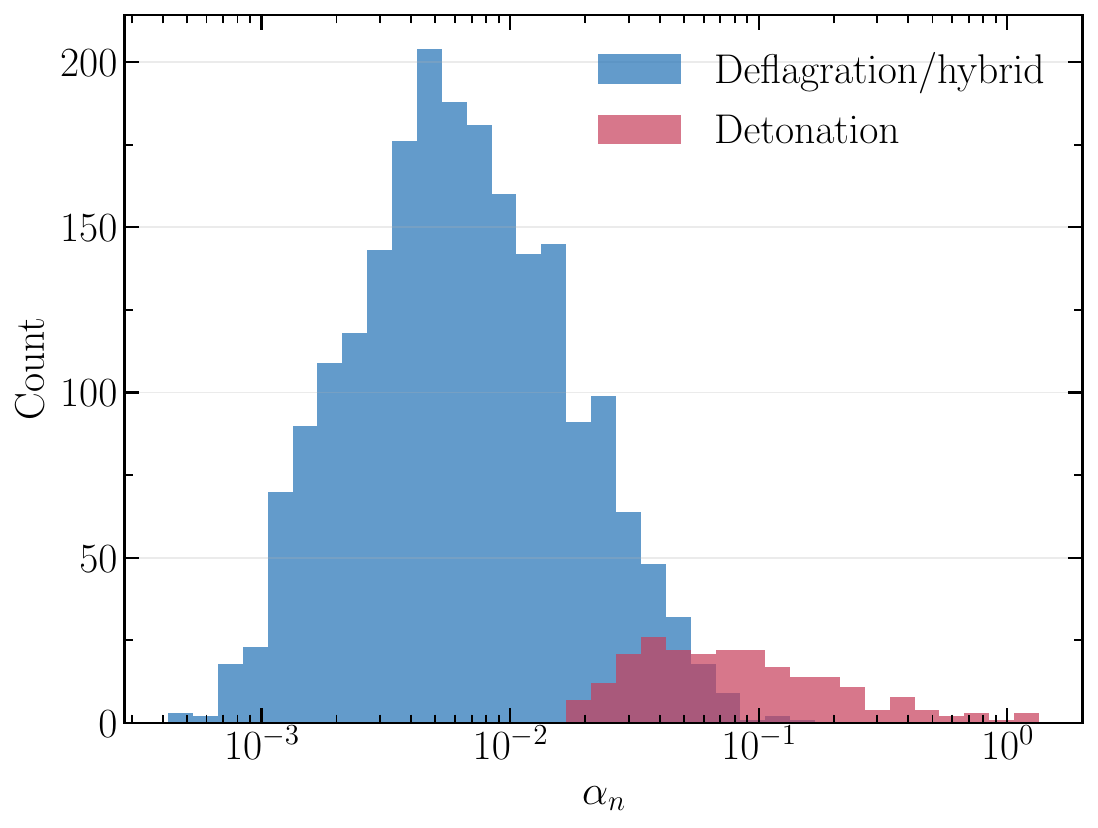}
    \includegraphics[width=0.47\linewidth]{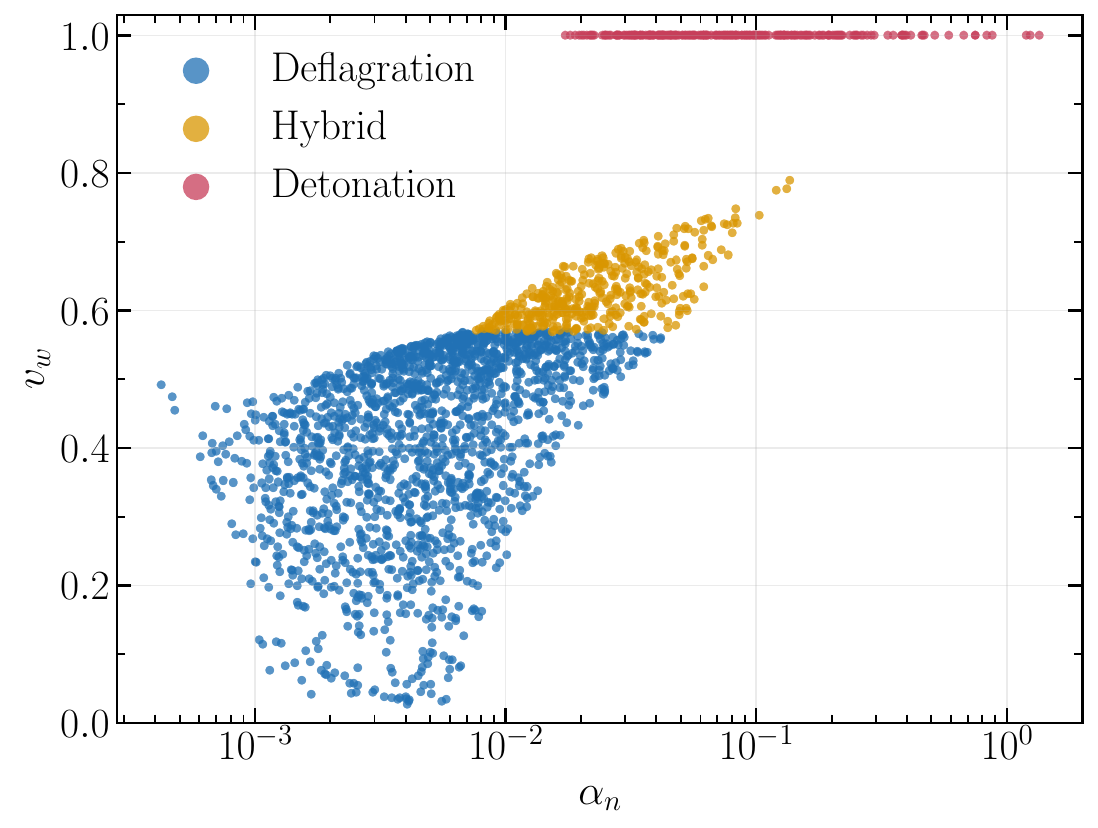}
    \includegraphics[width=0.47\linewidth]{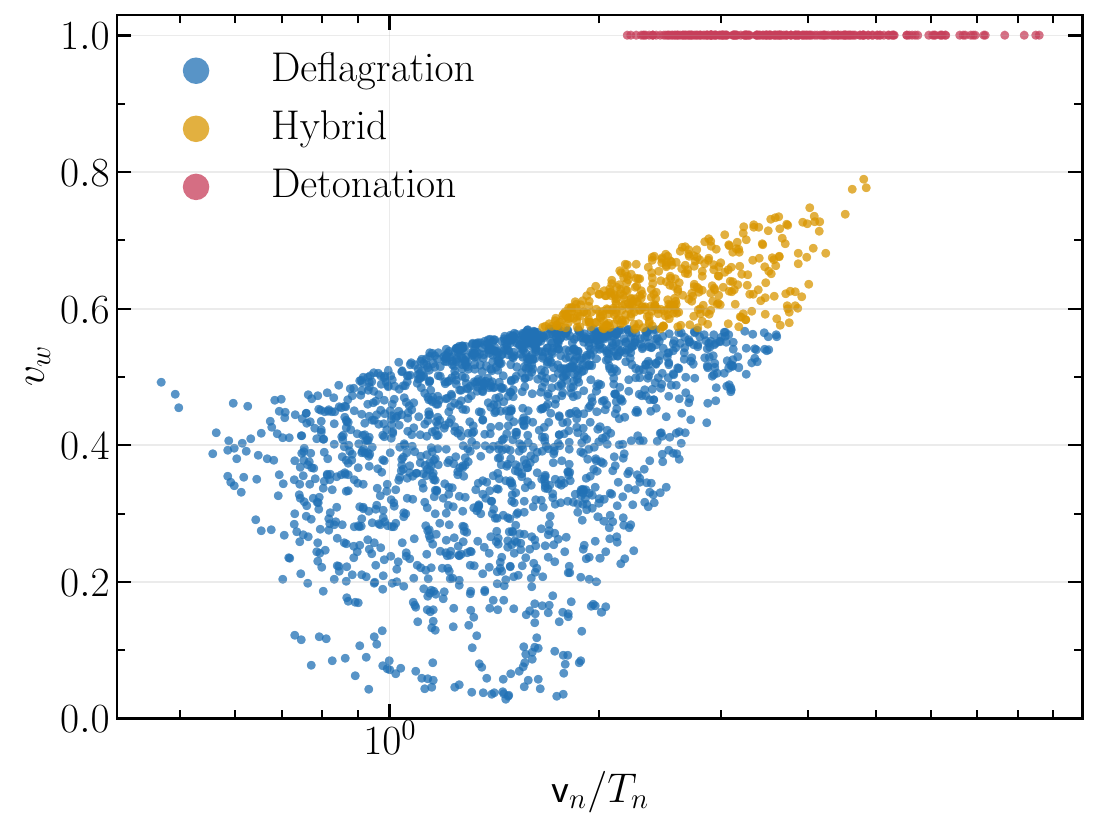}
    \includegraphics[width=0.47\linewidth]{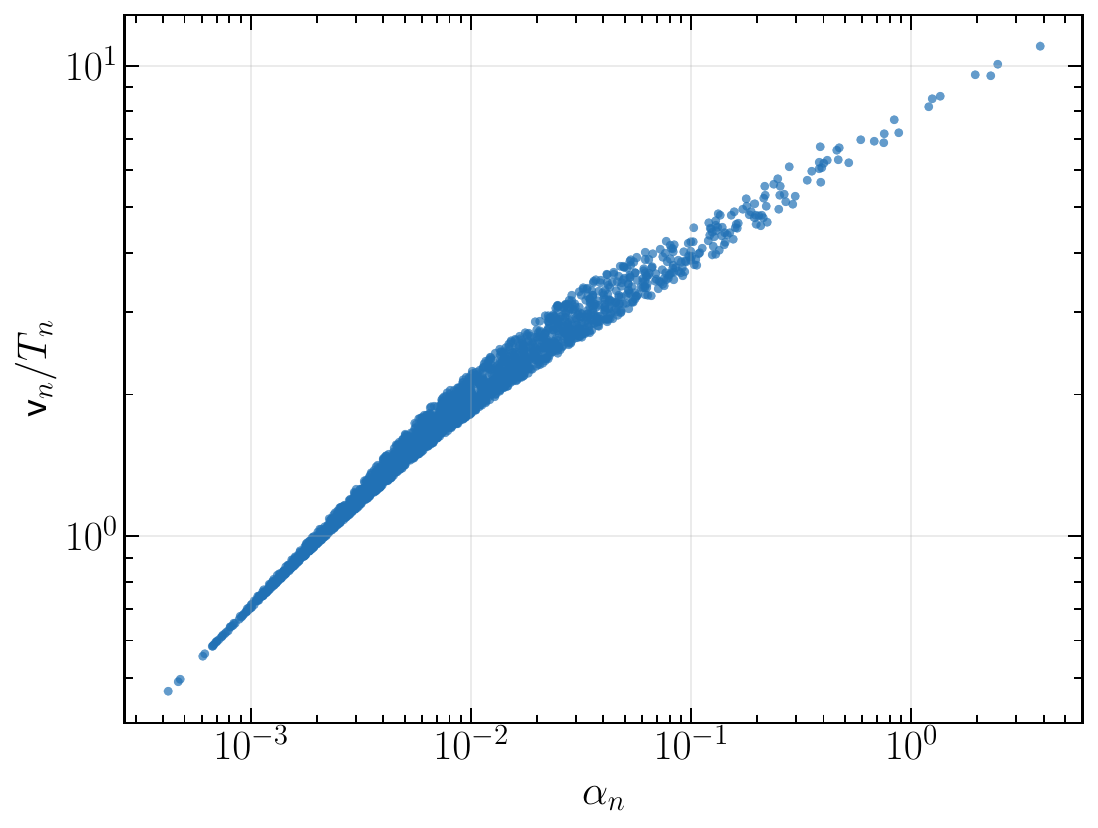}
    \caption{Correlations between the terminal wall velocity $v_w$, the phase transition strength at the nucleation temperature $\alpha_n$, and the alternative measure of the phase transition strength $\mathsf{v}_n/T_n$ for the scan of Fig.~\ref{fig:scan-light}.}
    \label{fig:scan analysis}
\end{figure}

Fig.~\ref{fig:scan-light} shows a parameter scan of terminal wall velocity values obtained using the interpolated entropy production method developed in this work. We fix $\lambda_s = 1.0$ and sample points uniformly in the range $m_s \in [62.5, 160]~\rm GeV$ and $\lambda_{hs} \in [0.55, 1.4]$, restricting to parameter points where a two-step transition $(0,\mathsf{w}) \to (\mathsf{v},0)$ occurs. Of the 2371 points with an interpolated result, 2137 have deflagration/hybrid solutions and 234 are classified as ultra-relativistic, with $v_w^{\rm phys} \rightarrow 1$. For these points $R_{\rm out}$ has no root: the wall keeps accelerating to $\gamma_w\gg 1$, beyond the range in which our method can be trusted (see Sec.~\ref{sec:residual}), and we make no statement on whether it eventually reaches a terminal velocity. Those points with finite terminal velocities are indicated by the color scale, while the ultra-relativistic points are shown in red.

Fig.~\ref{fig:scan analysis} further examines the results of this scan. The upper-left panel shows the distribution of deflagration/hybrid and detonation solutions as a function of the phase transition strength at the nucleation temperature $\alpha_n \equiv \alpha_{\bar{\theta}}(T_n)$. We find that detonation solutions become increasingly prevalent for stronger transitions, with $\alpha_n \simeq 0.05$ marking the approximate point at which these solutions start to dominate. The smallest value in the detonation category is $\alpha_n \simeq 0.0173$. A ballistic result is available for 216 of the 234 points classified as ultra-relativistic. For 156 of these points, the ballistic entropy production alone already gives no root. Since $\Delta S_{\rm micro}^{\rm int}<\Delta S_{\rm micro}^{\rm ball}$ (see Sec.~\ref{sec:residual}), the classification of these 156 points does not rely on the weak-transition assumption of Eq.~\eqref{eq:DeltaSLTE}. The upper-right panel shows the correlation between $v_w$ and $\alpha_n$, while the lower-left panel shows the corresponding correlation with the alternative measure of phase transition strength $\mathsf{v}_n/T_n$, where $\mathsf{v}_n\equiv\langle h\rangle_n$ is the Higgs VEV at the nucleation temperature. This ratio controls how strongly electroweak sphaleron transitions are suppressed in the broken phase, and is therefore the measure of strength relevant for electroweak baryogenesis~\cite{Carena:2025flp}. Both exhibit a positive correlation with $v_w$, though there is also a substantial spread in possible wall velocities at fixed transition strength. Thus, neither  $\alpha_n$ nor $\mathsf{v}_n/T_n$ alone provides a reliable predictor of the terminal wall velocity. By contrast, the lower-right panel shows a much tighter correlation between $\alpha_n$ and $\mathsf{v}_n/T_n$. Figs.~\ref{fig:scan-light} and~\ref{fig:scan analysis} can also be compared with Fig.~3 of Ref.~\cite{Carena:2025flp}, which shows the same benchmark in the LTE approximation. We see that accounting for entropy production and out-of-equilibrium effects can significantly enlarge the parameter space for which a deflagration/hybrid solution appears.
At the same time, the results of our interpolated entropy production method are in very good agreement with those of \texttt{WallGo} across the scanned parameter space.\footnote{Both are also consistent with the results shown in the left panel of Fig.~7 in Ref.~\cite{Ekstedt:2024fyq}. Both differ from those shown in Fig.~3 of Ref.~\cite{Laurent:2022jrs} because the latter only included the contribution from the top quark, neglecting that of the $W$ and $Z$ bosons.}

\begin{figure}[t]
    \centering
    \includegraphics[width=1.0\linewidth]{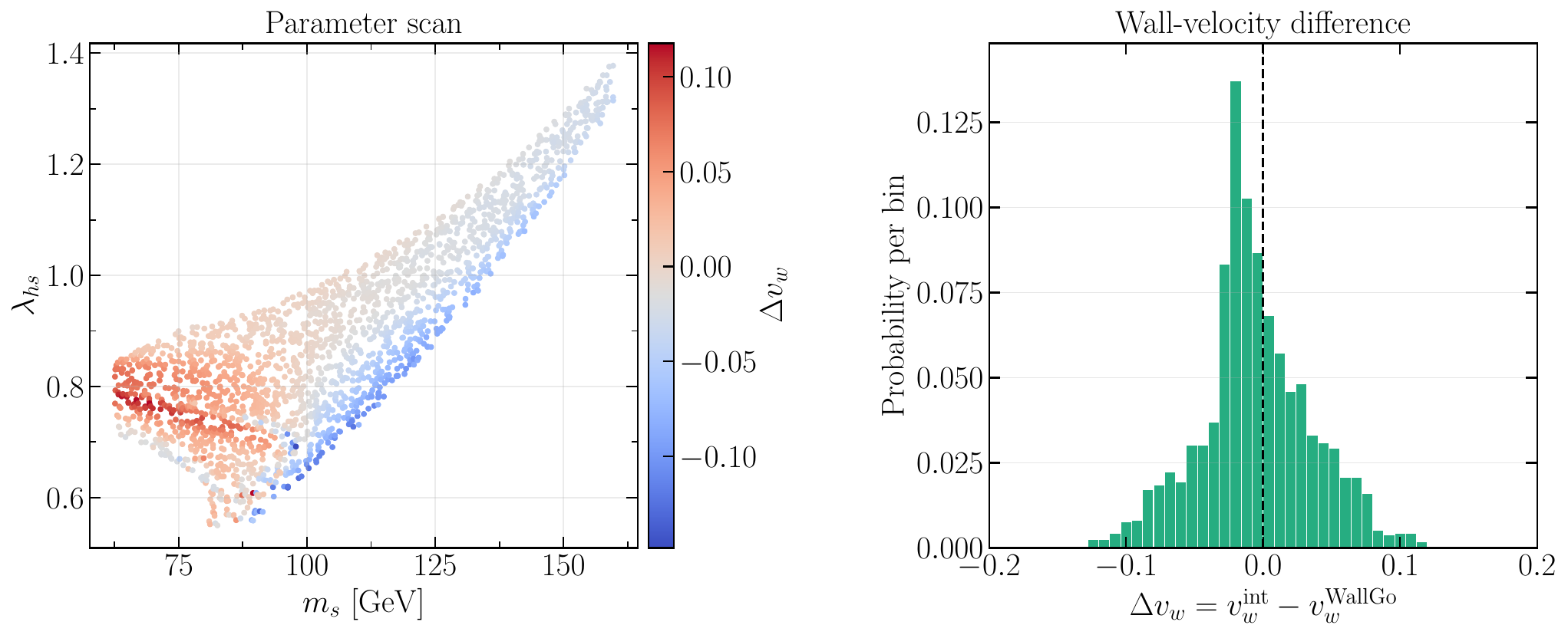}
    \caption{Difference between the terminal wall velocities obtained using our interpolated entropy production method and \texttt{WallGo}, $\Delta v_w\equiv v_w^{\rm int}-v_w^{\rm WallGo}$, over the parameter scan in Fig.~\ref{fig:scan-light}. Left: $\Delta v_w$ across the $(m_s,\lambda_{hs})$ plane. Right: histogram of its distribution. Both panels include the 2113 points for which both methods find a finite deflagration/hybrid solution.}
    \label{fig:vw-difference}
\end{figure}

Fig.~\ref{fig:vw-difference} quantifies the difference $\Delta v_w \equiv v_w^{\rm int} - v_w^{\rm WallGo}$ for points where both methods find a deflagration/hybrid solution.
The distribution is concentrated around zero, though with a slight preference for negative values, indicating that our method tends to predict somewhat lower wall velocities than \texttt{WallGo}. Overall differences are small, however, with the bulk of the distribution satisfying $|v_w^{\rm int} - v_w^{\rm WallGo}| \lesssim 0.1$.\footnote{Although we use \texttt{WallGo} as a reference throughout this section, a discrepancy between the two methods does not necessarily signal an error in our approach. Both rely on approximations that become questionable in the ballistic limit: our treatment neglects the perturbation of the incoming flux by reflected particles (see Sec.~\ref{sec:ballistic}), while \texttt{WallGo} also has known limitations in this regime~\cite{vandeVis:2025plm}. Since it is not clear which method is more accurate there, we remain agnostic about the ballistic regime. For the physical couplings and relaxation times considered here, however, the two methods agree well.} Table~\ref{tab:statisticScan} summarizes the comparison. The two methods agree on the existence of a deflagration/hybrid solution for $99.0\%$ of the 2350 comparison points, and for the 2113 points where both find such a solution the median $|\Delta v_w|$ is $0.024$. The corresponding numbers are $62.7\%$ and $0.21$ for the LTE approximation, and $96.7\%$ and $0.074$ for the ballistic limit.

\begin{table}[t]
    \centering
    \begin{tabular}{|c||c|c|c|}
    \hline
        Method & \multicolumn{1}{c|}{%
  \begin{tabular}{c}
    Median\\
    $|v_w - v_w^{\rm WallGo}|$
  \end{tabular}
} & \multicolumn{1}{c|}{%
  \begin{tabular}{c}
    84th percentile\\
    $|v_w - v_w^{\rm WallGo}|$
  \end{tabular}
} & \multicolumn{1}{c|}{%
  \begin{tabular}{c}
    Classification agreement
  \end{tabular}
}  \\
         \hline\hline
        LTE & 0.21 & 0.37 & 62.7\% \\
        \hline
        Ballistic & 0.074 & 0.18 & 96.7\% \\
        \hline
        Interpolated & 0.024 & 0.059 & 99.0\% \\
        \hline
    \end{tabular}
    \caption{Statistics of the scan. The first two columns show the median and the 84th percentile of the discrepancy between the deflagration/hybrid solutions found by the method considered and {\tt WallGo} (including only the points where both methods were able to find a deflagration/hybrid solution).
    The third column gives the fraction of the 2350 comparison points for which \texttt{WallGo} and the method considered agree on the existence of a deflagration/hybrid solution. Points with unavailable classifications remain in the denominator.
    }
    \label{tab:statisticScan}
\end{table}

\section{Conclusions}
\label{sec:Conc}

The terminal wall velocity $v_w$ is a key input for predicting the cosmological signals of FOPTs. The standard approach determines it by requiring the net pressure on the wall to vanish, which entails solving the scalar-field EoM coupled to the Boltzmann equations for the plasma. This task is technically demanding and computationally expensive. Simplified treatments, such as LTE or effective friction terms, avoid this cost but rely on the assumption that departures from equilibrium are mild, and their range of validity is not established.

In this work, we have proposed a method that generalizes the LTE approach to allow for departures from equilibrium. Instead of entropy conservation, we close the hydrodynamic system by requiring the microscopic entropy production $\Delta S_{\rm micro}$ to match the entropy-flux discontinuity across the wall $\Delta S_{\rm hydro}$, a condition that holds whenever the scalar-field EoM is satisfied. We have derived $\Delta S_{\rm micro}$ in terms of the deviation of the plasma from equilibrium $\delta f$, and shown that for weak phase transitions it is approximately equal to $\gamma v\mathcal{P}_{\rm out}/T$, where $\mathcal{P}_{\rm out}$ is the pressure exerted on the wall by $\delta f$. Since the second law of thermodynamics guarantees $\Delta S_{\rm micro} \geq 0$, the out-of-equilibrium pressure $\mathcal{P}_{\rm out}$ cannot be negative in this limit and departures from equilibrium can only slow the wall down, in agreement with the general result of Ref.~\cite{Ai:2024btx}.

Working with the entropy production rather than the pressure has the advantage of isolating the out-of-equilibrium effects. In addition to $\mathcal{P}_{\rm out}$, the pressure on the wall contains an equilibrium contribution $\mathcal{P}_{\rm eq}$ that does not vanish in the LTE limit, whereas $\Delta S_{\rm micro}$ vanishes identically there and thus reaches its lower bound. An upper bound is expected from the ballistic limit, where $\Delta S_{\rm micro}$ can be computed from the ballistic pressure using the method of Ref.~\cite{Ai:2024btx}. These bounds on the entropy production translate into upper and lower bounds on $v_w$, respectively. To describe the intermediate regime, we have solved the Boltzmann equation in the near-LTE limit using a Chapman-Enskog expansion. Combining the near-LTE and ballistic results, we have constructed a Padé approximant that interpolates between the two limits. By construction, this interpolating function lies between zero and its ballistic value, increases monotonically with the relaxation time, and reproduces the near-LTE and ballistic results in their respective regimes.

We have tested this method on the $\mathbb{Z}_2$-symmetric singlet scalar extension of the SM, including the contributions of the top quark and of the $W$ and $Z$ bosons to the entropy production, and compared our results with those of \texttt{WallGo}. For the two benchmark points studied in detail, the wall velocities obtained with the interpolated entropy production agree with those of \texttt{WallGo} to within $1\%$, whereas the near-LTE and ballistic limits alone are each inaccurate over a large part of the range of trial wall velocities. Across the comparison sample, our interpolated method achieves $99.0\%$ classification agreement with \texttt{WallGo}, with a median difference in the wall velocity of $2.4\%$ and an 84th percentile of $5.9\%$. In contrast, the LTE and ballistic approximations achieve $62.7\%$ and $96.7\%$ classification agreement, with median differences of $21\%$ and $7.4\%$, respectively (see Table~\ref{tab:statisticScan}). Accounting for entropy production therefore substantially enlarges the region of parameter space in which the wall reaches a terminal velocity as a deflagration or hybrid, compared with the simpler LTE treatment. Solutions on the detonation branch, which may be selected if the steady state is not reached in the deflagration regime, are discussed in Appendix~\ref{app:det:branch}.

Overall, the method proposed here is considerably simpler than approaches based on solving the full Boltzmann equation, such as the one implemented in the package {\tt WallGo}. This simplification comes from encoding the complicated dynamics that thermalize the plasma in a single number per species, the relaxation time $\tau$, which needs to be computed only once for a given model. This relaxation time then controls the interpolation between the LTE and ballistic limits. The resulting method reproduces the results of {\tt WallGo} to good accuracy, while retaining the simplicity of the LTE and ballistic approaches without assuming that departures from equilibrium are small.

Finally, we have relied on several approximations to derive the entropy production. Notably, in the near-LTE limit we assumed that the background quantities $v$ and $T$ vary only weakly across the wall and truncated the Chapman-Enskog expansion at first order, while in the ballistic limit we neglected the perturbation of the incoming flux by scattering with reflected particles and the friction from the emission of soft gauge bosons \cite{Bodeker:2017cim}, which becomes important for strongly ultra-relativistic walls. None of these approximations constitutes a fundamental limitation of the method, and each can in principle be systematically improved or removed. We leave these improvements to future work.

The code used for this paper is available at
\href{https://github.com/quarkquartet/entropy-production}{\faGithub\  quarkquartet/entropy-production}.
A fast runnable package using the template EOS can be found in
\href{https://github.com/benlaurent/HydrodynamicsFOPT}{\faGithub\  benlaurent/HydrodynamicsFOPT}.

\section*{Acknowledgments}
\begingroup
\emergencystretch=2em
We thank Guy Moore for pointing out the limitations of the ballistic limit discussed in Sec.~\ref{sec:ballistic}.
ANI is supported by NSF Grant PHY-2310429, Simons Investigator Award No.~824870, DOE HEP QuantISED award \#100495, the Gordon and Betty Moore Foundation Grant GBMF7946, and the U.S.~Department of Energy (DOE), Office of Science, National Quantum Information Science Research Centers, Superconducting Quantum Materials and Systems Center (SQMS) under contract No.~DEAC02-07CH11359.
I.R.W.\, is supported by Fermi Forward Discovery Group, LLC under Contract No. 89243024CSC000002 with the U.S. Department of Energy, Office of Science, Office of High Energy Physics.
I.R.W.\, and T.O.\, are supported by the DOE distinguished scientist fellowship grant FNAL 22-33. This research was supported in part by Perimeter Institute for Theoretical Physics. Research at Perimeter Institute is supported by the Government of Canada through the Department of Innovation, Science and Economic Development and by the Province of Ontario through the Ministry of Research, Innovation and Science.\par
\endgroup

\begin{appendix}
\renewcommand{\theequation}{\Alph{section}\arabic{equation}}

\section{Details of Finite-Temperature Effective Potential}
\label{app:Veff}
\setcounter{equation}{0}

In this appendix, we describe how to compute the finite-temperature effective potential. We follow Ref.~\cite{Friedlander:2020tnq} to compute $V_{\rm eff}$ in Landau gauge and check that our implementation reproduces the quantities in Table 1 of Ref.~\cite{Friedlander:2020tnq}.

The total effective potential receives contributions from quantum corrections at zero temperature, known as the Coleman-Weinberg (CW) potential, as well as finite-temperature corrections, written as
\begin{align}
    V_{\rm eff}(h,s,T) = V_{\rm tree}(h,s) + V_{\rm CW}(h,s) + V_{\rm CT}(h,s) + V_{T}(h,s,T)\,,
\end{align}
where $V_{\rm CW}$ is the Coleman-Weinberg potential, $V_{\rm CT}$ is the counter-term potential, and $V_{T}$ is the finite-temperature potential. Furthermore, we take the Parwani resummation, which replaces the masses of bosonic degrees of freedom to be their thermal masses, i.e. $m_i(h,s)^2 \to m_i(h,s)^2 + \Pi_i T^2$~\cite{Parwani:1991gq}.

The CW potential under the $\overline{\rm MS}$ renormalization scheme can be written as
\begin{align}
\label{eq:VCW}
     V_{\mathrm{CW}} = \frac{1}{64 \pi^2} \sum_i n_i \hat{m}_i^4 \left[ \ln \left( \frac{\hat{m}_i^2}{\mu_R^2} \right) - c_i \right] \,,
\end{align}
where the index $i$ runs over all the relevant species, including the Higgs $h$, the Goldstones $\chi_{1,2,3}$, the singlet scalar $s$, the top quark, and electroweak gauge bosons.
The constant $c_i = 3/2$ for scalars, longitudinal gauge bosons, and fermions, while $c_i = 1/2$ for transverse gauge bosons.
The degrees of freedom $n_i$ in this model are
\begin{align}
    n_s &= 1 \,,  \,\,\, n_h = 1 \,, \,\,\, n_{\chi_{1,2,3}} = 1\,, \nonumber \\
    n_t &= -12 \,, \,\,\, n_W = 6 \,, \,\,\, n_Z = 3 \,.
\end{align}
The choice of the renormalization scale $\mu_R$ is arbitrary in principle.
Since we use the PDG value of input parameters that are renormalized at $m_Z$, we choose $\mu_R = m_Z$.
The field-dependent mass spectrum in the $\mathbb{Z}_2$-symmetric singlet scalar model is
\begin{align}
    \hat{m}_{sh}^2 &= \begin{pmatrix}
        \mu_s^2 + 3 \lambda_s s^2 + \frac{\lambda_{hs}}{2} h^2 & \lambda_{hs} h s \\
        \lambda_{hs} h s & \mu_h^2 + 3 \lambda_h h^2 + \frac{\lambda_{hs}}{2} s^2
    \end{pmatrix}\,, \nonumber \\
    & \hat{m}_{\chi_{1,2,3}}^2 = \mu_h^2 + \lambda_h h^2 + \frac{\lambda_{hs}}{2} s^2 \,, \nonumber \\
    & \hat{m}_t^2 = \frac{y_t^2}{2} h^2 \,, \,\,\, \hat{m}_W^2 = \frac{g_2^2}{4} h^2 \,, \,\,\, \hat{m}_Z^2 = \frac{g_1^{2} + g_2^2}{4} h^2 \,.
\end{align}
Note that $h$ and $s$ mix with each other for a general field value, and one must diagonalize the mass matrix $\hat{m}_{sh}^2$ to find the eigenvalues that enter the calculation of $V_{\rm eff}$. The mass matrix in the above equation is in the $(s,h)$ basis.

Eq.~\eqref{eq:VCW} in general shifts the location of the VEVs and the masses.
To match the observables, one needs to add counterterms to address this.
We define the following counterterm potential
\begin{align}
    V_{\rm CT} = \frac{1}{2} \delta\mu_h^2 h^2 + \frac{1}{4} \delta \lambda_h h^4 + \frac{1}{2}\delta \mu_s^2 s^2 + \frac{1}{4} \delta \lambda_s s^4 + \frac{1}{4} \delta\lambda_{hs} s^2 h^2\,,
\end{align}
where the counterterms are fixed by requiring them to cancel the effect of the CW potential on the physical masses, VEV conditions, and the quartic interactions
\begin{align}
& \left.\frac{\partial (V_{\rm CW} + V_{\rm CT})}{\partial h}\right|_{h=v,s=0} = 0 \,,
~~~\left.\frac{\partial (V_{\rm CW} + V_{\rm CT})}{\partial s}\right|_{h=0,s=w_0} = 0 \,,\nonumber \\
& \left.\frac{\partial^2 (V_{\rm CW} + V_{\rm CT})}{\partial h^2}\right|_{h=v,s=0} = 0\,,
~~~\left.\frac{\partial^2 (V_{\rm CW} + V_{\rm CT})}{\partial s^2}\right|_{h=v,s=0} = 0\,, \nonumber \\
& \left.\frac{\partial^4 (V_{\rm CW} + V_{\rm CT})}{\partial h^2 \partial s^2}\right|_{h=v,s=0} =0 \,,
\end{align}
where $w_0 \equiv \sqrt{- \mu_s^2/\lambda_s}$ is the ``would-be'' VEV of $s$ when $h=0$ at $T=0$.
The above conditions give
\begin{align}
    \delta \mu_h^2 &= \frac{1}{2} \left.\frac{\partial^2 V_{\rm CW}}{\partial h^2}\right|_{h=v,s=0} -  \frac{3}{2v}\left.\frac{\partial V_{\rm CW}}{\partial h}\right|_{h=v,s=0}\,, \nonumber \\
    \delta \mu_s^2 &= - \left.\frac{\partial^2 V_{\rm CW}}{\partial s^2}\right|_{h=v,s=0} +  \frac{v^2}{2}\left.\frac{\partial^4 V_{\rm CW}}{\partial h^2 \partial s^2}\right|_{h=v,s=0}\,, \nonumber \\
    \delta \lambda_h &= \frac{1}{2v^2} \left(\frac{1}{v} \left.\frac{\partial V_{\rm CW}}{\partial h}\right|_{h=v, s=0} - \left.\frac{\partial^2 V_{\rm CW}}{\partial h^2}\right|_{h=v, s=0} \right)\,, \nonumber \\
    \delta \lambda_{hs} &= - \left.\frac{\partial^4 V_{\rm CW}}{\partial h^2 \partial s^2}\right|_{h=v, s=0} \,, \nonumber \\
    \delta \lambda_s &= - \frac{\delta \mu_s^2}{w_0^2} - \frac{1}{w_0^3} \left.\frac{\partial V_{\rm CW}}{\partial s}\right|_{h=0, s=w_0}\,.
\end{align}
Since the Goldstone boson mass vanishes in the Landau gauge at the VEV, the derivative of the CW potential is divergent.
Fortunately, it has been shown that introducing an IR cutoff for the Goldstone masses can properly handle this problem.
A convenient choice is to take the cutoff scale to be the Higgs mass $m_h$~\cite{Cline:2011mm,Friedlander:2020tnq} for the logarithms in these derivatives whenever divergence happens, while a more dedicated procedure can be found in Ref.~\cite{Cline:1996mga}.

The finite-temperature potential at one-loop can be written as
\begin{equation}\label{eq:VT}
    V_{T} = \frac{T^4}{2\pi^2} \sum_i n_i J_{B/F} \left( \frac{\hat{m}_i^2}{T^2} \right) \,,
\end{equation}
where again $i$ runs over $\{ s, h, \chi_{1,2,3}, t, W^\pm, Z \}$ and we have defined the bosonic and fermionic thermal functions
\begin{equation}
    J_{B/F}(y^2) = \int_0^\infty dx\, x^2 \ln \left( 1 \mp e^{- \sqrt{x^2 + y^2}} \right) \,.
\end{equation}
At finite temperature, bosonic degrees of freedom become highly occupied in the IR and perturbation theory breaks down.
As mentioned at the beginning of this section, one can replace the masses of scalar and longitudinal gauge bosons with their thermal masses to resum the perturbation theory.
The thermal masses are
\begin{align}
    & \Pi_{\rm GB}^L = \frac{11}{6} \text{diag} ( g_2^2, g_2^2, g_2^2, g_1^{2} ) \,,\nonumber \\
    & \Pi_s = \frac{\lambda_s}{4} + \frac{\lambda_{hs}}{6} \,,\nonumber \\
    & \Pi_h = \Pi_{\chi_{1,2,3}} = \frac{\lambda_h}{2} + \frac{\lambda_{hs}}{24} + \frac{g_1^{2} + 3 g_2^2}{16} + \frac{y_t^2}{4} \,.
\end{align}
We note that one must re-evaluate the eigenvalues of $W^3-B$ mixing with the presence of $\Pi_{\rm GB}^L$ to get the correct $Z$ boson and photon masses.
Furthermore, though light degrees of freedom purely contribute a term $T^4$ to the potential and do not affect the relative depth between the true VEV and the false VEV, they contribute to the thermal quantities such as entropy density and energy density, and thus enter the computation of $v_w$.
We include these degrees of freedom by manually introducing the radiation term $- \pi^2 g_{\rm rad} T^4/90$ to $V_{T}$, with $g_{\rm rad} = 82.25$ being the radiation degrees of freedom.

\section{Collision Integrals and Relaxation Time}
\label{app:collision}
\setcounter{equation}{0}

\subsection{Collision Integral}

An important ingredient in the Boltzmann equation is the collision integral $\mathcal{C}$, which controls the rate at which deviations from equilibrium thermalize. The collision integral $\mathcal{C}_a$ for a particle $a$ is given by a weighted phase-space integral over all the matrix elements involving that particle. It is customary to include only 2-to-2 processes, as they give the leading contribution in a small coupling expansion. Furthermore, linearizing the collision integral in the out-of-equilibrium perturbations $\delta f_b=f_b-f_b^{{\rm eq}}$ is a good approximation \cite{DeCurtis:2024hvh,vandeVis:2025plm}, and allows one to write
\begin{align}
    \mathcal{C}_a^{\rm lin}[\mathbf{f}]=\sum_b\mathcal{C}_{ab}[\delta f_b] \,,
\end{align}
where $\mathbf{f}$ is a vector containing the distribution functions of all the species, and $\mathcal{C}_{ab}$ is a linear integral operator acting only on the distribution function of particle $b$.
This operator can be written as \cite{Ekstedt:2024fyq}
\begin{align}\label{eq:collisionIntegral}
    \mathcal{C}_{ab}[\delta f_b] =&  \frac{1}{4}\sum_{cde}\int \frac{d^3k_2 d^3k_3 d^3k_4}{(2\pi)^92E_2 2E_3 2E_4}(2\pi)^4\delta^{(4)}(K_1+K_2-K_3-K_4)|M_{ac\to de}(K_1,K_2;K_3,K_4)|^2\\
    & \times f_a^{\rm eq} f_c^{\rm eq} f_d^{\rm eq} f_e^{\rm eq} (\delta_{ab}F_a^c+\delta_{cb}F_c^a-\delta_{db}F_d^e-\delta_{eb}F_e^d)\delta f_b\nn \,,
\end{align}
with
\begin{align}
    F_b^a \equiv& \frac{e^{E_a/T}}{(f_b^{\rm eq})^2} \,.
\end{align}
Here, the particles $\{a,c,d,e\}$ carry the 4-momenta $\{K_1,K_2,K_3,K_4\}$, with $K_i=(E_i,\mathbf{k}_i)$.
We use the packages {\tt WallGoMatrix} and {\tt WallGoCollision} \cite{Ekstedt:2024fyq,vandeVis:2025plm} to compute the matrix elements $M_{ac\to de}$ and the integral (\ref{eq:collisionIntegral}), respectively. The computation proceeds by expanding the out-of-equilibrium perturbations $\delta f_a$ in a series of Chebyshev polynomials,
\begin{align}\label{eq:chebyshevExpansion}
    \delta f_a(z,k_z,p_\parallel)\approx\sum_{l=0}^{M-1}\sum_{m,n=0}^{N-1} \alpha_{lmn}^a T_l(\chi(z))T_m(\rho_z(k_z))T_n(\rho_\parallel(p_\parallel)) \,,
\end{align}
where $M$ and $N$ denote the numbers of basis functions in the spatial and momentum directions, respectively, and $\chi$, $\rho_z$, and $\rho_\parallel$ map the infinite intervals to the domain $[-1,1]$ on which the Chebyshev polynomials are defined. The approximation becomes exact in the limit $M,N\to\infty$, in which case the function $\delta f_a$ is fully specified by the coefficients $\alpha_{lmn}^a$. These coefficients thus provide a spectral representation of the deviation from equilibrium.

Using the expansion (\ref{eq:chebyshevExpansion}) and the linearity of $\mathcal{C}_{ab}[\delta f_b]$, one can obtain a similar expansion for the collision integral:
\begin{align}\label{eq:collExpansion1}
    \mathcal{C}_{a}^{\rm lin}[\mathbf{f}] &\approx \sum_b\mathcal{C}_{ab}\left[\sum_{l=0}^{M-1}\sum_{m,n=0}^{N-1} \alpha_{lmn}^b T_l(\chi)T_m(\rho_z)T_n(\rho_\parallel)\right]\nn\\
    &= \sum_b\sum_{l=0}^{M-1}\sum_{m,n=0}^{N-1} \alpha_{lmn}^b T_l(\chi)\mathcal{C}_{ab}[T_m(\rho_z)T_n(\rho_\parallel)] \,,
\end{align}
where the $z$ dependence could be factored out because $\mathcal{C}_{ab}$ acts only in momentum space. To leading-log accuracy, $\mathcal{C}_{ab}[T_m(\rho_z)T_n(\rho_\parallel)]$ is a function of the momentum only, and can therefore also be expanded in a series of Chebyshev polynomials:
\begin{align}\label{eq:collExpansion2}
    \mathcal{C}_{ab}[T_m(\rho_z)T_n(\rho_\parallel)]\approx\sum_{r,s=0}^{N-1} \Gamma_{mn;rs}^{ab}T_r(\rho_z)T_s(\rho_\parallel) \,.
\end{align}
Again, in the limit $N\to\infty$, $\Gamma_{mn;rs}^{ab}$ provides an exact spectral representation of the collision operator $\mathcal{C}_{ab}$. In practice, the matrix $\Gamma$ is computed by {\tt WallGoCollision}.

All the basic operations can now be performed conveniently in the spectral basis. For example, it follows directly from Eqs.~(\ref{eq:collExpansion1}) and (\ref{eq:collExpansion2}) that the spectral representation of $\mathcal{C}_{a}^{\rm lin}[\mathbf{f}]$ is given by the matrix product of $\Gamma$ and $\alpha$:
\begin{align}
    \sum_{b,m,n} \Gamma_{mn;rs}^{ab}\alpha_{lmn}^b.
\end{align}
More importantly, the inverse of $\mathcal{C}^{\rm lin}$ is represented in the spectral basis by the matrix inverse of $\Gamma$, defined by
\begin{align}
    \sum_{b,r,s}(\Gamma^{-1})_{kl;rs}^{ab}\Gamma_{rs;mn}^{bc}=\delta_{ac}\delta_{km}\delta_{ln}.
\end{align}
The matrix $\Gamma^{-1}$ can be computed using standard matrix inversion algorithms.

\subsection{Relaxation Time}\label{sec:relaxation:time}

Ultimately our quantity of interest is the relaxation time $\tau_a$, which enters the near-LTE limit described in Sec.~\ref{sec:nearLTE}. We show here how it can be computed from the spectral representation $\Gamma$ of the collision operator. In particular, we fix $\tau_a$ by requiring that, in the near-LTE limit, the full solution $\delta f_a$ of the Boltzmann equation reproduces the result $\delta f_a^{\rm RT}$ of the relaxation time approximation (RTA). The latter amounts to replacing the collision operator by
\begin{align}
    \mathcal{C}_{ab}\to\mathcal{C}_{ab}^{\rm RT}\equiv\frac{\mathcal{E}_aT^2}{\tau_a}\delta_{ab}.
\end{align}
In contrast to the full collision operator $\mathcal{C}_{ab}$, which couples different species, $\mathcal{C}_{ab}^{\rm RT}$ is taken to be diagonal in species space.
In the near-LTE limit, the Boltzmann equation for species $a$ reads
\begin{align}
    \mathcal{L}[f_a^{\rm eq}] + \sum_b\mathcal{C}_{ab}[\delta f_b] = 0 \,.
\end{align}
Using Eq.~(\ref{eq:liouvilleE}) and again replacing the weakly varying parameters by an average $\gamma v/T \rightarrow \langle \gamma v/T \rangle$, its formal solution is
\begin{align}
    \delta f_a\approx \frac{1}{2}\left\langle\frac{\gamma v}{T}\right\rangle\sum_b\partial_zm_b^2\mathcal{C}_{ab}^{-1}[f_{{\rm eq},b}'] \,,
\end{align}
where the inverse acts on both momentum and species space.

Rather than requiring the RTA solution $\delta f_a^{\rm RT}$ to match the full solution $\delta f_a$ pointwise, which is too strong of a condition, we require that it reproduce the same pressure as the full collision operator. Since the pressure is the relevant quantity for the wall's dynamics, this is a physically meaningful prescription. Starting from the definition of the pressure
\begin{align}
    \mathcal{P}_{\rm out}[\delta f_a] = - \frac{1}{2} \int\! dz\, \partial_z m_a^2 \int\frac{d^3k}{(2\pi)^3E_a}\delta f_a \,,
\end{align}
and demanding $\mathcal{P}_{\rm out}[\delta f_a] = \mathcal{P}_{\rm out}[\delta f_a^{\rm RT}]$, we obtain for the relaxation time
\begin{align}\label{eq:tauFormula}
    \tau_a=\frac{\sum_b\int\! dz\, \partial_z m_a^2\partial_z m_b^2\int\!\frac{d^3k}{(2\pi)^3 E_a}\mathcal{C}_{ab}^{-1}[f_{{\rm eq},b}']}{\int\! dz\, (\partial_z m_a^2)^2\int\!\frac{d^3k}{(2\pi)^3 E_a}\frac{1}{\mathcal{E}_aT^2}f_{{\rm eq},a}'} \,.
\end{align}
As written, $\tau_a$ is a general functional of all the mass profiles. In many cases, however, the integrands of the momentum integrals are approximately independent of position, which allows one to factorize the expression into a mass-dependent factor and a ratio of momentum integrals. If, in addition, the masses are proportional to the VEV of a scalar field, $m_a=y_a\phi$, Eq.~(\ref{eq:tauFormula}) reduces to
\begin{align}\label{eq:tauFormulaSimplified}
    \tau_a=\frac{\sum_b y_b^2\int\!\frac{d^3k}{(2\pi)^3 E_a}\mathcal{C}_{ab}^{-1}[f_{{\rm eq},b}']}{y_a^2\int\!\frac{d^3k}{(2\pi)^3 E_a}\frac{1}{\mathcal{E}_aT^2}f_{{\rm eq},a}'} \,,
\end{align}
which in turn yields Eq.~(\ref{eq:tauDiagonal}) when $\mathcal{C}_{ab}$ is diagonal in species space.

Note that this value of $\tau_a$ is constructed to reproduce the leading-order Chapman-Enskog result exactly. Its physical interpretation may therefore differ from that of a true relaxation time, which is set by the average time between collisions. In particular, for a light species interacting with a heavy one (e.g.~a light quark), Eq.~(\ref{eq:tauFormulaSimplified}) is enhanced by a factor $y_{\rm heavy}^2/y_{\rm light}^2$, rendering $\tau_{\rm light}$ unrealistically large when interpreted as a relaxation time. The associated entropy production is nevertheless proportional to $\tau_{\rm light}m_{\rm light}^4\sim y_{\rm light}^2 y_{\rm heavy}^2$ (see Appendix \ref{app:highT}), which is suppressed relative to that of the heavy species and can thus be safely neglected.

\section{High-\texorpdfstring{$T$}{T} Expansions}
\label{app:highT}
\setcounter{equation}{0}

Although we evaluate the NLTE entropy production Eq.~(\ref{eq:DeltaSLTE}) numerically, it can be informative to have an analytic expression for it. In this appendix, we derive its high-temperature expansion, valid in the regime $m/T \lesssim \pi$.

We start from the relation, with $z=E/T$,
\begin{align}
    f_{\rm eq}'(z)=
    \begin{cases} -\frac{1}{z^2}+2\sum_{l=1}^\infty\frac{(2\pi l)^2-z^2}{[z^2+(2\pi l)^2]^2}, & \mathrm{bosons}\\
    -\sum_{l=-\infty}^\infty\frac{(2l+1)^2\pi^2-z^2}{[z^2+(2l+1)^2\pi^2]^2}, & \mathrm{fermions}
    \end{cases}
\end{align}
This can be integrated term by term, then expanded in $m/T$ and finally resummed to obtain
\begin{align}
    \frac{1}{T}\int\frac{d^3k}{(2\pi)^3 E^2}f_{\rm eq}'=
    \begin{cases}
    -\frac{T}{8\pi m}+\frac{1}{4\pi^2}-\frac{m}{48\pi T}+\sum_{n=1}^\infty c_n^b \left(\frac{m}{T}\right)^{2n}, & \mathrm{bosons}\\
    -\frac{1}{4\pi^2}+\frac{m}{16\pi T}-\sum_{n=1}^\infty c_n^f\left(\frac{m}{T}\right)^{2n}, & \mathrm{fermions}
    \end{cases}
\end{align}
with
\begin{subequations}
\begin{align}
    c_n^b &= \frac{(-1)^{n-1}}{\pi^2(4\pi)^{2n}}\zeta(2n+1)\frac{(2n-2)!}{[(n-1)!]^2},\\
    c_n^f &= (2^{2n+1}-1)c_n^b.
\end{align}
\end{subequations}

Further progress can be made by assuming some \textit{ansatz} for the shape of the mass profile. We will adopt here a tanh \textit{ansatz} which takes the form
\begin{align}
    \frac{m(z)}{T(z)}\approx\frac{m_-}{2T_-}[1-\mathrm{tanh}(z/L)],
\end{align}
with $L$ the wall width. Note that this is only valid when the particle starts massless in front of the bubble ($m_+=0$).

Using this \textit{ansatz}, it is now possible to perform the $z$ integral in Eq.~(\ref{eq:DeltaSLTE}), which yields the final result
\begin{align}\label{eq:highTDeltaSLTE}
    \Delta S_{\rm micro}^{\rm NLTE}=\frac{\tau}{40\pi L}\left(\frac{m_-}{T_-}\right)^4\left\langle\gamma v T\right\rangle^2\times
    \begin{cases}
        \frac{5T_-}{6 m_-}-\frac{1}{\pi}+\frac{m_-}{18T_-}-\sum_{n=1}^\infty \frac{40 \pi c_n^b}{10+9n+2n^2}\left(\frac{m_-}{T_-}\right)^{2n}, & \mathrm{bosons}\\
        \frac{1}{\pi}-\frac{m_-}{6T_-}+\sum_{n=1}^\infty \frac{40\pi c_n^f}{10+9n+2n^2}\left(\frac{m_-}{T_-}\right)^{2n}, & \mathrm{fermions}
    \end{cases}
\end{align}
We explain in Appendix \ref{app:wallWidth} how $L$ can be evaluated.

\section{Wall Profile and Width}
\label{app:wallWidth}
\setcounter{equation}{0}

We describe here how a simple estimate of the wall profile $\phi(z)$ and width $L$ in the LTE limit can be obtained. In principle, out-of-equilibrium effects contribute at $\mathcal{O}(\tau)$ to $L$, but these only induce an $\mathcal{O}(\tau^2)$ correction to $\Delta S_{\rm micro}^{\rm NLTE}$, so neglecting them is consistent.

We approximate the wall $\phi_i(z)$ by a tanh profile, which only depends on the thickness $L_i$. This wall width follows from minimizing the static scalar field action
\begin{align}\label{eq:EOMAction}
    S=\int\! dz\left(\sum_i\frac{1}{2}(\partial_z\phi_i)^2+V\right),
\end{align}
which yields the moment equation for the field $i$
\begin{align}\label{eq:actionMinimization}
    0=\frac{\partial S}{\partial L_i}=\int\! dz\,\frac{\partial \phi_i}{\partial L_i}\left(-\partial_z^2\phi_i+\frac{\partial V}{\partial\phi_i}\right).
\end{align}
Assuming further that the scalar field $\phi_i$ acquires a VEV $v_i$, one obtains
\begin{subequations}
\begin{align}
    \phi_i(z) &= \frac{v_i}{2}\left[1-{\rm tanh} \left(\frac{z}{L_i}\right)\right],\\
    \frac{\partial \phi_i}{\partial L_i} &= -{\rm arctanh}\!\left(1-\frac{2\phi_i}{v_i}\right)\partial_z\phi_i,\\
    \partial_z^2\phi_i &= \frac{4(v_i-2\phi_i)(v_i-\phi_i)\phi_i}{v_i^2L_i^2}.
\end{align}
\end{subequations}
Changing the integration variable from $z$ to $\phi_i$, Eq.~(\ref{eq:actionMinimization}) becomes
\begin{align}\label{eq:wallWidth1}
    0&=\int_0^{v_i}\! d\phi_i\,{\rm arctanh}\!\left(1-\frac{2\phi_i}{v_i}\right)\left(-\frac{4(v_i-2\phi_i)(v_i-\phi_i)\phi_i}{v_i^2L_i^2}+\frac{\partial V}{\partial\phi_i}\right)\nn\\
    &= -\frac{v_i^2}{6L_i^2} + \int_0^{v_i}\! d\phi_i\,{\rm arctanh}\!\left(1-\frac{2\phi_i}{v_i}\right)\frac{\partial V}{\partial\phi_i}\equiv-\frac{v_i^2}{6L_i^2} + I_i,
\end{align}
whose solution is
\begin{align}\label{eq:wallWidth2}
    L_i = \frac{v_i}{\sqrt{6I_i}}.
\end{align}

In practice, the integral $I$ can be evaluated numerically, and this is the approach used to produce the results presented in Sec.~\ref{sec:results}. Further physical insight can nevertheless be gained by estimating $I$ analytically, which is possible in the case where the field path is a straight line between the two minima (or when there is a single field). In that case, all the field profiles can be expressed linearly in terms of a single field; for example, one can write $\phi_i=a_i+b_i \phi$, with $\phi$ being any linear combination of the fields $\phi_i$. Importantly, this implies that all the fields $\phi_i$ have the same width $L_i\equiv L$.

This allows one to rotate the field basis so that the integrated field $\phi_i$ now lies in the direction of the field path. In practice, this can be done by substituting in Eqs.~(\ref{eq:wallWidth1}) and (\ref{eq:wallWidth2}) $v_i\to v=\sqrt{\sum_iv_i^2}$, $\phi_i\to \phi$, and $\partial V/\partial\phi_i\to dV/d\phi$, which now represent respectively the total path length, the field coordinate along the path, and the total derivative in the path's direction.
We then exploit the trivial identity $I=(I+I)/2$ and perform the change of variables $\phi\to v-\phi$ in one of the two copies to rewrite the integral $I$ as
\begin{align}\label{eq:Iintegral}
    I&=\frac{1}{2}\int_0^v\! d\phi\,{\rm arctanh}\!\left(1-\frac{2\phi}{v}\right)\left(V'(\phi)-V'(v-\phi)\right)\nn\\
    & = \frac{v}{4}\int_0^v\! d\phi\, \frac{V(\phi)+V(v-\phi)-2\bar V}{\phi(v-\phi)},
\end{align}
where the second line follows from integration by parts, with $\bar V = (V(0)+V(v))/2$ introduced to cancel the boundary term. It is now understood that the integral and the potential are evaluated along the field path. The numerator and its first derivative both vanish at the endpoints, so the integrand has simple roots at $\phi=0$ and $\phi=v$. Moreover, if $V$ is a polynomial of degree $n$ in $\phi$, the integrand is a polynomial of degree $n-2$.

An efficient method for evaluating Eq.~(\ref{eq:Iintegral}) is Gauss-Lobatto quadrature, which takes the general form
\begin{align}\label{eq:gaussQuad}
    \int_{-1}^1 dx\, \omega(x)f(x) \approx \sum_{i=1}^n w_i f(x_i),
\end{align}
where $\omega(x)$ is a positive weight function and the $w_i$ are expansion coefficients. The expansion nodes $x_i$ consist of the endpoints $\pm1$ together with the extrema of the orthogonal polynomial $P_{n-1}(x)$ associated with $\omega(x)$. Equation~(\ref{eq:gaussQuad}) is exact when $f(x)$ is a polynomial of degree $2n-3$ or lower, and converges exponentially in $n$ for sufficiently smooth nonpolynomial $f(x)$.

A simple estimate of $I$ follows from taking $n=3$ and $\omega(x)=1$, in which case $P_n$ is the Legendre polynomial of degree $n$. The nodes and weights are then $x_1=-x_3=-1$, $x_2=0$, $w_1=w_3=1/3$ and $w_2=4/3$, leading to
\begin{align}
    I \approx \frac{4}{3}\big(V(v/2)-\bar V\big).
\end{align}
This formula is exact whenever $V(\phi)$ is a polynomial of degree 5 or less. The wall width then reads
\begin{align}
    L\approx\frac{v}{\sqrt{8\big(V(v/2)-\bar V\big)}}.
\end{align}
For the important case of a quartic $V$, the width depends only on the VEV and the quartic coupling $\lambda$:
\begin{align}
    L_{\rm quartic}=\frac{2^{3/2}}{v\sqrt{\lambda}}.
\end{align}
In the thin-wall limit, $V(v/2)-\bar V$ approaches the barrier height $V_b$, and one recovers the well-known approximation
\begin{align}
    L_{\rm thin\ wall} = \frac{v}{\sqrt{8V_b}}.
\end{align}

A different estimate is obtained by exploiting the fact that the integrand of $I$ has simple roots at $\phi=0,v$. These roots can be absorbed into the weight function by choosing $\omega(x)=1-x^2$, which corresponds to the Gegenbauer polynomial $C_n^{(3/2)}$. The same level of accuracy is now obtained with only $n=2$, yielding a solution in terms of the squared scalar field mass $m_\phi^2=\partial^2V/\partial\phi^2$
\begin{align}
    I\approx\frac{v^2}{48}\big(m_\phi^2(0)+m_\phi^2(v)\big).
\end{align}
This is particularly convenient as it only requires information about the minima of the potential. A higher-order estimate is obtained with $n=3$, yielding
\begin{align}
    I\approx\frac{v^2}{240}\big(m_\phi^2(0)+m_\phi^2(v)\big)+\frac{16}{15}\big(V(v/2)-\bar V\big),
\end{align}
which is now exact whenever $V(\phi)$ is a polynomial of degree 7 or less.

\begin{figure}[t]
    \centering
    \includegraphics[width=0.7\linewidth]{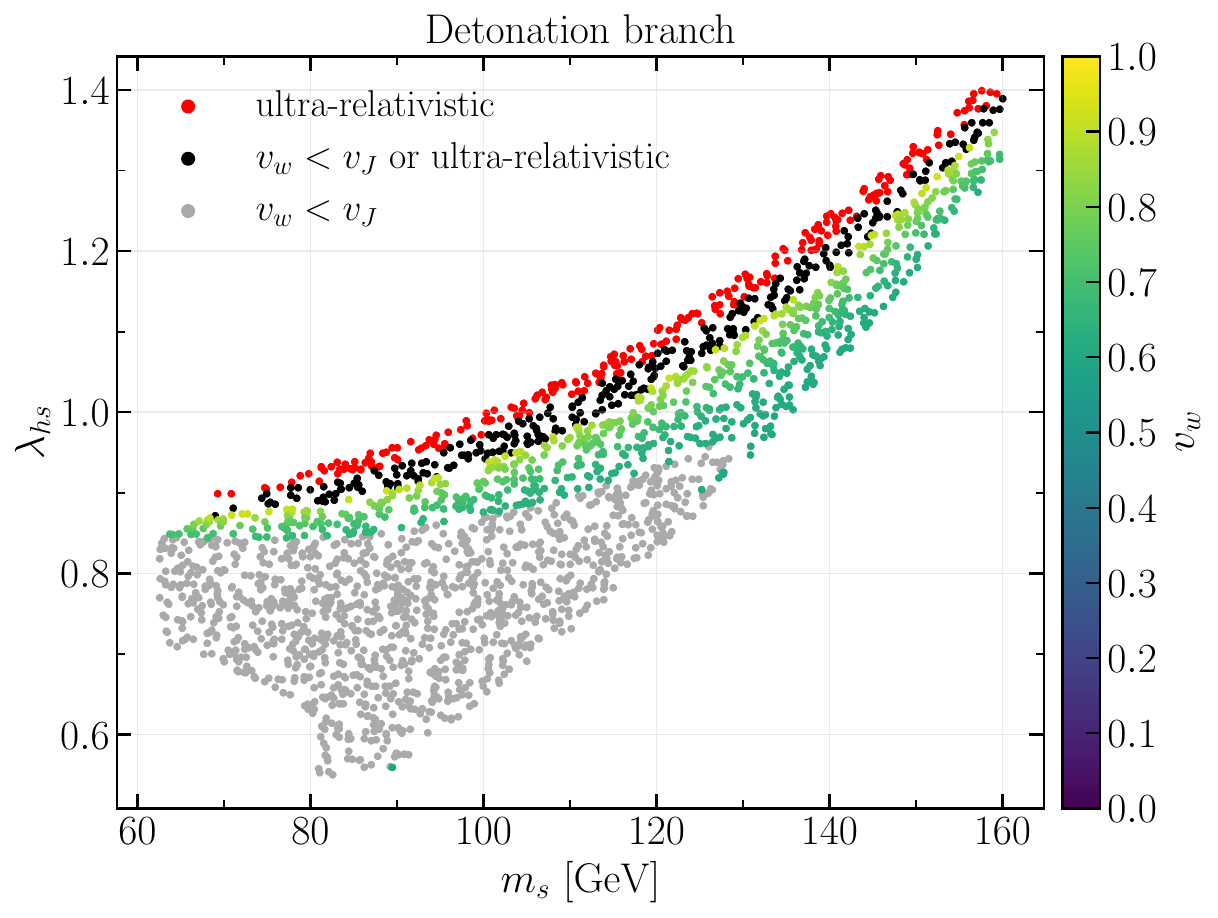}
    \caption{Solution of the detonation branch with the method developed in this work. Following the scanning setup in Fig.~\ref{fig:scan-light}, we fix $\lambda_s = 1$.
    Gray: a deflagration/hybrid solution exists, while the residual $R_{\rm out}$ is always positive in the detonation regime. The bubble wall will thus be decelerated back to the deflagration solution if initially that solution is skipped.
    Black: a deflagration/hybrid solution exists, while the residual is always negative in the detonation regime. The bubble wall becomes ultra-relativistic if the initial deflagration solution is skipped. Red: no deflagration solution or finite detonation solution, and the bubble wall will become ultra-relativistic. Colored points: a finite detonation solution exists in addition to the deflagration/hybrid points. The solution in the detonation regime is shown by the color.}
    \label{fig:detonation}
\end{figure}

\section{Detonation Branch}
\label{app:det:branch}
\setcounter{equation}{0}

Following the claim in Ref.~\cite{Krajewski:2024zxg}, the steady-state solution of the fluid profile might not be reached in the deflagration regime.
In that case, the bubble wall might skip the deflagration solution at the initial stage of acceleration and directly enter the detonation regime.
If a stable detonation solution exists there, the terminal velocity will be that solution.
Otherwise, when the steady-state solution forms, the positive residual $R_{\rm out}(v_w)$ there will decelerate the bubble wall back to the deflagration solution, or the negative residual there will keep accelerating the wall until it is ultra-relativistic.

Fig.~\ref{fig:detonation} shows the possible outcomes for all parameter
points when the deflagration solutions are bypassed. The results are
classified into four categories:
\begin{itemize}
    \item 701 points admit both a deflagration/hybrid solution and a finite detonation solution,
    with the corresponding detonation solutions represented by the
    \textbf{color map}.

    \item 1161 points admit deflagration/hybrid solutions and have positive
    residuals, $R_{\rm out}(v_w) > 0$, throughout the detonation regime.
    If the deflagration solutions are bypassed, the bubble walls
    decelerate back to their deflagration solutions. These points
    are shown in \textbf{gray}.

    \item 275 points admit deflagration/hybrid solutions and have negative
    residuals, $R_{\rm out}(v_w) < 0$, throughout the detonation regime.
    If the deflagration solutions are bypassed, the bubble walls
    continue to accelerate and eventually become ultra-relativistic.
    These points are shown in \textbf{black}.

    \item The remaining 234 points, which do not admit deflagration
    solutions, correspond to ultra-relativistic bubble walls.
    These are the same ultra-relativistic points identified in Fig.~\ref{fig:scan-light}
    and are shown in \textbf{red}.
\end{itemize}

\end{appendix}

\newpage
\bibliographystyle{utphys}
\bibliography{ref}{}

@article{Ai:2024btx,
  archiveprefix = {arXiv},
  author        = {Ai, Wen-Yuan and Laurent, Benoit and van de Vis, Jorinde},
  doi           = {10.1007/JHEP02(2025)119},
  eprint        = {2411.13641},
  journal       = {JHEP},
  pages         = {119},
  primaryclass  = {hep-ph},
  reportnumber  = {CERN-TH-2024-198, KCL-PH-TH/2024-57},
  title         = {{Bounds on the bubble wall velocity}},
  volume        = {02},
  year          = {2025}
}

@article{Ekstedt:2024fyq,
  archiveprefix = {arXiv},
  author        = {Ekstedt, Andreas and Gould, Oliver and Hirvonen, Joonas and Laurent, Benoit and Niemi, Lauri and Schicho, Philipp and van de Vis, Jorinde},
  doi           = {10.1007/JHEP04(2025)101},
  eprint        = {2411.04970},
  journal       = {JHEP},
  pages         = {101},
  primaryclass  = {hep-ph},
  reportnumber  = {CERN-TH-2024-174, DESY-24-162, HIP-2024-21/TH},
  title         = {{How fast does the WallGo? A package for computing wall velocities in first-order phase transitions}},
  volume        = {04},
  year          = {2025}
}

@article{Espinosa:2010hh,
  archiveprefix = {arXiv},
  author        = {Espinosa, Jose R. and Konstandin, Thomas and No, Jose M. and Servant, Geraldine},
  doi           = {10.1088/1475-7516/2010/06/028},
  eprint        = {1004.4187},
  journal       = {JCAP},
  pages         = {028},
  primaryclass  = {hep-ph},
  reportnumber  = {CERN-PH-TH-2010-027},
  title         = {{Energy Budget of Cosmological First-order Phase Transitions}},
  volume        = {06},
  year          = {2010}
}

@article{Laurent:2020gpg,
  archiveprefix = {arXiv},
  author        = {Laurent, Benoit and Cline, James M.},
  doi           = {10.1103/PhysRevD.102.063516},
  eprint        = {2007.10935},
  journal       = {Phys. Rev. D},
  number        = {6},
  pages         = {063516},
  primaryclass  = {hep-ph},
  title         = {{Fluid equations for fast-moving electroweak bubble walls}},
  volume        = {102},
  year          = {2020}
}

@article{Laurent:2022jrs,
  archiveprefix = {arXiv},
  author        = {Laurent, Benoit and Cline, James M.},
  doi           = {10.1103/PhysRevD.106.023501},
  eprint        = {2204.13120},
  journal       = {Phys. Rev. D},
  number        = {2},
  pages         = {023501},
  primaryclass  = {hep-ph},
  title         = {{First principles determination of bubble wall velocity}},
  volume        = {106},
  year          = {2022}
}

@article{Moore:1995si,
  archiveprefix = {arXiv},
  author        = {Moore, Guy D. and Prokopec, Tomislav},
  doi           = {10.1103/PhysRevD.52.7182},
  eprint        = {hep-ph/9506475},
  journal       = {Phys. Rev. D},
  pages         = {7182--7204},
  reportnumber  = {PUPT-1544, PUP-TH-1544, LANCS-TH-9517},
  title         = {{How fast can the wall move? A Study of the electroweak phase transition dynamics}},
  volume        = {52},
  year          = {1995}
}

@article{Konstandin:2014zta,
  archiveprefix = {arXiv},
  author        = {Konstandin, Thomas and Nardini, Germano and Rues, Ingo},
  doi           = {10.1088/1475-7516/2014/09/028},
  eprint        = {1407.3132},
  journal       = {JCAP},
  pages         = {028},
  primaryclass  = {hep-ph},
  reportnumber  = {DESY-14-127, NSF-KITP-14-089},
  title         = {{From Boltzmann equations to steady wall velocities}},
  volume        = {09},
  year          = {2014}
}

@article{Ai:2021kak,
  archiveprefix = {arXiv},
  author        = {Ai, Wen-Yuan and Garbrecht, Bjorn and Tamarit, Carlos},
  doi           = {10.1088/1475-7516/2022/03/015},
  eprint        = {2109.13710},
  journal       = {JCAP},
  number        = {03},
  pages         = {015},
  primaryclass  = {hep-ph},
  reportnumber  = {CP3-21-53, TUM-HEP-1365-21},
  title         = {{Bubble wall velocities in local equilibrium}},
  volume        = {03},
  year          = {2022}
}

@article{Giese:2020rtr,
  archiveprefix = {arXiv},
  author        = {Giese, Felix and Konstandin, Thomas and van de Vis, Jorinde},
  doi           = {10.1088/1475-7516/2020/07/057},
  eprint        = {2004.06995},
  journal       = {JCAP},
  number        = {07},
  pages         = {057},
  primaryclass  = {astro-ph.CO},
  reportnumber  = {DESY-20-064},
  title         = {{Model-independent energy budget of cosmological first-order phase transitions{\textemdash}A sound argument to go beyond the bag model}},
  volume        = {07},
  year          = {2020}
}

@article{Ai:2023see,
  archiveprefix = {arXiv},
  author        = {Ai, Wen-Yuan and Laurent, Benoit and van de Vis, Jorinde},
  doi           = {10.1088/1475-7516/2023/07/002},
  eprint        = {2303.10171},
  journal       = {JCAP},
  pages         = {002},
  primaryclass  = {astro-ph.CO},
  reportnumber  = {KCL-PH-TH/2023-19},
  title         = {{Model-independent bubble wall velocities in local thermal equilibrium}},
  volume        = {07},
  year          = {2023}
}

@article{vandeVis:2025plm,
  archiveprefix = {arXiv},
  author        = {van de Vis, Jorinde and Schicho, Philipp and Niemi, Lauri and Laurent, Benoit and Hirvonen, Joonas and Gould, Oliver},
  doi           = {10.1007/JHEP04(2026)041},
  eprint        = {2510.27691},
  journal       = {JHEP},
  pages         = {041},
  primaryclass  = {hep-ph},
  reportnumber  = {CERN-TH-2025-221},
  title         = {{WallGo investigates: Theoretical uncertainties in the bubble wall velocity}},
  volume        = {04},
  year          = {2026}
}

@article{Cline:2025bwe,
  archiveprefix = {arXiv},
  author        = {Cline, James M. and Laurent, Benoit},
  doi           = {10.1103/PhysRevD.111.083522},
  eprint        = {2502.12321},
  journal       = {Phys. Rev. D},
  number        = {8},
  pages         = {083522},
  primaryclass  = {hep-ph},
  title         = {{Bubble wall velocity for first-order QCD phase transition}},
  volume        = {111},
  year          = {2025}
}

@article{Carena:2025flp,
  archiveprefix = {arXiv},
  author        = {Carena, Marcela and Ireland, Aurora and Ou, Tong and Wang, Isaac R.},
  doi           = {10.1007/JHEP09(2025)175},
  eprint        = {2504.17841},
  journal       = {JHEP},
  pages         = {175},
  primaryclass  = {hep-ph},
  reportnumber  = {FERMILAB-PUB-25-0266-T},
  title         = {{The discriminant power of bubble wall velocities: gravitational waves and electroweak baryogenesis}},
  volume        = {09},
  year          = {2025}
}

@article{Bodeker:2017cim,
    author = "Bodeker, Dietrich and Moore, Guy D.",
    title = "{Electroweak Bubble Wall Speed Limit}",
    eprint = "1703.08215",
    archivePrefix = "arXiv",
    primaryClass = "hep-ph",
    doi = "10.1088/1475-7516/2017/05/025",
    journal = "JCAP",
    volume = "05",
    pages = "025",
    year = "2017"
}

@article{Eriksson:2025owh,
    author = "Eriksson, M. and Laine, M.",
    title = "{Entropy production at electroweak bubble walls from scalar field fluctuations}",
    eprint = "2507.07755",
    archivePrefix = "arXiv",
    primaryClass = "hep-ph",
    doi = "10.1088/1475-7516/2025/09/027",
    journal = "JCAP",
    volume = "09",
    pages = "027",
    year = "2025"
}

@article{Krajewski:2024zxg,
    author = "Krajewski, Tomasz and Lewicki, Marek and Na{\l}{\k{e}}cz, Ignacy and Zych, Mateusz",
    title = "{Steady-state bubbles beyond local thermal equilibrium}",
    eprint = "2411.16580",
    archivePrefix = "arXiv",
    primaryClass = "astro-ph.CO",
    doi = "10.1007/JHEP06(2025)118",
    journal = "JHEP",
    volume = "06",
    pages = "118",
    year = "2025"
}

@article{Krajewski:2026kcm,
    author = "Krajewski, Tomasz and Lewicki, Marek and Merchand, Marco and Na{\l}{\k{e}}cz, Ignacy and Zych, Mateusz",
    title = "{From friction scaling to an efficient method for estimating bubble wall velocity}",
    eprint = "2603.24583",
    archivePrefix = "arXiv",
    primaryClass = "astro-ph.CO",
    month = "3",
    year = "2026"
}

@article{Ignatius:1993qn,
    author = "Ignatius, J. and Kajantie, K. and Kurki-Suonio, H. and Laine, M.",
    title = "{The growth of bubbles in cosmological phase transitions}",
    eprint = "astro-ph/9309059",
    archivePrefix = "arXiv",
    reportNumber = "HU-TFT-93-43",
    doi = "10.1103/PhysRevD.49.3854",
    journal = "Phys. Rev. D",
    volume = "49",
    pages = "3854--3868",
    year = "1994"
}

@article{DeCurtis:2024hvh,
    author = "De Curtis, Stefania and Delle Rose, Luigi and Guiggiani, Andrea and Gil Muyor, {\'A}ngel and Panico, Giuliano",
    title = "{Non-linearities in cosmological bubble wall dynamics}",
    eprint = "2401.13522",
    archivePrefix = "arXiv",
    primaryClass = "hep-ph",
    doi = "10.1007/JHEP05(2024)009",
    journal = "JHEP",
    volume = "05",
    pages = "009",
    year = "2024"
}

@article{ANDERSON1974466,
title = {A relativistic relaxation-time model for the Boltzmann equation},
journal = {Physica},
volume = {74},
number = {3},
pages = {466-488},
year = {1974},
issn = {0031-8914},
doi = {https://doi.org/10.1016/0031-8914(74)90355-3},
url = {https://www.sciencedirect.com/science/article/pii/0031891474903553},
author = {J.L. Anderson and H.R. Witting},
}

@article{Friedlander:2020tnq,
    author = "Friedlander, Avi and Banta, Ian and Cline, James M. and Tucker-Smith, David",
    title = "{Wall speed and shape in singlet-assisted strong electroweak phase transitions}",
    eprint = "2009.14295",
    archivePrefix = "arXiv",
    primaryClass = "hep-ph",
    doi = "10.1103/PhysRevD.103.055020",
    journal = "Phys. Rev. D",
    volume = "103",
    number = "5",
    pages = "055020",
    year = "2021"
}

@article{Parwani:1991gq,
    author = "Parwani, Rajesh R.",
    title = "{Resummation in a hot scalar field theory}",
    eprint = "hep-ph/9204216",
    archivePrefix = "arXiv",
    reportNumber = "ITP-SB-91-64",
    doi = "10.1103/PhysRevD.45.4695",
    journal = "Phys. Rev. D",
    volume = "45",
    pages = "4695",
    year = "1992",
    note = "[Erratum: Phys.Rev.D 48, 5965 (1993)]"
}

@article{Cline:1996mga,
    author = "Cline, James M. and Lemieux, Pierre-Anthony",
    title = "{Electroweak phase transition in two Higgs doublet models}",
    eprint = "hep-ph/9609240",
    archivePrefix = "arXiv",
    reportNumber = "MCGILL-96-16",
    doi = "10.1103/PhysRevD.55.3873",
    journal = "Phys. Rev. D",
    volume = "55",
    pages = "3873--3881",
    year = "1997"
}

@article{Cline:2011mm,
    author = "Cline, James M. and Kainulainen, Kimmo and Trott, Michael",
    title = "{Electroweak Baryogenesis in Two Higgs Doublet Models and B meson anomalies}",
    eprint = "1107.3559",
    archivePrefix = "arXiv",
    primaryClass = "hep-ph",
    doi = "10.1007/JHEP11(2011)089",
    journal = "JHEP",
    volume = "11",
    pages = "089",
    year = "2011"
}

@article{ParticleDataGroup:2024cfk,
    author = "Navas, S. and others",
    collaboration = "Particle Data Group",
    title = "{Review of particle physics}",
    doi = "10.1103/PhysRevD.110.030001",
    journal = "Phys. Rev. D",
    volume = "110",
    number = "3",
    pages = "030001",
    year = "2024"
}

@article{Barni:2024lkj,
    author = "Barni, Giulio and Blasi, Simone and Vanvlasselaer, Miguel",
    title = "{The hydrodynamics of inverse phase transitions}",
    eprint = "2406.01596",
    archivePrefix = "arXiv",
    primaryClass = "hep-ph",
    doi = "10.1088/1475-7516/2024/10/042",
    journal = "JCAP",
    volume = "10",
    pages = "042",
    year = "2024"
}

@article{Ai:2024shx,
    author = "Ai, Wen-Yuan and Nagels, Xander and Vanvlasselaer, Miguel",
    title = "{Criterion for ultra-fast bubble walls: the impact of hydrodynamic obstruction}",
    eprint = "2401.05911",
    archivePrefix = "arXiv",
    primaryClass = "hep-ph",
    reportNumber = "KCL-PH-TH/2024-01",
    doi = "10.1088/1475-7516/2024/03/037",
    journal = "JCAP",
    volume = "03",
    pages = "037",
    year = "2024"
}

@article{Caprini:2019egz,
    author = "Caprini, Chiara and others",
    title = "{Detecting gravitational waves from cosmological phase transitions with LISA: an update}",
    eprint = "1910.13125",
    archivePrefix = "arXiv",
    primaryClass = "astro-ph.CO",
    reportNumber = "DESY-19-159, IPPP/19/27, HIP-2019-14/TH, MITP/19-066, IFT-UAM/CSIC-19-139",
    doi = "10.1088/1475-7516/2020/03/024",
    journal = "JCAP",
    volume = "03",
    pages = "024",
    year = "2020"
}

@article{Kajantie:1995kf,
    author = "Kajantie, K. and Laine, M. and Rummukainen, K. and Shaposhnikov, Mikhail E.",
    title = "{The Electroweak phase transition: A Nonperturbative analysis}",
    eprint = "hep-lat/9510020",
    archivePrefix = "arXiv",
    reportNumber = "CERN-TH-95-263, HD-THEP-95-44, HU-TFT-95-57, IUHET-318",
    doi = "10.1016/0550-3213(96)00052-1",
    journal = "Nucl. Phys. B",
    volume = "466",
    pages = "189--258",
    year = "1996"
}

@article{Kajantie:1996mn,
    author = "Kajantie, K. and Laine, M. and Rummukainen, K. and Shaposhnikov, Mikhail E.",
    title = "{Is there a~ hot electroweak phase transition at $m_H \gtrsim m_W$?}",
    eprint = "hep-ph/9605288",
    archivePrefix = "arXiv",
    reportNumber = "CERN-TH-96-126, HD-THEP-96-15, IUHET-333",
    doi = "10.1103/PhysRevLett.77.2887",
    journal = "Phys. Rev. Lett.",
    volume = "77",
    pages = "2887--2890",
    year = "1996"
}

@article{Kajantie:1996qd,
    author = "Kajantie, K. and Laine, M. and Rummukainen, K. and Shaposhnikov, Mikhail E.",
    title = "{A Nonperturbative analysis of the finite T phase transition in SU(2) x U(1) electroweak theory}",
    eprint = "hep-lat/9612006",
    archivePrefix = "arXiv",
    reportNumber = "BI-TP-96-54, CERN-TH-96-334A, HD-THEP-96-48",
    doi = "10.1016/S0550-3213(97)00164-8",
    journal = "Nucl. Phys. B",
    volume = "493",
    pages = "413--438",
    year = "1997"
}

@article{Gurtler:1997hr,
    author = "Gurtler, M. and Ilgenfritz, Ernst-Michael and Schiller, A.",
    title = "{Where the electroweak phase transition ends}",
    eprint = "hep-lat/9704013",
    archivePrefix = "arXiv",
    reportNumber = "UL-NTZ-10-97, HUB-EP-97-24, DESY-97-086",
    doi = "10.1103/PhysRevD.56.3888",
    journal = "Phys. Rev. D",
    volume = "56",
    pages = "3888--3895",
    year = "1997"
}

@article{Bhattacharya:2014ara,
    author = "Bhattacharya, Tanmoy and others",
    title = "{QCD Phase Transition with Chiral Quarks and Physical Quark Masses}",
    eprint = "1402.5175",
    archivePrefix = "arXiv",
    primaryClass = "hep-lat",
    reportNumber = "BNL-103837-2014-JA, CU-TP-1205, INT-PUB-14-003, LLNL-JRNL-650194",
    doi = "10.1103/PhysRevLett.113.082001",
    journal = "Phys. Rev. Lett.",
    volume = "113",
    number = "8",
    pages = "082001",
    year = "2014"
}

@article{Aoki:1999fi,
    author = "Aoki, Y. and Csikor, F. and Fodor, Z. and Ukawa, A.",
    title = "{The Endpoint of the first order phase transition of the SU(2) gauge Higgs model on a four-dimensional isotropic lattice}",
    eprint = "hep-lat/9901021",
    archivePrefix = "arXiv",
    reportNumber = "ITP-BUDAPEST-547, UTCCP-P-60, UTHEP-397",
    doi = "10.1103/PhysRevD.60.013001",
    journal = "Phys. Rev. D",
    volume = "60",
    pages = "013001",
    year = "1999"
}

@article{Aoki:2006we,
    author = "Aoki, Y. and Endrodi, G. and Fodor, Z. and Katz, S. D. and Szabo, K. K.",
    title = "{The Order of the quantum chromodynamics transition predicted by the standard model of particle physics}",
    eprint = "hep-lat/0611014",
    archivePrefix = "arXiv",
    doi = "10.1038/nature05120",
    journal = "Nature",
    volume = "443",
    pages = "675--678",
    year = "2006"
}

@article{Csikor:1998eu,
    author = "Csikor, F. and Fodor, Z. and Heitger, J.",
    title = "{Endpoint of the hot electroweak phase transition}",
    eprint = "hep-ph/9809291",
    archivePrefix = "arXiv",
    reportNumber = "ITP-BUDAPEST-541, KEK-TH-580, KEK-PREPRINT-98-160, MS-TPI-98-16",
    doi = "10.1103/PhysRevLett.82.21",
    journal = "Phys. Rev. Lett.",
    volume = "82",
    pages = "21--24",
    year = "1999"
}

@article{Witten:1984rs,
    author = "Witten, Edward",
    title = "{Cosmic Separation of Phases}",
    reportNumber = "PRINT-84-0400 (IAS,PRINCETON)",
    doi = "10.1103/PhysRevD.30.272",
    journal = "Phys. Rev. D",
    volume = "30",
    pages = "272--285",
    year = "1984"
}

@article{Hogan:1986dsh,
    author = "Hogan, C. J.",
    title = "{Gravitational radiation from cosmological phase transitions}",
    doi = "10.1093/mnras/218.4.629",
    journal = "Mon. Not. Roy. Astron. Soc.",
    volume = "218",
    number = "4",
    pages = "629--636",
    year = "1986"
}

@article{Kosowsky:1991ua,
    author = "Kosowsky, Arthur and Turner, Michael S. and Watkins, Richard",
    title = "{Gravitational Radiation from Colliding Vacuum Bubbles}",
    reportNumber = "FERMILAB-PUB-91-323-A",
    doi = "10.1103/PhysRevD.45.4514",
    journal = "Phys. Rev. D",
    volume = "45",
    pages = "4514--4535",
    year = "1992"
}

@article{Kosowsky:1992vn,
    author = "Kosowsky, Arthur and Turner, Michael S.",
    title = "{Gravitational radiation from colliding vacuum bubbles: envelope approximation to many bubble collisions}",
    eprint = "astro-ph/9211004",
    archivePrefix = "arXiv",
    reportNumber = "FERMILAB-PUB-92-295-A",
    doi = "10.1103/PhysRevD.47.4372",
    journal = "Phys. Rev. D",
    volume = "47",
    pages = "4372--4391",
    year = "1993"
}

@article{Kamionkowski:1993fg,
    author = "Kamionkowski, Marc and Kosowsky, Arthur and Turner, Michael S.",
    title = "{Gravitational radiation from first order phase transitions}",
    eprint = "astro-ph/9310044",
    archivePrefix = "arXiv",
    reportNumber = "IASSNS-HEP-93-44, FERMILAB-PUB-93-235-A",
    doi = "10.1103/PhysRevD.49.2837",
    journal = "Phys. Rev. D",
    volume = "49",
    pages = "2837--2851",
    year = "1994"
}

@article{Hindmarsh:2013xza,
    author = "Hindmarsh, Mark and Huber, Stephan J. and Rummukainen, Kari and Weir, David J.",
    title = "{Gravitational waves from the sound of a first order phase transition}",
    eprint = "1304.2433",
    archivePrefix = "arXiv",
    primaryClass = "hep-ph",
    reportNumber = "HIP-2013-07-TH",
    doi = "10.1103/PhysRevLett.112.041301",
    journal = "Phys. Rev. Lett.",
    volume = "112",
    pages = "041301",
    year = "2014"
}

@article{LISA:2017pwj,
    author = "Amaro-Seoane, Pau and others",
    collaboration = "LISA",
    title = "{Laser Interferometer Space Antenna}",
    eprint = "1702.00786",
    archivePrefix = "arXiv",
    primaryClass = "astro-ph.IM",
    month = "2",
    year = "2017"
}

@article{Corbin:2005ny,
    author = "Corbin, Vincent and Cornish, Neil J.",
    title = "{Detecting the cosmic gravitational wave background with the big bang observer}",
    eprint = "gr-qc/0512039",
    archivePrefix = "arXiv",
    doi = "10.1088/0264-9381/23/7/014",
    journal = "Class. Quant. Grav.",
    volume = "23",
    pages = "2435--2446",
    year = "2006"
}

@article{Kawamura:2011zz,
    author = "Kawamura, Seiji and others",
    editor = "Buchman, Sasha and Sun, Ke-Xun",
    title = "{The Japanese space gravitational wave antenna: DECIGO}",
    doi = "10.1088/0264-9381/28/9/094011",
    journal = "Class. Quant. Grav.",
    volume = "28",
    pages = "094011",
    year = "2011"
}

@article{Gong:2014mca,
    author = "Gong, Xuefei and others",
    editor = "Ciani, Giacomo and Conklin, John W. and Mueller, Guido",
    title = "{Descope of the ALIA mission}",
    eprint = "1410.7296",
    archivePrefix = "arXiv",
    primaryClass = "gr-qc",
    doi = "10.1088/1742-6596/610/1/012011",
    journal = "J. Phys. Conf. Ser.",
    volume = "610",
    number = "1",
    pages = "012011",
    year = "2015"
}

@article{TianQin:2015yph,
    author = "Luo, Jun and others",
    collaboration = "TianQin",
    title = "{TianQin: a space-borne gravitational wave detector}",
    eprint = "1512.02076",
    archivePrefix = "arXiv",
    primaryClass = "astro-ph.IM",
    doi = "10.1088/0264-9381/33/3/035010",
    journal = "Class. Quant. Grav.",
    volume = "33",
    number = "3",
    pages = "035010",
    year = "2016"
}

@article{Kuzmin:1985mm,
    author = "Kuzmin, V. A. and Rubakov, V. A. and Shaposhnikov, M. E.",
    title = "{On the Anomalous Electroweak Baryon Number Nonconservation in the Early Universe}",
    reportNumber = "IC/85/8",
    doi = "10.1016/0370-2693(85)91028-7",
    journal = "Phys. Lett. B",
    volume = "155",
    pages = "36",
    year = "1985"
}

@article{Shaposhnikov:1987tw,
    author = "Shaposhnikov, M. E.",
    title = "{Baryon Asymmetry of the Universe in Standard Electroweak Theory}",
    doi = "10.1016/0550-3213(87)90127-1",
    journal = "Nucl. Phys. B",
    volume = "287",
    pages = "757--775",
    year = "1987"
}

@article{Morrissey:2012db,
    author = "Morrissey, David E. and Ramsey-Musolf, Michael J.",
    title = "{Electroweak baryogenesis}",
    eprint = "1206.2942",
    archivePrefix = "arXiv",
    primaryClass = "hep-ph",
    reportNumber = "NPAC-12-08",
    doi = "10.1088/1367-2630/14/12/125003",
    journal = "New J. Phys.",
    volume = "14",
    pages = "125003",
    year = "2012"
}

@article{Garbrecht:2018mrp,
    author = {Garbrecht, Bj{\"o}rn},
    title = "{Why is there more matter than antimatter? Calculational methods for leptogenesis and electroweak baryogenesis}",
    eprint = "1812.02651",
    archivePrefix = "arXiv",
    primaryClass = "hep-ph",
    reportNumber = "TUM-HEP-1177-18",
    doi = "10.1016/j.ppnp.2019.103727",
    journal = "Prog. Part. Nucl. Phys.",
    volume = "110",
    pages = "103727",
    year = "2020"
}

@article{Baker:2019ndr,
    author = "Baker, Michael J. and Kopp, Joachim and Long, Andrew J.",
    title = "{Filtered Dark Matter at a First Order Phase Transition}",
    eprint = "1912.02830",
    archivePrefix = "arXiv",
    primaryClass = "hep-ph",
    doi = "10.1103/PhysRevLett.125.151102",
    journal = "Phys. Rev. Lett.",
    volume = "125",
    number = "15",
    pages = "151102",
    year = "2020"
}

@article{Chway:2019kft,
    author = "Chway, Dongjin and Jung, Tae Hyun and Shin, Chang Sub",
    title = "{Dark matter filtering-out effect during a first-order phase transition}",
    eprint = "1912.04238",
    archivePrefix = "arXiv",
    primaryClass = "hep-ph",
    reportNumber = "CTPU-19-37",
    doi = "10.1103/PhysRevD.101.095019",
    journal = "Phys. Rev. D",
    volume = "101",
    number = "9",
    pages = "095019",
    year = "2020"
}

@article{Chao:2020adk,
    author = "Chao, Wei and Li, Xiu-Fei and Wang, Lei",
    title = "{Filtered pseudo-scalar dark matter and gravitational waves from first order phase transition}",
    eprint = "2012.15113",
    archivePrefix = "arXiv",
    primaryClass = "hep-ph",
    doi = "10.1088/1475-7516/2021/06/038",
    journal = "JCAP",
    volume = "06",
    pages = "038",
    year = "2021"
}

@article{Kodama:1982sf,
    author = "Kodama, Hideo and Sasaki, Misao and Sato, Katsuhiko",
    title = "{Abundance of Primordial Holes Produced by Cosmological First Order Phase Transition}",
    reportNumber = "KUNS 642",
    doi = "10.1143/PTP.68.1979",
    journal = "Prog. Theor. Phys.",
    volume = "68",
    pages = "1979",
    year = "1982"
}

@article{Hawking:1982ga,
    author = "Hawking, S. W. and Moss, I. G. and Stewart, J. M.",
    title = "{Bubble Collisions in the Very Early Universe}",
    reportNumber = "Print-82-0180 (CAMBRIDGE)",
    doi = "10.1103/PhysRevD.26.2681",
    journal = "Phys. Rev. D",
    volume = "26",
    pages = "2681",
    year = "1982"
}

@article{Garriga:2015fdk,
    author = "Garriga, Jaume and Vilenkin, Alexander and Zhang, Jun",
    title = "{Black holes and the multiverse}",
    eprint = "1512.01819",
    archivePrefix = "arXiv",
    primaryClass = "hep-th",
    doi = "10.1088/1475-7516/2016/02/064",
    journal = "JCAP",
    volume = "02",
    pages = "064",
    year = "2016"
}

@article{Lewicki:2023ioy,
    author = "Lewicki, Marek and Toczek, Piotr and Vaskonen, Ville",
    title = "{Primordial black holes from strong first-order phase transitions}",
    eprint = "2305.04924",
    archivePrefix = "arXiv",
    primaryClass = "astro-ph.CO",
    doi = "10.1007/JHEP09(2023)092",
    journal = "JHEP",
    volume = "09",
    pages = "092",
    year = "2023"
}

@article{Gouttenoire:2023naa,
    author = "Gouttenoire, Yann and Volansky, Tomer",
    title = "{Primordial black holes from supercooled phase transitions}",
    eprint = "2305.04942",
    archivePrefix = "arXiv",
    primaryClass = "hep-ph",
    doi = "10.1103/PhysRevD.110.043514",
    journal = "Phys. Rev. D",
    volume = "110",
    number = "4",
    pages = "043514",
    year = "2024"
}

@article{Huang:2022him,
    author = "Huang, Peisi and Xie, Ke-Pan",
    title = "{Primordial black holes from an electroweak phase transition}",
    eprint = "2201.07243",
    archivePrefix = "arXiv",
    primaryClass = "hep-ph",
    doi = "10.1103/PhysRevD.105.115033",
    journal = "Phys. Rev. D",
    volume = "105",
    number = "11",
    pages = "115033",
    year = "2022"
}

@article{Jung:2021mku,
    author = "Jung, Tae Hyun and Okui, Takemichi",
    title = "{Primordial black holes from bubble collisions during a first-order phase transition}",
    eprint = "2110.04271",
    archivePrefix = "arXiv",
    primaryClass = "hep-ph",
    reportNumber = "KEK-TH-2350",
    doi = "10.1103/PhysRevD.110.115014",
    journal = "Phys. Rev. D",
    volume = "110",
    number = "11",
    pages = "115014",
    year = "2024"
}

@article{Liu:2021svg,
    author = "Liu, Jing and Bian, Ligong and Cai, Rong-Gen and Guo, Zong-Kuan and Wang, Shao-Jiang",
    title = "{Primordial black hole production during first-order phase transitions}",
    eprint = "2106.05637",
    archivePrefix = "arXiv",
    primaryClass = "astro-ph.CO",
    doi = "10.1103/PhysRevD.105.L021303",
    journal = "Phys. Rev. D",
    volume = "105",
    number = "2",
    pages = "L021303",
    year = "2022"
}

@article{Kawana:2021tde,
    author = "Kawana, Kiyoharu and Xie, Ke-Pan",
    title = "{Primordial black holes from a cosmic phase transition: The collapse of Fermi-balls}",
    eprint = "2106.00111",
    archivePrefix = "arXiv",
    primaryClass = "astro-ph.CO",
    doi = "10.1016/j.physletb.2021.136791",
    journal = "Phys. Lett. B",
    volume = "824",
    pages = "136791",
    year = "2022"
}

@article{Baker:2021nyl,
    author = "Baker, Michael J. and Breitbach, Moritz and Kopp, Joachim and Mittnacht, Lukas",
    title = "{Primordial black holes from first-order cosmological phase transitions}",
    eprint = "2105.07481",
    archivePrefix = "arXiv",
    primaryClass = "astro-ph.CO",
    reportNumber = "CERN-TH-2021-079, MITP-21-023",
    doi = "10.1016/j.physletb.2025.139625",
    journal = "Phys. Lett. B",
    volume = "868",
    pages = "139625",
    year = "2025"
}

@article{Gross:2021qgx,
    author = "Gross, Christian and Landini, Giacomo and Strumia, Alessandro and Teresi, Daniele",
    title = "{Dark Matter as dark dwarfs and other macroscopic objects: multiverse relics?}",
    eprint = "2105.02840",
    archivePrefix = "arXiv",
    primaryClass = "hep-ph",
    doi = "10.1007/JHEP09(2021)033",
    journal = "JHEP",
    volume = "09",
    pages = "033",
    year = "2021"
}

@article{Deng:2017uwc,
    author = "Deng, Heling and Vilenkin, Alexander",
    title = "{Primordial black hole formation by vacuum bubbles}",
    eprint = "1710.02865",
    archivePrefix = "arXiv",
    primaryClass = "gr-qc",
    doi = "10.1088/1475-7516/2017/12/044",
    journal = "JCAP",
    volume = "12",
    pages = "044",
    year = "2017"
}

@article{Vachaspati:1991nm,
    author = "Vachaspati, T.",
    title = "{Magnetic fields from cosmological phase transitions}",
    doi = "10.1016/0370-2693(91)90051-Q",
    journal = "Phys. Lett. B",
    volume = "265",
    pages = "258--261",
    year = "1991"
}

@article{Olea-Romacho:2023rhh,
    author = "Olea-Romacho, Mar{\'\i}a Olalla",
    title = "{Primordial magnetogenesis in the two-Higgs-doublet model}",
    eprint = "2310.19948",
    archivePrefix = "arXiv",
    primaryClass = "hep-ph",
    doi = "10.1103/PhysRevD.109.015023",
    journal = "Phys. Rev. D",
    volume = "109",
    number = "1",
    pages = "015023",
    year = "2024"
}

@article{Sesana:2019vho,
    author = "Sesana, Alberto and others",
    title = "{Unveiling the gravitational universe at $\mu$-Hz frequencies}",
    eprint = "1908.11391",
    archivePrefix = "arXiv",
    primaryClass = "astro-ph.IM",
    doi = "10.1007/s10686-021-09709-9",
    journal = "Exper. Astron.",
    volume = "51",
    number = "3",
    pages = "1333--1383",
    year = "2021"
}

@article{Azatov:2021ifm,
    author = "Azatov, Aleksandr and Vanvlasselaer, Miguel and Yin, Wen",
    title = "{Dark Matter production from relativistic bubble walls}",
    eprint = "2101.05721",
    archivePrefix = "arXiv",
    primaryClass = "hep-ph",
    reportNumber = "SISSA 03/2021/FISI",
    doi = "10.1007/JHEP03(2021)288",
    journal = "JHEP",
    volume = "03",
    pages = "288",
    year = "2021"
}

@article{Caprini:2024gyk,
    author = "Caprini, Chiara and Jinno, Ryusuke and Konstandin, Thomas and Roper Pol, Alberto and Rubira, Henrique and Stomberg, Isak",
    title = "{Gravitational waves from first-order phase transitions: from weak to strong}",
    eprint = "2409.03651",
    archivePrefix = "arXiv",
    primaryClass = "gr-qc",
    reportNumber = "KOBE-COSMO-24-03, TUM-HEP-1522/24, DESY-24-131, CERN-TH-2025-072",
    doi = "10.1007/JHEP07(2025)217",
    journal = "JHEP",
    volume = "07",
    pages = "217",
    year = "2025"
}

@article{Jinno:2022mie,
    author = "Jinno, Ryusuke and Konstandin, Thomas and Rubira, Henrique and Stomberg, Isak",
    title = "{Higgsless simulations of cosmological phase transitions and gravitational waves}",
    eprint = "2209.04369",
    archivePrefix = "arXiv",
    primaryClass = "astro-ph.CO",
    reportNumber = "DESY 22-148, IFT-UAM/CSIC-22-100, TUM-HEP-1416/22",
    doi = "10.1088/1475-7516/2023/02/011",
    journal = "JCAP",
    volume = "02",
    pages = "011",
    year = "2023"
}

@article{Jinno:2020eqg,
    author = "Jinno, Ryusuke and Konstandin, Thomas and Rubira, Henrique",
    title = "{A hybrid simulation of gravitational wave production in first-order phase transitions}",
    eprint = "2010.00971",
    archivePrefix = "arXiv",
    primaryClass = "astro-ph.CO",
    reportNumber = "DESY-20-170, DESY 20-170",
    doi = "10.1088/1475-7516/2021/04/014",
    journal = "JCAP",
    volume = "04",
    pages = "014",
    year = "2021"
}

@article{Hindmarsh:2019phv,
    author = "Hindmarsh, Mark and Hijazi, Mulham",
    title = "{Gravitational waves from first order cosmological phase transitions in the Sound Shell Model}",
    eprint = "1909.10040",
    archivePrefix = "arXiv",
    primaryClass = "astro-ph.CO",
    reportNumber = "NORDITA-2019-083, HIP-2019-29/TH",
    doi = "10.1088/1475-7516/2019/12/062",
    journal = "JCAP",
    volume = "12",
    pages = "062",
    year = "2019"
}

@article{Hindmarsh:2016lnk,
    author = "Hindmarsh, Mark",
    title = "{Sound shell model for acoustic gravitational wave production at a first-order phase transition in the early Universe}",
    eprint = "1608.04735",
    archivePrefix = "arXiv",
    primaryClass = "astro-ph.CO",
    doi = "10.1103/PhysRevLett.120.071301",
    journal = "Phys. Rev. Lett.",
    volume = "120",
    number = "7",
    pages = "071301",
    year = "2018"
}

@article{Cataldi:2024pgt,
    author = "Cataldi, Martina and Shakya, Bibhushan",
    title = "{Leptogenesis via bubble collisions}",
    eprint = "2407.16747",
    archivePrefix = "arXiv",
    primaryClass = "hep-ph",
    reportNumber = "DESY-24-110",
    doi = "10.1088/1475-7516/2024/11/047",
    journal = "JCAP",
    volume = "11",
    pages = "047",
    year = "2024"
}

@article{Giudice:2024tcp,
    author = "Giudice, Gian F. and Lee, Hyun Min and Pomarol, Alex and Shakya, Bibhushan",
    title = "{Nonthermal heavy dark matter from a first-order phase transition}",
    eprint = "2403.03252",
    archivePrefix = "arXiv",
    primaryClass = "hep-ph",
    reportNumber = "CERN-TH-2024-031, DESY-24-031",
    doi = "10.1007/JHEP12(2024)190",
    journal = "JHEP",
    volume = "12",
    pages = "190",
    year = "2024"
}

@article{Cline:2021dkf,
    author = "Cline, James M. and Laurent, Benoit",
    title = "{Electroweak baryogenesis from light fermion sources: A critical study}",
    eprint = "2108.04249",
    archivePrefix = "arXiv",
    primaryClass = "hep-ph",
    doi = "10.1103/PhysRevD.104.083507",
    journal = "Phys. Rev. D",
    volume = "104",
    number = "8",
    pages = "083507",
    year = "2021"
}

@article{Baldes:2021vyz,
    author = "Baldes, Iason and Blasi, Simone and Mariotti, Alberto and Sevrin, Alexander and Turbang, Kevin",
    title = "{Baryogenesis via relativistic bubble expansion}",
    eprint = "2106.15602",
    archivePrefix = "arXiv",
    primaryClass = "hep-ph",
    reportNumber = "ULB-TH/21-09",
    doi = "10.1103/PhysRevD.104.115029",
    journal = "Phys. Rev. D",
    volume = "104",
    number = "11",
    pages = "115029",
    year = "2021"
}

@article{Azatov:2021irb,
    author = "Azatov, Aleksandr and Vanvlasselaer, Miguel and Yin, Wen",
    title = "{Baryogenesis via relativistic bubble walls}",
    eprint = "2106.14913",
    archivePrefix = "arXiv",
    primaryClass = "hep-ph",
    reportNumber = "SISSA 13/2021/FISI TU-1127",
    doi = "10.1007/JHEP10(2021)043",
    journal = "JHEP",
    volume = "10",
    pages = "043",
    year = "2021"
}

@article{Cline:2020jre,
    author = "Cline, James M. and Kainulainen, Kimmo",
    title = "{Electroweak baryogenesis at high bubble wall velocities}",
    eprint = "2001.00568",
    archivePrefix = "arXiv",
    primaryClass = "hep-ph",
    reportNumber = "CERN-TH-2019-227",
    doi = "10.1103/PhysRevD.101.063525",
    journal = "Phys. Rev. D",
    volume = "101",
    number = "6",
    pages = "063525",
    year = "2020"
}

@article{DeVries:2018aul,
    author = "De Vries, Jordy and Postma, Marieke and van de Vis, Jorinde",
    title = "{The role of leptons in electroweak baryogenesis}",
    eprint = "1811.11104",
    archivePrefix = "arXiv",
    primaryClass = "hep-ph",
    reportNumber = "Nikhef-2018-056",
    doi = "10.1007/JHEP04(2019)024",
    journal = "JHEP",
    volume = "04",
    pages = "024",
    year = "2019"
}

@article{Banerjee:2024qiu,
    author = "Banerjee, Upalaparna and Chakraborty, Sabyasachi and Prakash, Suraj and Rahaman, Shakeel Ur",
    title = "{Feasibility of ultrarelativistic bubbles in SMEFT}",
    eprint = "2402.02914",
    archivePrefix = "arXiv",
    primaryClass = "hep-ph",
    doi = "10.1103/PhysRevD.110.055002",
    journal = "Phys. Rev. D",
    volume = "110",
    number = "5",
    pages = "055002",
    year = "2024"
}

@article{Laurent:2026jvx,
    author = "Laurent, Benoit and Vanvlasselaer, Miguel",
    title = "{Dynamical evolution of the pressure on the bubble wall}",
    eprint = "2606.30740",
    archivePrefix = "arXiv",
    primaryClass = "hep-ph",
    month = "6",
    year = "2026"
}

@article{Dorsch:2018pat,
    author = "Dorsch, Glauber C. and Huber, Stephan J. and Konstandin, Thomas",
    title = "{Bubble wall velocities in the Standard Model and beyond}",
    eprint = "1809.04907",
    archivePrefix = "arXiv",
    primaryClass = "hep-ph",
    reportNumber = "DESY 18-162, DESY-18-162",
    doi = "10.1088/1475-7516/2018/12/034",
    journal = "JCAP",
    volume = "12",
    pages = "034",
    year = "2018"
}

@article{Moore:1995ua,
    author = "Moore, Guy D. and Prokopec, Tomislav",
    title = "{Bubble wall velocity in a first order electroweak phase transition}",
    eprint = "hep-ph/9503296",
    archivePrefix = "arXiv",
    reportNumber = "PUPT-1531, LANCASTER-TH-9503, PUP-TH-1531-(1995), LANCASTER-TH-9503-(1995)",
    doi = "10.1103/PhysRevLett.75.777",
    journal = "Phys. Rev. Lett.",
    volume = "75",
    pages = "777--780",
    year = "1995"
}

@article{Balaji:2020yrx,
    author = "Balaji, Shyam and Spannowsky, Michael and Tamarit, Carlos",
    title = "{Cosmological bubble friction in local equilibrium}",
    eprint = "2010.08013",
    archivePrefix = "arXiv",
    primaryClass = "hep-ph",
    reportNumber = "IPPP/20/47, TUM-HEP-1287-20",
    doi = "10.1088/1475-7516/2021/03/051",
    journal = "JCAP",
    volume = "03",
    pages = "051",
    year = "2021"
}

@article{Huber:2011aa,
    author = "Huber, Stephan J. and Sopena, Miguel",
    title = "{The bubble wall velocity in the minimal supersymmetric light stop scenario}",
    eprint = "1112.1888",
    archivePrefix = "arXiv",
    primaryClass = "hep-ph",
    doi = "10.1103/PhysRevD.85.103507",
    journal = "Phys. Rev. D",
    volume = "85",
    pages = "103507",
    year = "2012"
}

@article{Kurki-Suonio:1996gkq,
    author = "Kurki-Suonio, H. and Laine, M.",
    title = "{Real time history of the cosmological electroweak phase transition}",
    eprint = "hep-ph/9607382",
    archivePrefix = "arXiv",
    reportNumber = "HU-TFT-96-26, HD-THEP-96-22",
    doi = "10.1103/PhysRevLett.77.3951",
    journal = "Phys. Rev. Lett.",
    volume = "77",
    pages = "3951--3954",
    year = "1996"
}

@article{Heckler:1994uu,
    author = "Heckler, Andrew F.",
    title = "{The Effects of electroweak phase transition dynamics on baryogenesis and primordial nucleosynthesis}",
    eprint = "astro-ph/9407064",
    archivePrefix = "arXiv",
    doi = "10.1103/PhysRevD.51.405",
    journal = "Phys. Rev. D",
    volume = "51",
    pages = "405--428",
    year = "1995"
}

@article{Huber:2013kj,
    author = "Huber, Stephan J. and Sopena, Miguel",
    title = "{An efficient approach to electroweak bubble velocities}",
    eprint = "1302.1044",
    archivePrefix = "arXiv",
    primaryClass = "hep-ph",
    month = "2",
    year = "2013"
}

@article{DeCurtis:2022hlx,
    author = "De Curtis, Stefania and Rose, Luigi Delle and Guiggiani, Andrea and Muyor, {\'A}ngel Gil and Panico, Giuliano",
    title = "{Bubble wall dynamics at the electroweak phase transition}",
    eprint = "2201.08220",
    archivePrefix = "arXiv",
    primaryClass = "hep-ph",
    doi = "10.1007/JHEP03(2022)163",
    journal = "JHEP",
    volume = "03",
    pages = "163",
    year = "2022"
}

@article{Dorsch:2024jjl,
    author = "Dorsch, Gl{\'a}uber C. and Konstandin, Thomas and Perboni, Enrico and Pinto, Daniel A.",
    title = "{Non-singular solutions to the Boltzmann equation with a fluid Ansatz}",
    eprint = "2412.09266",
    archivePrefix = "arXiv",
    primaryClass = "hep-ph",
    reportNumber = "DESY-24-193",
    doi = "10.1088/1475-7516/2025/04/033",
    journal = "JCAP",
    volume = "04",
    pages = "033",
    year = "2025"
}

@article{Dorsch:2021ubz,
    author = "Dorsch, Glauber C. and Huber, Stephan J. and Konstandin, Thomas",
    title = "{On the wall velocity dependence of electroweak baryogenesis}",
    eprint = "2106.06547",
    archivePrefix = "arXiv",
    primaryClass = "hep-ph",
    reportNumber = "DESY-21-089, DESY 21-089",
    doi = "10.1088/1475-7516/2021/08/020",
    journal = "JCAP",
    volume = "08",
    pages = "020",
    year = "2021"
}

@article{Ekstedt:2025awx,
    author = "Ekstedt, Andreas and Konstandin, Thomas and van de Vis, Jorinde",
    title = "{Scalar damping in cosmological phase transitions}",
    eprint = "2512.16663",
    archivePrefix = "arXiv",
    primaryClass = "hep-ph",
    reportNumber = "DESY-25-195, CERN-TH-2025-262",
    doi = "10.1088/1475-7516/2026/06/068",
    journal = "JCAP",
    volume = "06",
    pages = "068",
    year = "2026"
}

@article{Shu:2006mm,
  archiveprefix = {arXiv},
  author        = {Shu, Jing and Tait, Timothy M. P. and Wagner, Carlos E. M.},
  doi           = {10.1103/PhysRevD.75.063510},
  eprint        = {hep-ph/0610375},
  journal       = {Phys. Rev. D},
  pages         = {063510},
  reportnumber  = {ANL-PR-06-69, EFI-06-19},
  title         = {{Baryogenesis from an Earlier Phase Transition}},
  volume        = {75},
  year          = {2007}
}

@article{Long:2017rdo,
  archiveprefix = {arXiv},
  author        = {Long, Andrew J. and Tesi, Andrea and Wang, Lian-Tao},
  doi           = {10.1007/JHEP10(2017)095},
  eprint        = {1703.04902},
  journal       = {JHEP},
  pages         = {095},
  primaryclass  = {hep-ph},
  title         = {{Baryogenesis at a Lepton-Number-Breaking Phase Transition}},
  volume        = {10},
  year          = {2017}
}

@article{Baldes:2018nel,
  archiveprefix = {arXiv},
  author        = {Baldes, Iason and Servant, G\'eraldine},
  doi           = {10.1007/JHEP10(2018)053},
  eprint        = {1807.08770},
  journal       = {JHEP},
  pages         = {053},
  primaryclass  = {hep-ph},
  reportnumber  = {DESY-18-109, DESY 18-109},
  title         = {{High scale electroweak phase transition: baryogenesis \textbackslash{}\& symmetry non-restoration}},
  volume        = {10},
  year          = {2018}
}

@article{Glioti:2018roy,
  archiveprefix = {arXiv},
  author        = {Glioti, Alfredo and Rattazzi, Riccardo and Vecchi, Luca},
  doi           = {10.1007/JHEP04(2019)027},
  eprint        = {1811.11740},
  journal       = {JHEP},
  pages         = {027},
  primaryclass  = {hep-ph},
  title         = {{Electroweak Baryogenesis above the Electroweak Scale}},
  volume        = {04},
  year          = {2019}
}

@article{Hall:2019ank,
  archiveprefix = {arXiv},
  author        = {Hall, Eleanor and Konstandin, Thomas and McGehee, Robert and Murayama, Hitoshi and Servant, G\'eraldine},
  doi           = {10.1007/JHEP04(2020)042},
  eprint        = {1910.08068},
  journal       = {JHEP},
  pages         = {042},
  primaryclass  = {hep-ph},
  reportnumber  = {IPMU19-0144, DESY 19-175, DESY-19-175},
  title         = {{Baryogenesis From a Dark First-Order Phase Transition}},
  volume        = {04},
  year          = {2020}
}

@article{Hall:2019rld,
  archiveprefix = {arXiv},
  author        = {Hall, Eleanor and Konstandin, Thomas and McGehee, Robert and Murayama, Hitoshi},
  doi           = {10.1103/PhysRevD.107.055011},
  eprint        = {1911.12342},
  journal       = {Phys. Rev. D},
  number        = {5},
  pages         = {055011},
  primaryclass  = {hep-ph},
  reportnumber  = {IPMU19-0171, DESY 19-209, DESY-19-209},
  title         = {{Asymmetric matter from a dark first-order phase transition}},
  volume        = {107},
  year          = {2023}
}

@article{Fujikura:2021abj,
  archiveprefix = {arXiv},
  author        = {Fujikura, Kohei and Harigaya, Keisuke and Nakai, Yuichiro and Wang, Isaac R.},
  doi           = {10.1007/JHEP07(2021)224},
  eprint        = {2103.05005},
  journal       = {JHEP},
  note          = {[Erratum: JHEP 12, 192 (2021), Erratum: JHEP 1, 156 (2022), Erratum: JHEP 01, 156 (2022)]},
  pages         = {224},
  primaryclass  = {hep-ph},
  title         = {{Electroweak-like baryogenesis with new chiral matter}},
  volume        = {07},
  year          = {2021}
}

@article{Harigaya:2022wzt,
  archiveprefix = {arXiv},
  author        = {Harigaya, Keisuke and Wang, Isaac R.},
  doi           = {10.1007/JHEP11(2023)189},
  eprint        = {2210.16207},
  journal       = {JHEP},
  pages         = {189},
  primaryclass  = {hep-ph},
  title         = {{Baryogenesis in a parity solution to the strong CP problem}},
  volume        = {11},
  year          = {2023}
}

@article{Matsedonskyi:2022btb,
  archiveprefix = {arXiv},
  author        = {Matsedonskyi, Oleksii and Unwin, James and Wang, Qingyun},
  doi           = {10.1007/JHEP02(2023)198},
  eprint        = {2211.09147},
  journal       = {JHEP},
  pages         = {198},
  primaryclass  = {hep-ph},
  title         = {{Towards TeV-scale supersymmetric electroweak baryogenesis}},
  volume        = {02},
  year          = {2023}
}

@article{Bhandari:2025ufp,
  archiveprefix = {arXiv},
  author        = {Bhandari, Dipendu and Sil, Arunansu},
  eprint        = {2504.03837},
  month         = {4},
  primaryclass  = {hep-ph},
  title         = {{Exploring Leptogenesis in the Era of First Order Electroweak Phase Transition}},
  year          = {2025}
}

@article{Choi:1993cv,
  archiveprefix = {arXiv},
  author        = {Choi, Jarny and Volkas, R. R.},
  doi           = {10.1016/0370-2693(93)91013-D},
  eprint        = {hep-ph/9308234},
  journal       = {Phys. Lett.},
  pages         = {385-391},
  primaryclass  = {hep-ph},
  reportnumber  = {UM-P-93-80, OZ-93-20},
  title         = {{Real Higgs singlet and the electroweak phase transition
                   in the Standard Model}},
  volume        = {B317},
  year          = {1993}
}

@article{McDonald:1993ey,
  author       = {McDonald, John},
  doi          = {10.1016/0370-2693(94)91229-7},
  journal      = {Phys. Lett. B},
  pages        = {339--346},
  reportnumber = {IFM-6-93},
  title        = {{Electroweak baryogenesis and dark matter via a gauge singlet scalar}},
  volume       = {323},
  year         = {1994}
}

@article{Greene:2024xgq,
    author = "Greene, Kylar and Ireland, Aurora and Krnjaic, Gordan and Tsai, Yuhsin",
    title = "{Observable CMB B-modes from cosmological phase transitions}",
    eprint = "2410.23348",
    archivePrefix = "arXiv",
    primaryClass = "astro-ph.CO",
    reportNumber = "FERMILAB-PUB-24-0752-T",
    doi = "10.1103/gv1d-znp4",
    journal = "Phys. Rev. D",
    volume = "113",
    number = "8",
    pages = "083527",
    year = "2026"
}

@article{Chun:2023ezg,
    author = "Chun, Eung Jin and Dutka, Tomasz P. and Jung, Tae Hyun and Nagels, Xander and Vanvlasselaer, Miguel",
    title = "{Bubble-assisted leptogenesis}",
    eprint = "2305.10759",
    archivePrefix = "arXiv",
    primaryClass = "hep-ph",
    reportNumber = "CTPU-PTC-23-17",
    doi = "10.1007/JHEP09(2023)164",
    journal = "JHEP",
    volume = "09",
    pages = "164",
    year = "2023"
}

@article{Anderson:1991zb,
    author = "Anderson, Greg W. and Hall, Lawrence J.",
    title = "{The Electroweak phase transition and baryogenesis}",
    reportNumber = "LBL-31169, UCB-PTH-91-41",
    doi = "10.1103/PhysRevD.45.2685",
    journal = "Phys. Rev. D",
    volume = "45",
    pages = "2685--2698",
    year = "1992"
}

@article{Pietroni:1992in,
    author = "Pietroni, Massimo",
    title = "{The Electroweak phase transition in a nonminimal supersymmetric model}",
    eprint = "hep-ph/9207227",
    archivePrefix = "arXiv",
    reportNumber = "DFPD-92-TH-36",
    doi = "10.1016/0550-3213(93)90635-3",
    journal = "Nucl. Phys. B",
    volume = "402",
    pages = "27--45",
    year = "1993"
}

@article{Espinosa:1993bs,
    author = "Espinosa, J. R. and Quiros, M.",
    title = "{The Electroweak phase transition with a singlet}",
    eprint = "hep-ph/9301285",
    archivePrefix = "arXiv",
    reportNumber = "IEM-FT-67-93",
    doi = "10.1016/0370-2693(93)91111-Y",
    journal = "Phys. Lett. B",
    volume = "305",
    pages = "98--105",
    year = "1993"
}

@article{Joyce:1994bi,
  archiveprefix = {arXiv},
  author        = {Joyce, Michael and Prokopec, Tomislav and Turok, Neil},
  doi           = {10.1016/0370-2693(94)91377-3},
  eprint        = {hep-ph/9401352},
  journal       = {Phys. Lett. B},
  pages         = {269--275},
  reportnumber  = {PUPT-1437, PUPT-91-1437},
  title         = {{Efficient electroweak baryogenesis from lepton transport}},
  volume        = {338},
  year          = {1994}
}

@article{Xie:2020wzn,
  archiveprefix = {arXiv},
  author        = {Xie, Ke-Pan},
  doi           = {10.1007/JHEP02(2021)090},
  eprint        = {2011.04821},
  journal       = {JHEP},
  note          = {[Erratum: JHEP 8, 052 (2022)]},
  pages         = {090},
  primaryclass  = {hep-ph},
  title         = {{Lepton-mediated electroweak baryogenesis, gravitational waves and the $4\tau$ final state at the collider}},
  volume        = {02},
  year          = {2021}
}

@article{Cline:1995dg,
  archiveprefix = {arXiv},
  author        = {Cline, James M. and Kainulainen, Kimmo and Vischer, Axel P.},
  doi           = {10.1103/PhysRevD.54.2451},
  eprint        = {hep-ph/9506284},
  journal       = {Phys. Rev. D},
  pages         = {2451--2472},
  reportnumber  = {MCGILL-95-16, CERN-TH-95-136, UMN-TH-1343-94},
  title         = {{Dynamics of two Higgs doublet CP violation and baryogenesis at the electroweak phase transition}},
  volume        = {54},
  year          = {1996}
}

@article{Xie:2020bkl,
  archiveprefix = {arXiv},
  author        = {Xie, Ke-Pan and Bian, Ligong and Wu, Yongcheng},
  doi           = {10.1007/JHEP12(2020)047},
  eprint        = {2005.13552},
  journal       = {JHEP},
  pages         = {047},
  primaryclass  = {hep-ph},
  title         = {{Electroweak baryogenesis and gravitational waves in a composite Higgs model with high dimensional fermion representations}},
  volume        = {12},
  year          = {2020}
}

@article{Grzadkowski:2018nbc,
  archiveprefix = {arXiv},
  author        = {Grzadkowski, Bohdan and Huang, Da},
  doi           = {10.1007/JHEP08(2018)135},
  eprint        = {1807.06987},
  journal       = {JHEP},
  pages         = {135},
  primaryclass  = {hep-ph},
  title         = {{Spontaneous $CP$-Violating Electroweak Baryogenesis and Dark Matter from a Complex Singlet Scalar}},
  volume        = {08},
  year          = {2018}
}

@article{Chao:2019smr,
  archiveprefix = {arXiv},
  author        = {Chao, Wei and Liu, Yandong},
  eprint        = {1910.09303},
  month         = {10},
  primaryclass  = {hep-ph},
  title         = {{CP violation in the top-assisted electroweak baryogenesis}},
  year          = {2019}
}

@article{Fernandez-Martinez:2020szk,
  archiveprefix = {arXiv},
  author        = {Fern\'andez-Mart\'\i{}nez, E. and L\'opez-Pav\'on, J. and Ota, T. and Rosauro-Alcaraz, S.},
  doi           = {10.1007/JHEP10(2020)063},
  eprint        = {2007.11008},
  journal       = {JHEP},
  pages         = {063},
  primaryclass  = {hep-ph},
  title         = {{$\nu$ electroweak baryogenesis}},
  volume        = {10},
  year          = {2020}
}

@article{Basler:2016obg,
  archiveprefix = {arXiv},
  author        = {Basler, P. and Krause, M. and Muhlleitner, M. and Wittbrodt, J. and Wlotzka, A.},
  doi           = {10.1007/JHEP02(2017)121},
  eprint        = {1612.04086},
  journal       = {JHEP},
  pages         = {121},
  primaryclass  = {hep-ph},
  title         = {{Strong First Order Electroweak Phase Transition in the CP-Conserving 2HDM Revisited}},
  volume        = {02},
  year          = {2017}
}

@article{Basler:2017uxn,
  archiveprefix = {arXiv},
  author        = {Basler, Philipp and M\"uhlleitner, Margarete and Wittbrodt, Jonas},
  doi           = {10.1007/JHEP03(2018)061},
  eprint        = {1711.04097},
  journal       = {JHEP},
  pages         = {061},
  primaryclass  = {hep-ph},
  reportnumber  = {DESY-17-174, KA-TP-39-2017},
  title         = {{The CP-Violating 2HDM in Light of a Strong First Order Electroweak Phase Transition and Implications for Higgs Pair Production}},
  volume        = {03},
  year          = {2018}
}

@article{Basler:2019iuu,
  archiveprefix = {arXiv},
  author        = {Basler, Philipp and M\"uhlleitner, Margarete and M\"uller, Jonas},
  doi           = {10.1007/JHEP05(2020)016},
  eprint        = {1912.10477},
  journal       = {JHEP},
  pages         = {016},
  primaryclass  = {hep-ph},
  title         = {{Electroweak Phase Transition in Non-Minimal Higgs Sectors}},
  volume        = {05},
  year          = {2020}
}

@article{Biermann:2022meg,
  archiveprefix = {arXiv},
  author        = {Biermann, Lisa and M\"uhlleitner, Margarete and M\"uller, Jonas},
  doi           = {10.1140/epjc/s10052-023-11612-w},
  eprint        = {2204.13425},
  journal       = {Eur. Phys. J. C},
  number        = {5},
  pages         = {439},
  primaryclass  = {hep-ph},
  reportnumber  = {KA-TP-13-2022},
  title         = {{Electroweak phase transition in a dark sector with CP violation}},
  volume        = {83},
  year          = {2023}
}

@article{Anisha:2022hgv,
  archiveprefix = {arXiv},
  author        = {Anisha and Biermann, Lisa and Englert, Christoph and M\"uhlleitner, Margarete},
  doi           = {10.1007/JHEP08(2022)091},
  eprint        = {2204.06966},
  journal       = {JHEP},
  pages         = {091},
  primaryclass  = {hep-ph},
  title         = {{Two Higgs doublets, effective interactions and a strong first-order electroweak phase transition}},
  volume        = {08},
  year          = {2022}
}

@article{Anisha:2023vvu,
  archiveprefix = {arXiv},
  author        = {Anisha and Azevedo, Duarte and Biermann, Lisa and Englert, Christoph and M\"uhlleitner, Margarete},
  doi           = {10.1007/JHEP02(2024)045},
  eprint        = {2311.06353},
  journal       = {JHEP},
  pages         = {045},
  primaryclass  = {hep-ph},
  title         = {{Effective 2HDM Yukawa interactions and a strong first-order electroweak phase transition}},
  volume        = {02},
  year          = {2024}
}

@article{Harigaya:2023bmp,
  archiveprefix = {arXiv},
  author        = {Harigaya, Keisuke and Wang, Isaac R.},
  doi           = {10.1007/JHEP04(2024)108},
  eprint        = {2309.00587},
  journal       = {JHEP},
  pages         = {108},
  primaryclass  = {hep-ph},
  title         = {{ALP-assisted strong first-order electroweak phase transition and baryogenesis}},
  volume        = {04},
  year          = {2024}
}

@article{Jeong:2018ucz,
  archiveprefix = {arXiv},
  author        = {Jeong, Kwang Sik and Jung, Tae Hyun and Shin, Chang Sub},
  doi           = {10.1016/j.physletb.2019.01.036},
  eprint        = {1806.02591},
  journal       = {Phys. Lett. B},
  pages         = {326--331},
  primaryclass  = {hep-ph},
  reportnumber  = {CTPU-18-13, PNUTP-18-A11},
  title         = {{Axionic Electroweak Baryogenesis}},
  volume        = {790},
  year          = {2019}
}

@article{Jeong:2018jqe,
  archiveprefix = {arXiv},
  author        = {Jeong, Kwang Sik and Jung, Tae Hyun and Shin, Chang Sub},
  doi           = {10.1103/PhysRevD.101.035009},
  eprint        = {1811.03294},
  journal       = {Phys. Rev. D},
  number        = {3},
  pages         = {035009},
  primaryclass  = {hep-ph},
  reportnumber  = {CTPU-18-34, PNUTP-18-A12},
  title         = {{Adiabatic electroweak baryogenesis driven by an axionlike particle}},
  volume        = {101},
  year          = {2020}
}

@article{Carena:2019xrr,
    author = "Carena, Marcela and Quir{\'o}s, Mariano and Zhang, Yue",
    title = "{Dark CP violation and gauged lepton or baryon number for electroweak baryogenesis}",
    eprint = "1908.04818",
    archivePrefix = "arXiv",
    primaryClass = "hep-ph",
    reportNumber = "FERMILAB-PUB-19-395-T",
    doi = "10.1103/PhysRevD.101.055014",
    journal = "Phys. Rev. D",
    volume = "101",
    number = "5",
    pages = "055014",
    year = "2020"
}

@article{Basler:2021kgq,
  archiveprefix = {arXiv},
  author        = {Basler, Philipp and Biermann, Lisa and M\"uhlleitner, Margarete and M\"uller, Jonas},
  doi           = {10.1140/epjc/s10052-023-11192-9},
  eprint        = {2108.03580},
  journal       = {Eur. Phys. J. C},
  number        = {1},
  pages         = {57},
  primaryclass  = {hep-ph},
  reportnumber  = {KA-TP-14-2021},
  title         = {{Electroweak baryogenesis in the CP-violating two-Higgs doublet model}},
  volume        = {83},
  year          = {2023}
}

@article{Fernandez-Martinez:2022stj,
  archiveprefix = {arXiv},
  author        = {Fern\'andez-Mart\'\i{}nez, E. and L\'opez-Pav\'on, J. and No, J. M. and Ota, T. and Rosauro-Alcaraz, S.},
  doi           = {10.1140/epjc/s10052-023-11887-z},
  eprint        = {2210.16279},
  journal       = {Eur. Phys. J. C},
  number        = {8},
  pages         = {715},
  primaryclass  = {hep-ph},
  title         = {{$\nu $ Electroweak baryogenesis: the scalar singlet strikes back}},
  volume        = {83},
  year          = {2023}
}

\end{document}